\newif\ifShowKeys

\documentclass[journal,a4paper]{IEEEtran}

\usepackage[utf8]{inputenc}
\usepackage[english]{babel}
\usepackage{mathtools}           
\usepackage{amssymb}             
\usepackage{amsthm}
\usepackage{cite}                
\usepackage{environ}
\usepackage{comment}
\usepackage[normalem]{ulem}
\usepackage{cancel}
\usepackage{booktabs}
\usepackage[dvipsnames]{xcolor}
\ifShowKeys
  \usepackage[inline]{showlabels}  
\fi

\newcommand{\startsupplement}{%
  \clearpage
  \onecolumn
  \setcounter{section}{0}%
  \setcounter{equation}{0}%
  \setcounter{figure}{0}%
  \setcounter{table}{0}%
  \setcounter{Thm}{0}\setcounter{Lem}{0}\setcounter{Prp}{0}%
  \setcounter{Cor}{0}\setcounter{Def}{0}\setcounter{Rmk}{0}\setcounter{Ex}{0}%
  \renewcommand{\thesection}{S\arabic{section}}%
  \renewcommand{\thesectiondis}{S\arabic{section}.}%
  \renewcommand{\thesubsection}{\thesection.\Alph{subsection}}%
  \renewcommand{\thesubsectiondis}{\Alph{subsection}.}%
  \renewcommand{\theequation}{S\arabic{equation}}%
  \renewcommand{\thefigure}{S\arabic{figure}}%
  \renewcommand{\thetable}{S\arabic{table}}%
  \renewcommand{\theThm}{S\arabic{Thm}}%
  \renewcommand{\theLem}{S\arabic{Lem}}%
  \renewcommand{\thePrp}{S\arabic{Prp}}%
  \renewcommand{\theCor}{S\arabic{Cor}}%
  \renewcommand{\theDef}{S\arabic{Def}}%
  \renewcommand{\theRmk}{S\arabic{Rmk}}%
  \renewcommand{\theEx}{S\arabic{Ex}}%
  \markboth{Supplementary Material}{Supplementary Material}%
}

\newcommand{\stkout}[1]{\ifmmode\text{\sout{\ensuremath{#1}}}\else\sout{#1}\fi}

\NewEnviron{es}{
	\begin{equation}\begin{split}
			\ensuremath{\BODY}
	\end{split}\end{equation}
}
\NewEnviron{ess}{
	\begin{equation*}\begin{split}
			\ensuremath{\BODY}\nonumber
	\end{split}\end{equation*}
}

\newcommand{\bb}[1]{\boldsymbol{#1}}

\newtheorem{Lem}{Lemma}

\begin{document}
    \title{\huge Towards equilibrium physics of the Hopfield model\\
    \Large Preliminary results on the numerical solution of the Parisi formula}

\author{Andrea Alessandrelli, Alberto Fachechi%
\thanks{AF is with the Department of Mathematics ``G. Castelnuovo'', Sapienza Universit\`a di Roma, Italy, and with GNFM-INdAM, Gruppo Nazionale di Fisica Matematica (Istituto Nazionale di Alta Matematica), Italy. AA is with the SBAI Department, Sapienza Universit\`a di Roma, Italy, with the R\&D Department, N\&C S.p.A., Italy, and with GNFM-INdAM, Gruppo Nazionale di Fisica Matematica (Istituto Nazionale di Alta Matematica).\\
Corresponding author: \texttt{alberto.fachechi@uniroma1.it}.}%
}

\markboth{Preprint}%
{}

\maketitle

\begin{abstract}
We solve the recently established Parisi formula for the quenched pressure of the Hopfield model numerically to study full replica symmetry breaking (RSB). At moderate temperatures and low loads, the solution reproduces the replica-symmetric predictions of Amit, Gutfreund and Sompolinsky in the retrieval region. In the spin-glass phase, RSB corrections appear in both the free energy and the Ising overlap distribution, which develops a single large atom preceded by a low-overlap continuous part. We trace the retrieval spinodal over the full temperature range. At low temperatures, extrapolation in the number of RSB steps shows no reentrance within numerical uncertainty. A proposed zero-temperature functional gives a critical storage capacity of $\alpha_c(T=0)=0.138\,198\,1(14)$, consistent with the extrapolation of the positive-temperature spinodal. The ground-state entropy per spin decreases in magnitude at each RSB step, and an exploratory fixed-mesh calculation gives a much smaller value, compatible with its vanishing in the full-RSB limit. We also quantify the shift of the zero-temperature ferromagnetic threshold to higher loads due to RSB corrections.
\end{abstract}


\section*{Introduction}

\subsection{Background}

Over the four decades since its introduction \cite{hopfield1982neural} and the first quantitative solution by Amit, Gutfreund and Sompolinsky (AGS) \cite{amit1985storing}, the Hopfield model has been the pivotal spin-glass model of associative memory. Many of its properties have since been derived. In the low-storage regime, where the number of stored patterns $M$ is negligible compared to the system size $N$, rigorous results cover convergence and self-averaging of the quenched free energy \cite{shcherbina1993free}, phase transitions \cite{koch1989some}, order-parameter fluctuations \cite{gentz1998central} and large deviations \cite{bovier1996almost}, and Gibbs states characterization \cite{bovier1994gibbs}. In the high-storage regime, where $M/N\to\alpha>0$ as $N\to\infty$, AGS derived the replica-symmetric (RS) solution, the phase diagram and the zero-temperature critical capacity $\alpha_c^{\rm AGS}\simeq 0.138$ \cite{amit1985storing}, and identified the low-temperature region where the RS solution is unstable against replica-symmetry breaking (RSB). The one-step (1RSB) value $\alpha_c^{\rm 1RSB}\simeq 0.144$ by Crisanti, Amit and Gutfreund \cite{crisanti1986saturation} was later revised by Steffan and K\"uhn to $\alpha_c^{\rm 1RSB}\simeq 0.138\,186$, with $\alpha_c^{\rm 2RSB}\simeq 0.138\,187$ at two steps \cite{steffan1994replica}; the $k$-step RSB free energy and saddle point equations were then derived via Guerra's interpolation \cite{agliari2020replica}. On the rigorous side, self-averaging of the free energy holds throughout the parameter space \cite{shcherbina1993free,bovier1994self}, while the RS free energy and Gibbs states are characterized only in restricted regions \cite{talagrand1998rigorous,bovier1998metastates,bovier1997retrieval,bovier1995gibbs} or assuming self-averaging of the order parameters \cite{pastur1994replica,agliari2026infinite}. The spin-glass phase has also been characterized in the Gaussian-pattern setting \cite{camilli2026solution}. Beyond these results, the Hopfield model has inspired an intense activity in associative neural networks, including unlearning \cite{fachechi2019dreaming,benedetti2024eigenvector,behera2025connection,serricchio2025daydreaming,marinari2026dreaming,takeuchi2026analysis}, forgetting \cite{parisi1986memory,van1988forgetful,marinari2019forgetting,lepre2026thermodynamics}, dense associative memories \cite{krotov2016dense,krotov2018dense,ramsauer2020hopfield,lucibello2024exponential,albanese2025yet} and pattern reconstruction from data \cite{negri2023storage,kalaj2025random,agliari2024regularization,agliari2026spectral}. The 2024 Nobel Prize in Physics \cite{Nobel2024Physics} testifies to its influence on associative memory and spin-glass theory for Artificial Intelligence.
\par\medskip
Despite this progress, three questions remained open. Does the quenched free energy have a thermodynamic limit for all loads and temperatures? If so, what is its Parisi formula, and what does that formula predict about the physics of the model? Two recent results establish the existence \cite{barra2026existence} and the explicit formula \cite{ali2026free} of the limiting free energy over all the parameter space. Together, these results close a long-standing gap in the spin-glass theory of associative neural networks and provide techniques for studying more complex models. In this manuscript, we address the third question by testing the formula numerically and examining the physical properties of its full-RSB solution. The AGS phase diagram provides the reference for this analysis.

\subsection{The replica-symmetric phase diagram}
The main achievement of AGS theory is the realization of phase diagram of the Hopfield model in the $(\alpha,T)$ plane. Despite the significance of the overall picture, limitations were already clear: a slight reentrance of the retrieval boundary at very low temperatures already suggested a breakdown of the RS ansatz. With AT stability analysis, AGS located the line $T_R(\alpha)$ below which the RS retrieval
solution becomes unstable \cite{amit1985storing,amit1987statistical}. Four lines of the RS phase diagram are
relevant here.
\begin{itemize}
\setlength{\itemsep}{4pt}
\item \textit{Ergodicity-breaking line.} Above $T_g(\alpha)=1+\sqrt{\alpha}$ the system is paramagnetic and
all order parameters vanish. This boundary is also the AT line of the spin-glass solution
\cite{amit1985storing,amit1987statistical,albanese2024almeida}. Below it, the RS spin-glass solution is unstable, as it is for Gaussian patterns \cite{camilli2026solution}. Provided the order parameters self-average on the non-retrieval branches, universality arguments \cite{agliari2026infinite} give the same
limiting quenched pressure for binary and Gaussian patterns in the absence of retrieval. Thus, below $T_g$, the RS free energy ceases to be exact wherever glassy states are global minima.
    \item \textit{Retrieval spinodal.} The curve $T_M(\alpha)$, also denoted by $\alpha_c(T)$ when parametrized by the temperature, marks the disappearance of retrieval states as local minima of the free energy. Beyond this boundary, retrieval states no longer act as attractors, so the network loses its ability to recover stored patterns from corrupted cues. At zero temperature,
    $\alpha_c^{\rm AGS}(T=0)\approx 0.138$.
    \item \textit{``Ferromagnetic'' line.} The line $T_F(\alpha)$ marks the boundary at which retrieval
    states become global minima of the free energy. AGS theory gives $\alpha_F^{\rm AGS}(0)\approx 0.052$.
    \item \textit{AT line of the retrieval solution.} Below $T_R(\alpha)$ the RS retrieval solution is
    unstable. This line lies below $T_M(\alpha)$ and approaches zero exponentially fast at small loads.
    Since $T_R(\alpha)$ remains positive for every $\alpha>0$, the RS retrieval solution is always unstable
    at $T=0$ wherever it exists. RSB effects on retrieval are confined to a narrow low-temperature region, and are very small in magnitude: at $T=0$, the resulting corrections to $\alpha_c(T=0)$ are small (Table~\ref{tab:alphac-T0}).
\end{itemize}
\par\medskip
Table~\ref{tab:alphac-T0} gives the zero-temperature critical capacities reported by Steffan and K\"uhn at
the RS, 1RSB and 2RSB levels \cite{steffan1994replica}.

\begin{table}[h!]
  \renewcommand{\arraystretch}{1.}
\caption{\normalfont {\bfseries Previously reported critical storage capacities at zero temperature.} Regarding the 2RSB calculation, the authors note that the estimate is less precise than the 1RSB ones (because of the additional integrations that must be performed numerically \cite[Sec.~4.1]{steffan1994replica}).}
  \centering
  \begin{tabular*}{0.9\linewidth}{@{\extracolsep{\fill}}lccc@{}}
    \toprule
    & \multicolumn{3}{c}{\textbf{Solution}} \\
    \cmidrule(l){2-4}
    & \textbf{RS} & \textbf{1RSB} & \textbf{2RSB} \\
    \midrule
    $\alpha_c(T=0)$ & $0.137\,905\,566$ & $0.138\,186\,489$ & $0.138\,187\,733$ \\
    \bottomrule
  \end{tabular*}
  \label{tab:alphac-T0}
\end{table}

\subsection{Summary of results}

We solve numerically the Parisi formula for the Hopfield model \cite{ali2026free} and examine three aspects of the solution.
\begin{enumerate}
\setlength{\itemsep}{3pt}
\item \textit{\bfseries Moderate thermal noise.} For $T_R(\alpha)<T<1$, we vary the load at fixed
temperature and follow the free energy, the Mattis magnetization and the distribution of the Ising overlap
(Sec.~\ref{sec:moderate_T}). Section~\ref{sec:observables} defines these observables. Below the
ferromagnetic line, the RS retrieval solution is the global minimum of the free energy. Across the line, the
equilibrium state is glassy and exhibits RSB corrections.
    \item \textit{\bfseries Full-RSB spinodal and critical storage capacity.} We evaluate the Parisi
    functional at fixed auxiliary field $\psi$ and follow the local maxima associated with retrieval states
    in the mixed region (Sec.~\ref{sec:spinodal}). Their disappearance identifies the retrieval spinodal.
    Our full-RSB extrapolation shows no reentrance at low temperatures within numerical uncertainty.
    \item \textit{\bfseries Zero-temperature limit.} Appendix~\ref{app:T=0} gives a formal derivation of the
    zero-temperature functional. A rigorous proof of this limit remains an open question. We use this functional to
    estimate both the critical storage capacity and the load dependence of the ground-state energy
    (Sec.~\ref{sec:storage_energy_T0}). The magnitude of the zero-temperature entropy per spin decreases strongly as the RSB approximation is refined, consistent with a vanishing full-RSB value (Sec.~\ref{sec:zeroT_entropy}). RSB also shifts the ferromagnetic threshold from $\alpha_F^{\rm AGS} (T=0)\approx 0.0519$ to $\alpha_F (T=0)\approx 0.0566$ at the 2RSB level.
\end{enumerate}

\section{The ABCHIM Parisi solution}
The Hopfield model consists of $N$ Ising spins $\sigma_i$ coupled through the Hebb matrix
$J_{ij}=\frac1N \sum_{\mu=1}^M \xi^\mu_i \xi^\mu_j$. Here $\xi^\mu_i\sim  \text{Rad}(1/2)$ is the $i$-th
entry of the $\mu$-th pattern, and the random Hamiltonian is
$H_{N}(\bb\sigma|\bb\xi)=-\frac1{2} \sum_{i,j=1}^N J_{ij}\sigma_i \sigma_j$. In the high-storage regime, the
quantity of interest is the limiting quenched free energy per spin,
\[
f(\alpha,\beta) =\lim_{\underset{M/N\to \alpha}{N\to\infty}} -\frac{1}{\beta N}\mathbb E_{\bb \xi}\log Z_{N,\bb\xi}(\beta),
\]
where $Z_{N,\bb\xi}(\beta)= \sum_{\bb\sigma \in \{-1,+1\}^N} \exp(-\beta H_N (\bb\sigma|\bb\xi))$ is the
partition function and $\beta=1/T$ is the inverse temperature. A Hubbard--Stratonovich transformation
\cite{barra2012equivalence} makes the interaction linear in the pattern entries by coupling the Ising spins
to an auxiliary (hidden) Gaussian vector $\bb z\in\mathbb{R}^{M}$. Recently, Ali, Boursier, Chen, Ho, Issa and Mourrat (ABCHIM) \cite{ali2026free} proved that the
limiting quenched pressure (using the uniform probability measure on the Ising spins) as $N\to\infty$ with $M/N\to \alpha$ is given by the Parisi variational
formula\footnote{We denote the auxiliary field by $\psi$ as in \cite{agliari2026infinite} to distinguish it from a fixed external magnetic
field. The notation differs from that in \cite{ali2026free}.}
\begin{equation}\label{eq:parisi}
 A(\alpha,\beta)=\sup_{r,\psi}\,\inf_{\zeta}\,
  \Big(\alpha R(r)-\frac{\psi^2}{2\beta}
  +P_a(\zeta,\psi)+\alpha E(\zeta)\Big),
\end{equation}
where $a=\frac{\alpha\beta r^2}{2}$. The supremum runs over $r>0$ and $\psi \in [0,\beta]$. The infimum runs
over $\mathbb P_{<1} = \bigcup_{0\le b<1} \mathbb P ([0,b])$, the set of Borel probability measures whose
support lies in $[0,1)$ and is bounded away from $1$. With the unnormalized spin sum used here, the free
energy per spin is reproduced as $f=-(A+\log2)/\beta$.\footnote{The spin-counting term $\log2$ accounts for the uniform probability measure on $\{+1,-1\}^N$ in the definition of the partition function in \cite{ali2026free}.} In this manuscript, we adopt the convention including the diagonal terms of the Hebb coupling.
 The two outer variables in the variational formula describe the geometry of the hidden vector. The radius $r$ sets its norm in the non-condensed directions, $|z|^2\simeq r^2 M$, with Gaussian large-deviation contribution
$R(r)=\log r-(r^2-1)/2$. The field $\psi$ describes the component along a retrieved pattern, and carries a
cost $\psi^2/(2\beta)$. At a stationary point the Mattis overlap is $m=\psi/\beta$. Thus $\psi=0$ describes
the spin-glass and paramagnetic phases, whereas $\psi>0$ describes retrieval. At fixed $r$ and $\psi$, the
measure $\zeta$ on $[0,1]$ encodes the overlap structure of the remaining directions on the sphere. It enters two terms of the variational formula. The first term is the spin Parisi functional $P_a(\zeta,\psi)=\varphi(0,\psi)$, with $\varphi$ solving the PDE
\begin{equation}\label{eq:parisi-pde}
  -\partial_s\varphi = a\big(\partial_x^2\varphi+\zeta([0,s])\,(\partial_x\varphi)^2\big),
\end{equation}
with terminal condition $ \varphi(1,x)=\log\cosh x $. This equation describes Ising spins in a hierarchical Gaussian field with variance $2as$ at level $s$. The hidden vector generates this field, so its variance is proportional to $r^2$. The second term is the spherical contribution of $z$,
\begin{equation}\label{eq:entropy-term}
\begin{split}
  E(\zeta) &= \frac12\int_0^1\Big(\frac{1}{D(s)}-\frac{1}{1-s}\Big)\,\mathrm{d}s,\\
  D(s) &= \int_s^1\zeta([0,t])\,\mathrm{d}t ,
\end{split}
\end{equation}
which gives the entropy contribution of a point on the sphere subject to the overlap structure encoded by
$\zeta$. At fixed $(r,\psi)$ the inner problem has a unique minimizer $\zeta^*$ in
$\mathbb P([0,\beta r^2/(1+\beta r^2)])$ \cite{ali2026free}. Stationarity in $r$ and $\psi$ gives the two
self-consistency equations for $r$ and $m$. In the paramagnetic solution, $\psi=0$ and $\zeta=\delta_0$, then $\varphi(0,0)=a$ and $E(\zeta)=0$. Optimizing over $r$ gives $r^2=1/(1-\beta)$ and $A=-\tfrac{\alpha}{2}\log(1-\beta)$. The RS solution corresponds to single-atom measures $\zeta=\delta_{s}$, while
RSB measure has more than one atom or a continuous part.




\section{Physical observables and the retrieval spinodal}\label{sec:observables}

We use the Parisi formula both to compute equilibrium observables, which we describe below, and to locate the load at which retrieval states disappear.
\par\medskip

\textit{Free energy per spin.} The equilibrium free energy follows directly from the optimized pressure, $f=-(A+\log2)/\beta$.

\par\medskip
\textit{Mattis overlap.} The Mattis overlap $m^*$ measures the equilibrium alignment of the spins with the retrieved pattern. Operatively, it is defined as
\[
m^* = \lim_{h\to0^+} \lim_{N\to\infty}\mathbb E_{\bb \xi}\langle \frac1N \sum_{i=1}^N \xi^1_i \sigma_i \rangle_h,
\]
where $\langle \cdot\rangle_h$ denotes the Gibbs expectation in a weak external field $h>0$, and
$\mathbb E_{\bb\xi}$ denotes the disorder average. An interaction proportional to
$h\sum_{i=1}^N \xi^1_i \sigma_i$ selects the condensed pattern, which we take to be $\bb \xi^1$ without loss
of generality. Throughout, the thermodynamic limit $N\to\infty$ is taken with
$M/N\to \alpha \in (0,+\infty)$. In the ABCHIM formula \eqref{eq:parisi}, the self-consistent auxiliary
field $\psi=\beta m$ selects the pure state in the retrieval region. At finite $N$, the disorder-averaged
distribution of the Mattis overlap is
\[
P_{N,h} (m)=\mathbb E_{\bb\xi} \langle\delta(m-\frac1N \sum_{i=1}^N \sigma_i \xi^1_i) \rangle_h.
\]
Away from the ferromagnetic transition, this distribution converges weakly to a point mass,
$P_{N,h} (m)\overset{w} \to\delta_{m^*}$, when the thermodynamic limit is taken before $h\to0^+$.
On the numerical side, we first optimize the ABCHIM functional over $r$ and $\zeta$ at fixed $\psi$: the maximizing field $\psi^*$ then gives the Mattis overlap at the equilibrium, $m^*=\psi^*/\beta$. For $T\ge 1$, the maximizer is $\psi^*=0$ \cite{ali2026free}.

\par\medskip
\textit{Ising overlap distribution.} For two replicas sampled independently from the Gibbs distribution at fixed disorder $\bb \xi$, the Ising overlap is
\[
q_{12} = \frac 1N \sum_{i=1}^N \sigma_i ^{(1)} \sigma_i ^{(2)}.
\]
Its finite-$N$ distribution is
\[
P_{N,h} (q) = \mathbb E_{\bb \xi}\langle\delta(q -\frac1N \sum_{i=1}^N \sigma^{(1)}_i \sigma^{(2)}_i)\rangle_h^{(2)},
\]
where $\langle \cdot\rangle^{(2)}_h$ denotes expectation under the product of two copies of the perturbed
Gibbs measure.\footnote{In the retrieval region, $h$ selects a single retrieval state. At zero field, two
independent replicas would condense on different patterns with probability $1-O(1/M)$, and their overlap
would vanish. In the spin-glass phase, the vanishing field induces no condensation ($m^*=0$), and we expect
$P$ to be symmetric under $q\to-q$ on $[-1,1]$.} Unlike the Mattis overlap, the Ising overlap can retain a nontrivial distribution in the thermodynamic limit: assuming that $P_{N,h}(q)$ admits a limiting law $P(q)$ (when we first take the
thermodynamic limit and then let $h\to 0^+$), we define the cumulative distribution of $\vert q_{12} \vert$
by
\[
x_+(q)=P (\vert q_{12}\vert \le q) \equiv P([-q,q]),\qquad q\in[0,1],
\]
where $P([-q,q])$ is the limiting probability that the signed overlap lies in $[-q,q]$. App.~\ref{app:numerics:ising_overlap} describes the numerical procedure for its reconstruction. 
In the selected retrieval state, $P$ is supported on $q\ge0$, so $x_+$ coincides with the full cumulative
distribution on $[0,1]$. In the spin-glass phase, the expected symmetry of $P$ under $q\to-q$ gives the full
cumulative distribution $x(q)=P([-1,q])$ upon symmetrization:
\begin{equation}
  x(q) =  \begin{cases}
        \frac{1+x_+(q)}{2},& q\ge 0\\
        \frac{1-x_+((-q)^-)}{2}&q<0
    \end{cases}.
\end{equation}
Here $x_+((-q)^-)$ denotes the left limit at $-q$, which accounts for any atom at that point.

\par
\begin{figure}[h!]
    \centering
   \includegraphics[width=0.8\linewidth]{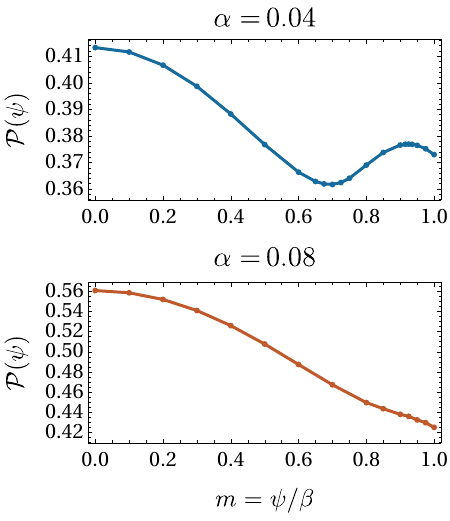}
    \caption{{\bfseries Fixed-field Parisi functional $\mathcal P(\psi)$ at $T=0.5$.} The horizontal axis
    gives the Mattis overlap $m=\psi/\beta$. In the upper panel, $\alpha=0.04$ lies in the mixed region, and
    the local maximum at nonzero Mattis overlap identifies a metastable retrieval state. In the lower panel,
    $\alpha=0.08$ lies in the pure spin-glass region, where the curve has no local maximum at $\psi>0$.}
    \label{fig:parisi_psi}
\end{figure}

\medskip
\textit{Critical storage capacity.} To locate the retrieval spinodal, we follow the magnetized states even
when they are only local minima for the free energy. We therefore fix the auxiliary field $\psi$ and optimize over the remaining
variables, obtaining
\begin{equation}
\label{eq:fixed_field_parisi}
\begin{split}
 \mathcal P(\psi)& =G_{\alpha,T}(\psi)-\frac{\psi^2}{2\beta},  \\
 G_{\alpha,T}(\psi)&= \sup_{r>0}\,\inf_{\zeta}\,
  \big(\alpha R(r)
  +P_a(\zeta,\psi)+\alpha E(\zeta)\big).
\end{split}
\end{equation}
The function $G_{\alpha,T}$ is convex.\footnote{As shown in Ref.~\cite{ali2026free} (Eq. (1.15)), $G_{\alpha,T}(\psi)$ equals the limiting pressure of the Hopfield model with Gaussian patterns \cite{camilli2026solution} in a uniform field $\psi$. As a pointwise limit of convex functions of the field, it is convex. It is also even
and 1-Lipschitz \cite{ali2026free} (Prop. 1.2 and proof of (1.16)); see also SM, Lem. \ref{lem:S_ABCHIM}.} Where $G_{\alpha,T}$ is twice differentiable, local maxima of $\mathcal P$ correspond to
local minima of the free energy as a function of the Mattis overlap $m=\psi/\beta$. Just below $\alpha_c(T)$,
a magnetized state appears as a local maximum of $\mathcal P(\psi)$ at positive field. In the single-lobe
picture, this maximum disappears above the spinodal and $\mathcal P(\psi)$ decreases for all $\psi>0$, with
no positive stationary point (Fig.~\ref{fig:parisi_psi}). At fixed $\alpha$ and $T$, we locate these extrema
using the response $\mathcal R_{\alpha,T}$ and its difference from $m$,
\[
\begin{split}
   \mathcal D(\alpha,m) &=\mathcal P'(\beta m)=\mathcal R_{\alpha,T}(m) - m,\\
   \mathcal R_{\alpha,T}(m)&=\partial_\psi G_{\alpha,T}\vert_{\psi=\beta m}.
\end{split}
\]
Each zero of $\mathcal D(\alpha,m)$ gives a stationary point of $\mathcal P$ at $\psi=\beta m$. We track the
retrieval lobe of $\mathcal D$ at $m>0$ and choose a closed interval $I_{\rm ret}$ containing its maximum
and, when present, both zeros. We define $\lambda(\alpha,T) = \max_{m\in I_{\rm ret}}\mathcal D(\alpha,m)$.
For $\lambda>0$, the two zero crossings correspond, in order of increasing $m$, to a local minimum and a
local maximum of $\mathcal P$. For $\lambda<0$, there is no stationary point in the tracked interval. The
critical storage capacity is the load at which the two positive stationary points merge, so that is satisfies the implicit equation
$\lambda (\alpha_c(T), T)=0$.

\par\medskip
\textit{Zero-temperature limit.}
In App.~\ref{app:T=0}, we propose a $T=0$ limit of the ABCHIM functional. Although its derivation is formal, it
yields predictions for the critical storage capacity and the ground-state energy per spin. We start from
\eqref{eq:parisi} and rescale the variables as
\begin{equation}
 r=\sqrt{\beta}\,v,
 \quad
 \psi=\beta m,
 \quad
 a=\beta^2\kappa,
 \quad
 \kappa=\frac{\alpha v^2}{2}.
\end{equation}
Assuming that the limit $\beta\to\infty$ commutes with the variational extrema, the rescaled pressure
$A/\beta$ converges to minus the ground-state energy per spin,
\[
-e_0 (\alpha) =\lim_{\beta\to\infty}\frac{A(\alpha,\beta)}{\beta}=\mathcal A_0(\alpha).
\]
The limiting variational problem is
\begin{equation}
   \label{eq:T0_limit_main}
\begin{split}
\mathcal A_0 (\alpha) &= \sup_{0\le m \le 1}\big(G_0(\alpha,m) -\tfrac{m^2}{2}\big),\\
G_0 (\alpha,m) &= \sup_{v>0}\inf_{\Delta,\gamma}\mathcal J_0 (v,m;\Delta,\gamma),
\end{split} 
\end{equation}
with the inner functional being
\[
\begin{split}
\mathcal J_0 (v,m;\Delta,\gamma) &=-\frac{\alpha v^2}{2}+\frac{\alpha v^2 \Delta}{2}+\phi_0(0,m) \\&+ \frac{\alpha}{2}\int _0^1 \frac{ds}{\Delta+\int_s^1 \gamma(t) dt}.
\end{split}
\]
In \eqref{eq:T0_limit_main}, the infimum runs over $\Delta>0$ and bounded, non-negative, non-decreasing
profiles $\gamma$ on $[0,1]$. The function $\phi_0$ solves the rescaled Parisi equation
\[
-\partial_s \phi_0 = \kappa [\partial_{xx}\phi_0 +\gamma(s) (\partial_x \phi_0)^2],\qquad \phi_0(1,x)=\vert x\vert.
\]
Optimizing \eqref{eq:T0_limit_main} gives the ground-state energy per spin at each load $\alpha$. To
estimate the zero-temperature storage capacity, we again keep the magnetization fixed and track the
stationary points of $G_0(\alpha,m) -\tfrac {m^2}2$. With
$\mathcal R_{\alpha,0}(m) = \partial_m G_0 (\alpha,m)$, the difference
$\mathcal D(\alpha,m) = \mathcal R_{\alpha,0} (m) -m$ gives the same spinodal criterion as at positive
temperature.
\par\medskip
As for the entropy per spin at $T=0$, we use the expression \cite{amit1985storing,steffan1994replica}
\begin{equation}
    \label{eq:s0}
    s_0 = -\frac{\alpha}{2}\big(\frac{C}{1-C}+\log (1-C)\big),
\end{equation}
where $C=\lim_{\beta\to\infty}\beta(1-q_{\mathrm{EA}})$ and $q_{\mathrm{EA}}$ is the largest off-diagonal
Ising overlap, or equivalently the self-overlap of a pure state. The formula holds at every level of RSB,
and its dependence on the RSB level enters entirely through the susceptibility $C$. At a regular $T=0$
saddle point, $v^2\Delta=(1-C)^{-1}$ determines $C$ (App.~\ref{app:T0_entropy_StK}). Since
$\frac{C}{1-C}+\log(1-C)>0$ for $0<C<1$, the entropy satisfies $s_0\le0$, with equality if and only if $C=0$.

\begin{figure*}[h!]
    \centering
    \includegraphics[width=0.85\linewidth]{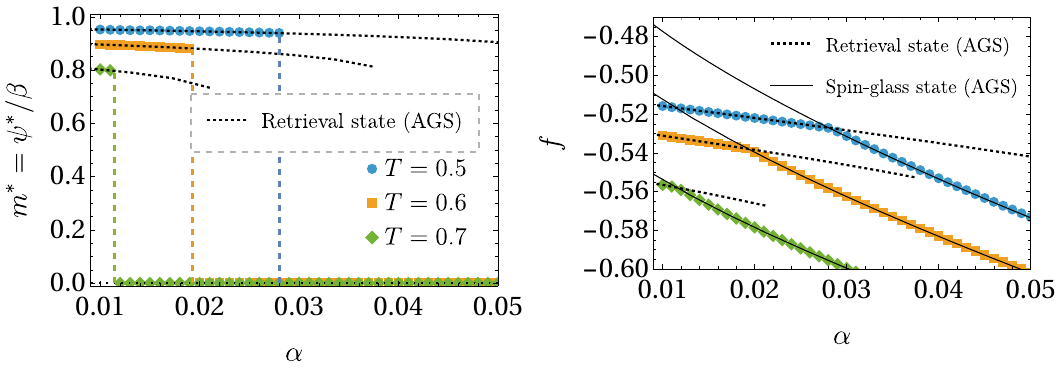}
    \caption{{\bfseries Equilibrium Mattis overlap and free energy at moderate temperatures.} Markers show the ABCHIM solution \eqref{eq:parisi}, and curves show the AGS predictions for $\alpha \in [0.01,0.05]$ at $T=0.5,0.6,0.7$. The AGS retrieval curves extend beyond the equilibrium transition into the metastable
    region, up to their spinodals where these fall within the plotted range. In the left panel, the vertical
    dashed lines mark the loads at which AGS retrieval states cease to be global minima of the free energy.
    In the right panel, dotted and solid curves give the AGS free energies of the retrieval and spin-glass
    branches, respectively.}
    \label{fig:RS_check1}
\end{figure*}

\section{Numerical study of the ABCHIM solution}
In this Section, we present our main results of ABCHIM Parisi formula \eqref{eq:parisi}. We first compare equilibrium observables with the AGS predictions at moderate temperatures, then follow the retrieval spinodal to low temperatures and examine the zero-temperature limit. The Supplementary Material describes the numerical procedures; the numerical setups are listed in SM, Sec. \ref{app:figure_setups}.

\subsection{Mattis overlap, free energy and overlap distributions at moderate temperatures}\label{sec:moderate_T}

We solve the ABCHIM formula \eqref{eq:parisi} at fixed temperature $T_R(\alpha)< T <1$ and vary the load
$\alpha$ across the ferromagnetic line. Below this line, the RS retrieval state is expected to minimize the
free energy. The Parisi solution should therefore reproduce the AGS magnetization, free energy and
single-atom overlap distribution. When entering the \emph{mixed} region, retrievals state are no longer global minima for the free energy, and spin glass becomes the equilibrium phase. Here, its RS solution is unstable
\cite{amit1985storing}, so we expect RSB corrections to the AGS predictions.
\par
\begin{figure}
    \centering
    \includegraphics[width=0.8\linewidth]{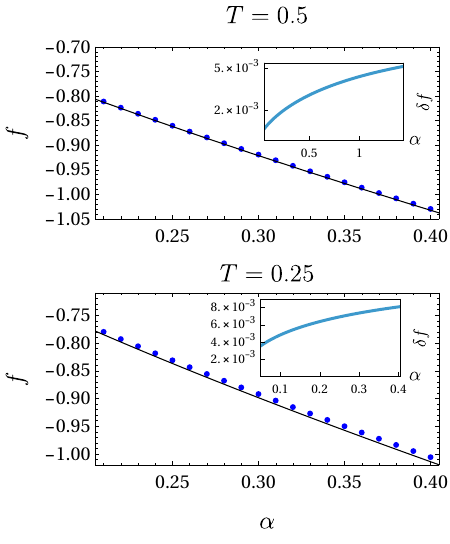}
    \caption{{\bfseries Spin-glass free energy from the ABCHIM formula \eqref{eq:parisi} and AGS theory.}
    The main panels compare the ABCHIM results (markers) with the AGS predictions (solid curves) for
    $\alpha \in [0.2,0.4]$ at $T=0.5$ (upper panel) and $T=0.25$ (lower panel). The insets show the relative
    gap $\delta f$ from just above the ferromagnetic transition to $\alpha\simeq1.4$ at $T=0.5$ and to
    $\alpha=0.4$ at $T=0.25$.}
    \label{fig:gap_spinglass}
\end{figure}

\medskip
\textit{\bfseries Free energy and Mattis overlap.} Figure~\ref{fig:RS_check1} compares the numerical results with AGS theory for $T=0.5,0.6,0.7$ and $\alpha \in [0.01,0.05]$ (setup O, see SM, Tabs. \ref{tab:S_setups} and \ref{tab:S_figures}). The equilibrium Mattis overlap closely follows the AGS retrieval profile at low loads (over all tested retrieval points of Fig.~\ref{fig:RS_check1}, $\vert m^*-m^{\rm AGS}\vert\le 8.1\cdot10^{-4}$, see SM Tab.~\ref{tab:S_retrieval}; notice that the value of the Parisi functional is insensitive to $m$ at first order near its maximum, hence $m^*$ is less accurate than the evaluation of the free energy). The equilibrium Mattis overlap drops to $m^*=0$ as the spin glass becomes the global minimum around the AGS ferromagnetic threshold (notice that in general $\alpha_F (T)\neq \alpha_F^{\rm AGS}(T)$).\footnote{At these temperatures, the RS retrieval solution is expected to give the equilibrium free energy on the ferromagnetic side of the transition, while the RS spin-glass solution is unstable. The two branches have equal free energy at $\alpha_F (T)$: RSB corrections to the spin-glass free energy are expected to shift their crossing to $\alpha_F(T) \ge \alpha_F^{\rm AGS}(T)$ (see footnote~\ref{fn:bound}) provided that the branches cross only once. Section~\ref{sec:storage_energy_T0}
quantifies this shift at $T=0$.} As for the free energy, it follows the AGS retrieval branch at low loads ($-3.7\cdot10^{-5}\le f-f^{\rm AGS}\le 1.1\cdot10^{-7}$ over the same retrieval points).\footnote{The only positive value lies below the outer tolerance of that point, see again SM Tab.~\ref{tab:S_retrieval}; the differences are not a quadrature effect and come mainly from the restriction of the measure to the mesh: at the worst point, a local refinement of the mesh reduces $\vert f - f ^{\rm AGS} \vert $ from $3.6\cdot 10^{-5}$ to $2.1 \cdot 10^{-6}$, see SM Secs. \ref{app:calibration} and \ref{app:adaptive}.} Further increasing the load, the free energy switches
continuously to the spin-glass branch at $\alpha=\alpha_F(T)$. To resolve the small differences between the
two theories on the spin-glass side of this crossing, Fig.~\ref{fig:gap_spinglass} compares their free
energies at $T=0.25,0.5$.
For each temperature, the comparison starts just above the ferromagnetic line and extends to higher loads.
The main panels show only $\alpha\ge0.2$, while the insets give the relative gap\footnote{Here, $f^{\rm AGS}$ is the AGS spin-glass branch, which is the RS equilibrium over the loads inspected in the insets.}
\[
\delta f =\Big|\frac{f-f^{\rm AGS}}{f^{\rm AGS}}\Big|.
\]
At $T=0.5$ (Fig. \ref{fig:gap_spinglass}, upper panel), although free energy closely follows the shape of the AGS branch, but the relative gap ranges from $10^{-3}$ to $5\cdot 10^{-3}$ over the loads studied; hence, the ABCHIM free energy lies above the AGS prediction, in agreement with the variational bound.\footnote{For each $(r,\psi)$, the unrestricted infimum satisfies $\inf_{\zeta} \mathcal J(\zeta) \le \inf_s\mathcal J(\delta_s)$, where $\mathcal J$ denotes the functional in \eqref{eq:parisi}. The RS ansatz restricts the minimization to single-atom measures. Taking the outer suprema gives $A\le A^{\rm AGS}$ and hence $f\ge f^{\rm AGS}$.\label{fn:bound}}\textsuperscript{,}\footnote{For the exact variational problem restricted to the numerical mesh, the free energy cannot exceed its unrestricted value, and refining a nested mesh cannot decrease it; the computed values on the spin-glass branch indeed increase with the number of mesh intervals. A local refinement of the mesh at $T=0.5$ raises $f$ by only $3$--$7\cdot 10^{-6}$ with respect to $n=32$ for $\alpha=0.05$--$0.2$, with a last increment of at most $10^{-6}$ (SM, Secs. \ref{app:calibration} and \ref{app:adaptive}). At $T=0.25$ the change between $n=12$ and $n=24$ is $0.7$--$2.0\cdot 10^{-5}$; the mesh therefore contributes much less than the gap. At both temperatures, refining the spatial and quadrature grids at fixed measure changes $f$ by at most $1.1\cdot10^{-7}$.} This gap is even more pronounced at lower temperatures -- $T=0.25$  (Fig. \ref{fig:gap_spinglass}, lower panel) -- and increases appreciably with load (from $\approx 4\cdot 10^{-3}$ near the ferromagnetic transition to $\approx 8\cdot 10^{-3}$ at $\alpha=0.4$). This positive gap is therefore consistent with RSB corrections which do not vanish under refinement, and indeed provides a lower estimate of their magnitude (provided the numerical errors of the solution are smaller than the gap itself).

\begin{figure}[h!]
    \centering
    \includegraphics[width=0.82\linewidth]{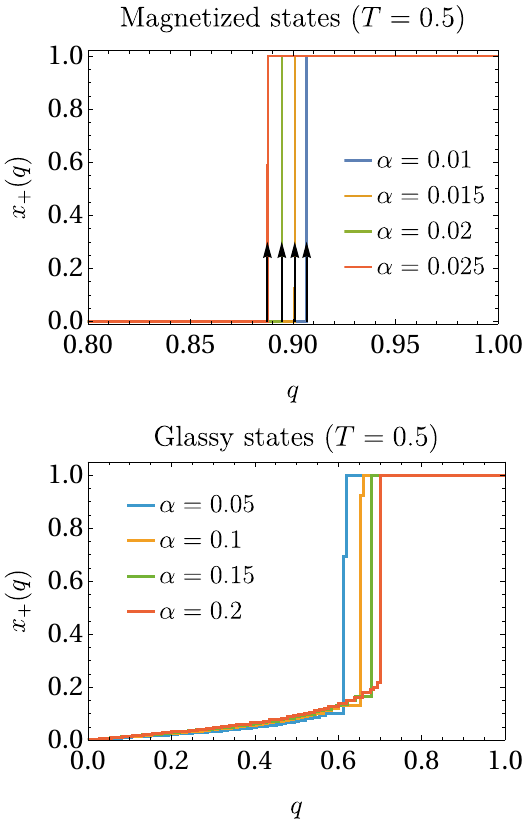}
    \caption{{\bfseries Estimated cumulative distribution $x_+(q)$ of the absolute Ising overlap at $T=0.5$.} The upper panel shows $\alpha=0.01,0.015,0.02,0.025$, below $\alpha_F(T)$, where the RS retrieval state is the expected global minimum, after two rounds of adaptive refinement of the mesh at fixed field (SM, Sec.~\ref{app:adaptive}). Black arrows mark the AGS overlap at each load. The lower panel shows $\alpha=0.05,0.1,0.15,0.2$, above the transition, on the spin-glass branch after two rounds of adaptive refinement of the mesh (SM, Sec. \ref{app:adaptive}): a single large jump at $q_{\rm EA}$ is preceded by small steps at lower overlap, consistent with a full-RSB picture. AGS instead predicts a single atom at the RS overlap.}
    \label{fig:overlap_distribution_T0.5}
\end{figure}
\begin{figure}[h!]
    \centering
    \includegraphics[width=0.82\linewidth]{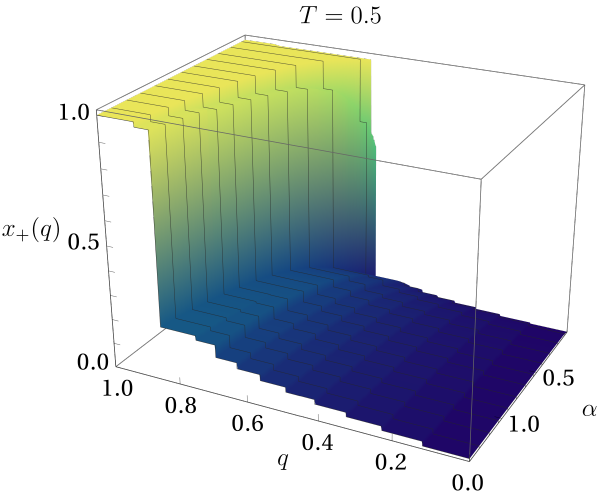}
    \caption{{\bfseries Illustrative dependence on the load of the cumulative distribution $x_+(q)$ (low resolution, fixed mesh).} The surface shows the reconstructed distribution $x_+(q)$ at $T=0.5$ as $\alpha$ varies from $0.01$ to $1.42$. It is computed at low resolution for illustrative purposes on a fixed mesh with $n=32$ intervals and the nominal map (Setup O): the principal jump may appear split between neighbouring nodes, and the mass below it is underestimated (compare Fig. \ref{fig:overlap_distribution_T0.5} and SM Tab. \ref{tab:S_adaptive_law}). The surface interpolates linearly between adjacent loads.}
    \label{fig:resume_overlap_distribution_T0.5}
\end{figure}
\par\medskip
\textit{\bfseries Ising overlap distribution.} The previous paragraph established that, at moderate $T$, the ABCHIM free energy is essentially RS at low load, while it slowly departs from AGS theory when crossing the ferromagnetic threshold, with the gap being not an artifact of the discretization of the measure $\zeta$. As an independent check (and to better inspect the nature of RSB above this threshold), we analyze the structure of the Ising overlap distribution $x_+(q)$. Fig.~\ref{fig:overlap_distribution_T0.5} shows the reconstructed distribution at $T=0.5$ on both sides of the ferromagnetic transition. Below $\alpha_F(T)$ ($\alpha=0.01,0.015,0.02, 0.025$), the sharp rise of $x_+(q)$ from 0 to 1 is concentrated near the AGS overlap (black arrows in the upper panel; notice that all atoms of the jump lie within $2.4\cdot10^{-4}$ of the AGS prediction). At this resolution level, each curve is consistent with the unit step predicted for the RS retrieval state.\footnote{On a fixed mesh, the RS atom can be split between two neighbouring nodes, producing two jumps separated by the local node spacing in $q$, of order $10^{-4}$; after refinement the separation is $1.6$–$6.8\cdot10^{-5}$ (SM, Tab.~\ref{tab:S_retrieval_control}).} 
Above $\alpha_F(T)$ ($\alpha=0.05,0.1,0.15,0.2$), on the fixed meshes the jump appears split between two neighbouring nodes, and the mass below it depends on the resolution (SM, Tabs. \ref{tab:S_overlap_mesh} and \ref{tab:S_overlap_mass}).\footnote{This is somewhat expected on a fixed mesh, where atoms can only sit on the nodes and a continuous component is represented by steps; the changes are compatible with a discretization error decreasing with the mesh spacing.} We therefore refine the mesh locally on the spin-glass branch (SM, Sec. \ref{app:adaptive}). The outcomes for the resulting refined distributions are reported in the lower panel of Fig. \ref{fig:overlap_distribution_T0.5}. The refinement rule, as well as the numerical evidence of its effectiveness, are discussed in SM, Sec. \ref{app:adaptive}.\footnote{In summary, under refinement: (i) the two parts of the jump approach each other with the local node spacing, while their centroid $\bar q_{\rm EA}$ moves by at most $4\cdot 10^{-3}$, and a first-order optimality test indicates that mass would move to a point between them, as expected for a single atom lying between two nodes; (ii) the mass carried by each low-overlap node decreases in proportion to the node spacing, while the distribution function on $0.1 \le q \le 0.4$ changes by at most $5.5\cdot 10^{-4}$, as expected for a continuous density; (iii) the mass below the jump increases to $0.10,0.13,0.17$ and $0.20$ at $\alpha =0.05$--$0.2$ and remains a lower estimate.} From the reconstructed $x_+(q)$, we see that a large jump at higher $q$ carrying most of the probability mass is preceded by many small steps at low overlap,\footnote{The loads $\alpha=0.1,0.15,0.2$ lie beyond the spinodal, in the pure spin-glass region. The spin-glass branch gives the equilibrium overlap distribution in both this region and the mixed region. At $T=0.5$, the ferromagnetic transition lies at $\alpha\approx 0.028$, and the field search selects $\psi^*=0$ at all four loads. At $\alpha=0.05$ the spin-glass free energy lies 0.031 below the AGS retrieval one.} and the location of the jump shifts to higher overlap as the load is increased. As a supplementary check, the same grid refinement is applied to the retrieval points of the upper panel leaves no mass outside the jump (below $10^{-15}$). This suggests that the low-overlap component of the spin-glass branch is not produced by the refinement procedure (SM, Sec. \ref{app:adaptive} and Tab. \ref{tab:S_retrieval_control}). Further, on a coarse fixed mesh, the retrieval jump can be split between a pair of atoms on neighbouring nodes, as at all four points tested; under refinement the two atoms approach each other, and their centroid ends within $2\cdot10^{-4}$ of the AGS overlap. The large jump in the spin-glass distribution behaves similarly: the distance between its two atoms shrinks with the local node spacing while their centroid moves by at most $4\cdot 10^{-3}$, consistent with the two atoms merging into a single jump at $q=q_{\rm EA}$ upon mesh refinement (this should be the case of $\alpha=0.05,0.1$ in lower panel of Fig. \ref{fig:overlap_distribution_T0.5}). Combined with the free-energy analysis above, these results indicate that at moderate temperatures the Hopfield model passes from a replica-symmetric retrieval state to a spin-glass phase with full RSB: the free energy lies above the RS prediction by much more than the numerical error, and the overlap distribution develops a single atom at $q_{\rm EA}$ and a continuous low-overlap part. Just below the jump, however, the refined measures still leave a small region without mass, whose width shrinks under refinement (from $\simeq 0.12$ to $0.02$--$0.05$ in $q$) but does not vanish except at $\alpha=0.2$; its edge moves up under refinement. Whether the continuous component extends up to $q_{\rm EA}$, as in the Sherrington-Kirkpatrick model \cite{parisi1980order}, remains to be established with future analysis.
\par\medskip
To conclude this section, in Fig.~\ref{fig:resume_overlap_distribution_T0.5} we report a low-resolution overview over a wider range of loads, showing the reconstructed distribution $x_+(q)$ on the fixed mesh for $\alpha\in[0.01,1.42]$ at $T=0.5$. Across the ferromagnetic transition, $q_{\rm EA}$ drops from its retrieval value ($\simeq0.89$ at $\alpha=0.02$) to its spin-glass value ($\simeq0.62$ at $\alpha=0.05$). As $\alpha$ increases further, the jump moves towards $q=1$, with the continuous component gradually gaining probability mass.

\begin{figure}[h!]
    \centering
    \includegraphics[width=0.9\linewidth]{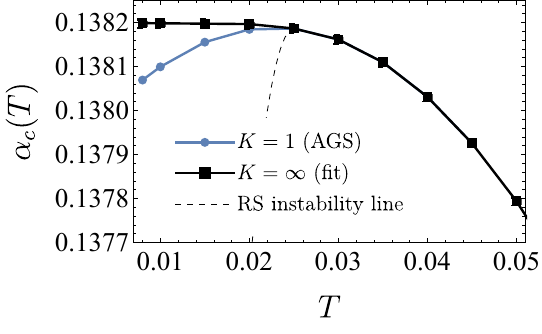}
    \includegraphics[width=0.9\linewidth]{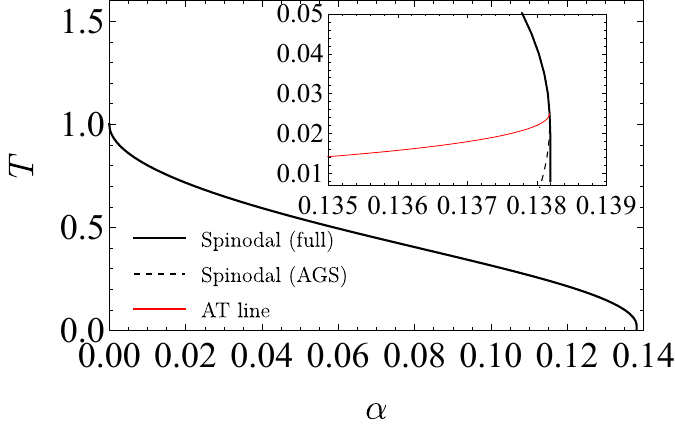}
    \caption{{\bfseries Critical storage capacity for $0<T<1$.} The upper panel compares the AGS critical
    capacity (blue circles) with the $K=\infty$ extrapolation (black squares). The dashed curve marks the
    instability of the RS retrieval solution. The lower panel shows the full-RSB spinodal (solid black), the
    AGS spinodal (dashed black) and the AT line (red). The inset resolves the difference between the two
    spinodals at $T\le 0.08$.}
     \label{fig:critical_alpha}
\end{figure}
\par\medskip

\subsection{The full-RSB retrieval spinodal for $0<T<1$}\label{sec:spinodal}

At each temperature, we determine the spinodal in the $(\alpha,T)$ plane by solving
$\lambda(\alpha_c(T),T)=0$ for the critical load, as described in Sec.~\ref{sec:observables}. For $T\ge 0.05$, which lies entirely above the crossing of the AT line with the spinodal ($T\simeq 0.025$), we use a single mobile atom, i.e. the RS form of the measure, as a fast predictor, with a temperature step $\delta T=5\cdot 10^{-3}$. Its critical capacity agrees with the AGS one within about $3\cdot 10^{-12}$ (with load brackets of width $\mathcal O(10^{-7})$); this agreement is expected (the one-atom functional solves the AGS saddle-point equations). RS optimality is then tested separately: at both endpoints of the final load bracket, at every temperature, the one-atom solution passes first-order checks of the complete discretized Parisi functional, on a coarse and on a fine mesh, against the transfer of mass to additional support nodes, together with checks of competing radial maxima (SM, Sec. \ref{app:spinodal:generic}). A multi-atom solver, available when these checks fail, was never needed. The checks provide numerical evidence for RS optimality near the retrieval spinodal at these temperatures.\footnote{Being local and on a finite mesh, however, they do not exclude a distant multi-atom solution.}
For $T< 0.05$, where the spinodal is sensitive to RSB effects, optimization over the full space $\mathbb P_{<1}$ of measures $\zeta$ is essential but computationally expensive. To deal with RSB effects along the spinodal, we therefore compute $\alpha_c^{(K)}(T)$ with $K$ atoms, from $K=1$ (RS) to $K=6$ (5RSB) -- $K\ge 2$ atoms corresponding to $K-1$ steps of replica symmetry breaking. From these results, we extrapolate to $K=\infty$ using three models: constant,
$\alpha_c^{(K)}(T)=\alpha^{(\infty)}_c(T)$, fitted with data $K\ge 2$; geometric,
$\alpha_c^{(K)}(T)=\alpha^{(\infty)}_c(T)+c \rho^K$ with $\vert \rho \vert <1$; power-law,
$\alpha_c^{(K)}(T)=\alpha^{(\infty)}_c(T)+c K^{-p}$ with $p>0$. The latter two fitted using all data points. We discard fits with parameters outside or close to the boundary of the admissible region, including geometric fits with
$\vert \rho\vert \ge 0.998$ and power-law fits with $p<0.002$ or $p>40$. For each remaining fit, we compute the residual root-mean-square error $\mathrm{rms} = \sqrt{{\rm RSS}/(N_{\rm data}-n_{\rm par})}$, where $\rm RSS$ is the residual sum of squares, $N_{\rm data}$ is the number of observations and $n_{\rm par}$ is the number of fitted parameters. We retain only fits satisfying $\mathrm{rms}< 3{\rm rms}_{\rm \min}$, where $\mathrm{rms}_{\rm \min}$ is the smallest such error among the admissible fits. When several fits are accepted, we perform a weighted mean of their extrapolated capacities, with weights proportional to the inverse squared rms,\footnote{For each retained fit, $\sigma_i={\rm rms}_i\times {[(J_i^\top J_i)^{-1}]_{aa}^{1/2}}$, where $J_i$ is the Jacobian with respect to the model parameters and $a$ indexes $\alpha_{c,i}^{(\infty)}$. The squared fit uncertainty $\sigma_{\rm fit}^2=(\sum_iw_i\sigma_i)^2+\sum_iw_i(\alpha_{c,i}^{(\infty)}-\alpha_c^*)^2$ includes the spread among the extrapolated capacities. At each data point, the total squared uncertainty is $\sigma_{\rm tot}^2=\sigma_{\rm fit}^2+(\alpha_c^{(6)}-\alpha_c^{(5)})^2+\sigma_{\rm disc}^2$. The second term is a conservative estimate of the truncation error in $K$. The term $\sigma_{\rm disc}= \max_{K\ge 3} \vert \alpha_c ^{(K+1)}-\alpha_c ^{(K)}\vert$ is an empirical proxy for the residual variation in $K$, not a measured discretization error. We omit the error bars because $\sigma_{\rm tot}\lesssim 2.3\cdot 10^{-6}$ lies well below the symbol size.}
$$
\alpha_c^* (T)= \sum_{i \in {\rm fits}}w_i \alpha_{c,i}^{(\infty)}(T),\qquad w_i = \frac{{\rm rms}_i^{-2}}{\sum_{j\in {\rm fits}}{\rm rms}_j^{-2}}.
$$
As a test, we apply this extrapolation procedure at higher temperatures, $0.35\le T\le0.95$, where AGS theory holds. There all finite-$K$ solutions collapse onto a single active atom, their values coincide with the single-atom value within $\max_{K\ge2}|\alpha_c^{(K)}(T)-\alpha_c^{(1)}(T)|\le10^{-7}$ (comparable with the width of the bisection brackets), and the $K=\infty$ extrapolation differs from the single-atom value by at most $2.5\cdot10^{-8}$ and from the AGS critical capacity by at most $6.4\cdot10^{-8}$.\footnote{The difference from AGS is already present in the single-atom value (up to $6.2\cdot10^{-8}$), which lies outside the bisection brackets: it reflects the discretization of the solver, not the extrapolation.}
The upper panel of Fig.~\ref{fig:critical_alpha} compares these extrapolations with the $K=1$ critical capacity.\footnote{The computational cost of estimating $\alpha_c^{(K)}(T)$ limits each fit to six observations and leaves few degrees of freedom. The error budget accounts for this limitation. We plan to refine the analysis in future work.} The two estimates agree for $T\gtrsim 0.025$, down to the point where the AT line meets the spinodal. Below this temperature, the AGS retrieval solution becomes unstable and $\alpha_c ^{\rm AGS}(T)$ exhibits reentrance. Within numerical accuracy, the extrapolated $K=\infty$ critical capacity remains non-increasing in $T$ throughout the range studied, down to $T=0.008$. The lower panel of Fig.~\ref{fig:critical_alpha} shows the full spinodal obtained by joining the direct estimates for $T\ge 0.05$
to the extrapolated values for $T< 0.05$.
\par\medskip
The low-temperature spinodal gives a first estimate of the zero-temperature storage capacity. We fit the full-RSB data for $T\le0.02$ (i.e. below the crossing with the AT line where the AGS theory no longer describes the spinodal). The power-law fit $\alpha_c^{(\infty)} (T)=\alpha_c^{(\infty)} (T=0)+b T^\chi$ gives $\alpha_c(T=0)=0.138\,198\,7(10)$, with the formal fit error in parentheses.\footnote{With four points and three parameters the exponent is not determined ($\chi =2.3\pm 2.4$), and the error does not include the dependence on the model. At $T=0.02$, the finite-$K$ data are not monotone in $K$, which enlarges the uncertainty of that point. An exponential fit gives a value within the same uncertainty.}\textsuperscript{,}\footnote{We extrapolate only the full-RSB branch to $T\to0$. Finite-$K$ solutions remain unstable at $T=0$ and their critical load may exhibit reentrance below the temperatures studied here. For the full-RSB solution, no such reentrance is expected.} Section~\ref{sec:storage_energy_T0} compares this estimate with earlier results and with the estimate from
the $T=0$ functional (Table~\ref{tab:alphac-T0_comparison}).

\subsection{Energy per spin and storage capacity at $T=0$} \label{sec:storage_energy_T0}

\begin{figure}[h!]
    \centering
    \includegraphics[width=0.95\linewidth]{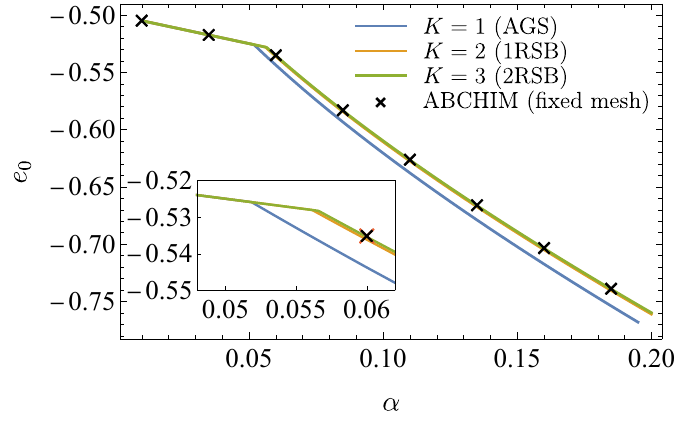}
    \caption{{\bfseries Ground-state energy per spin.} The solid curves show the zero-temperature energy $e_0$ as a function of the load for $K=1,2,3$. The crosses show a free profile estimate on a fixed mesh of 64 cells (eight loads, all grid-converged).}
    \label{fig:e0_analysis}
\end{figure}

Our first use of the proposed zero-temperature functional (Sec.~\ref{sec:observables}) is to compute the ground-state energy per spin, following the same variational procedure as for the free energy at $T>0$. Figure~\ref{fig:e0_analysis} compares the results for $K=1,2,3$ atoms in the discretization of the Parisi measure $\zeta$ (RS, 1RSB and 2RSB, respectively) with the full-RSB estimate.

\par
\begin{figure}[h!]
    \centering
    \includegraphics[width=1\linewidth]{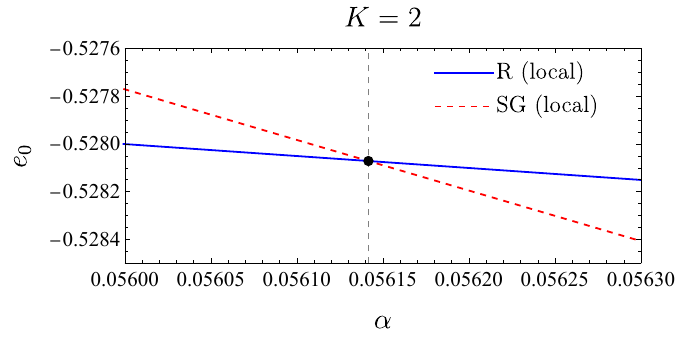}
    \caption{{\bfseries Estimate of $\alpha_F(T=0)$ for $K=2$.} The solid curve shows the 1RSB energy $e_0$
    on the retrieval branch ($m^*>0$, R) and the dashed curve shows the energy on the spin-glass branch ($m^*=0$,
    SG). Each curve extends into the region where the corresponding branch is metastable. The black dot marks
    the ferromagnetic threshold $\alpha_F(T=0)$, estimated by interpolating the energy difference
    $\Delta_2 e_0(\alpha)$ near its zero.}
    \label{fig:alpha_F_0_K2}
\end{figure}

\medskip
On the retrieval branch, the energy is independent of $K$ within numerical accuracy.\footnote{The RSB corrections are controlled by the fraction of spins with vanishing local field, which is exponentially small in $1/\alpha$. The resulting energy shifts are too small to resolve in Fig.~\ref{fig:e0_analysis}.} On the spin-glass branch, the largest correction occurs at the first RSB step. The $K=2$ and $K=3$ curves nearly coincide even
in the inset, and the fixed-mesh estimates (in which the functional order parameter is piecewise constant on 64 fixed cells and its 64 levels are optimized) lie close to the $K=3$ curve, suggesting that 2RSB already captures most of the RSB corrections to the ground-state energy. The inset also shows how RSB shifts the ferromagnetic threshold $\alpha_F(T=0)$ from $\approx 0.0519$ (RS) to $\approx 0.0566$ (2RSB). Similarly to the free energy at $T>0$, the spin-glass energy is bounded below by the AGS value (footnote~\ref{fn:bound}). Near the crossing, the computed spin-glass energy lies strictly above its AGS value, while the change on the retrieval branch is negligible. The two branches therefore cross at $\alpha_F(T=0)> \alpha_F^{\rm AGS}(T=0)$. To locate the crossing for each $K=1,2,3$, we follow both branches through the transition. The retrieval branch is only local minima just above the threshold and the spin-glass branch just below it. We then evaluate their energy difference $\Delta_K e_0(\alpha) = e_0 ^{m^*>0}(\alpha)-e_0 ^{m^*=0}(\alpha)$ near the expected transition. Once the difference changes sign, we interpolate to locate its zero.\footnote{To check sensitivity to the interpolation order, we use a linear interpolant through the two points bracketing the zero of $\Delta_K e_0$ and a cubic interpolant through four points around the root. The two estimates always differ by less than $3.1\cdot 10^{-7}$.} Figure~\ref{fig:alpha_F_0_K2} illustrates the crossing for $K=2$, and Table~\ref{tab:alphaF-T0} gives the estimates through 2RSB. The shift from 1RSB to 2RSB is about one tenth of the shift from RS to 1RSB. These two increments suggest $\alpha_F(T=0)\approx0.0566$ in the full-RSB limit, although they only provide a rough estimate.

\begin{table}[h!]
  \renewcommand{\arraystretch}{1.}
   \caption{\normalfont {\bfseries Ferromagnetic threshold $\alpha_F(0)$ up to 2RSB.} At each level,
   $\alpha_F(T=0)$ is the load at which the retrieval and spin-glass branches have equal energy $e_0$.}
  \centering
  \begin{tabular*}{0.9\linewidth}{@{\extracolsep{\fill}}lccc@{}}
    \toprule
    & \multicolumn{3}{c}{\textbf{Estimate}} \\
    \cmidrule(l){2-4}
    & \textbf{RS} & \textbf{1RSB} & \textbf{2RSB} \\
    \midrule
    $\alpha_F(T=0)$ & $0.051\,854$ & $0.056\,142$ & $0.056\, 583$ \\
    \bottomrule
  \end{tabular*}
  \label{tab:alphaF-T0}
\end{table}
\par
\begin{figure}[h!]
    \centering
    \includegraphics[width=0.95\linewidth]{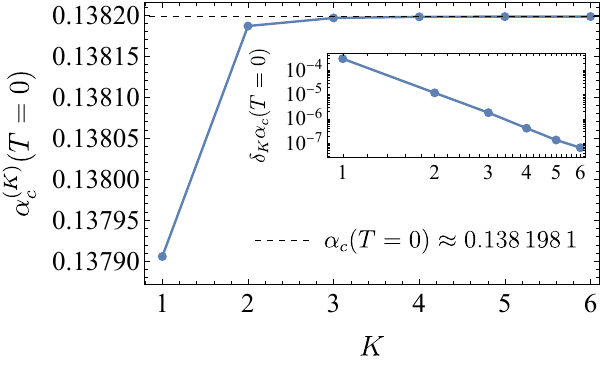}
    \caption{{\bfseries Critical storage capacity at $T=0$.} The main panel shows the critical capacity as a
    function of the number $K$ of atoms in the Parisi measure $\zeta$, computed as described in
    Sec.~\ref{sec:observables}. The horizontal dashed line gives the $K=\infty$ extrapolation obtained with
    the fitting procedure used at $T>0$ (Sec.~\ref{sec:spinodal}). The inset shows the distance
    $\delta_K\alpha_c(T=0)=\alpha_c(T=0)-\alpha_c^{(K)}(T=0)$ from the extrapolated limit on logarithmic
    axes. The decay is consistent with a power law in $K$ (a power-law fit gives $p\approx 4.65$). At     the largest $K$, $\delta_K\alpha_c$ is comparable to the uncertainty in the extrapolated limit.}
    \label{fig_alpha_c_0_vs_K}
\end{figure}

\medskip
We now turn from the equilibrium crossing to the load at which the retrieval branch disappears. Estimating
this zero-temperature critical storage capacity without assuming a form for the Ising overlap distribution
has been a longstanding problem. The Parisi formula~\eqref{eq:parisi} and its proposed zero-temperature
limit~\eqref{eq:T0_limit_main} make such an estimate possible. Applying the same procedure as at low
positive temperatures, we compute the critical storage capacity for $K=1,\dots,6$ and use the fits described
in Sec.~\ref{sec:spinodal} to extrapolate $\alpha_c(T=0)$ to $K=\infty$. Figure~\ref{fig_alpha_c_0_vs_K}
shows the finite-$K$ estimates and the extrapolated limit (black dashed line).
Table~\ref{tab:alphac-T0_comparison} compares the results of Ref.~\cite{steffan1994replica} with our
estimates from the $T\to 0$ extrapolation and the $T=0$ functional.

\begin{table*}[t]
  \renewcommand{\arraystretch}{1.15}
  \caption{\normalfont {\bfseries Critical storage capacity at zero temperature.} Estimates from Steffan and
  K\"uhn~\cite{steffan1994replica}, from the $T\to0$ extrapolation of the full-RSB spinodal
  (Sec.~\ref{sec:spinodal}), and from the zero-temperature functional (Sec.~\ref{sec:storage_energy_T0}).
  For the zero-temperature functional, we extrapolate in $K$ to obtain the full-RSB value. We extrapolate in
  $T$ only for the full-RSB spinodal because finite-$K$ ($K\ge 2$) solutions may exhibit reentrance below the
  temperatures studied. ${}^\dagger$ For $K=1$ (AGS), we extrapolate to $T=0$ with the weighted mean of the retained polynomial fits on $T\le0.045$ (quartic and quintic, among quadratic to quintic models), with the same criterion used for the $K$ extrapolation; the result reproduces the exact RS value $0.137\,905\,566$ within $5\cdot10^{-9}$. At very low $T$ the fitted curves are dominated by their linear term, consistently with the non-vanishing RS entropy.}
  \centering
  \begin{tabular*}{0.85\textwidth}{@{\extracolsep{\fill}}lcccc@{}}
    \toprule
    & \textbf{RS} & \textbf{1RSB} & \textbf{2RSB} & \textbf{Full RSB} \\
    \midrule
    Steffan and K\"uhn~\cite{steffan1994replica} & $0.137\,905\,566$ & $0.138\,186\,489$ & $0.138\,187\,733$ & -- \\
    $T\to0$ extrapolation (Sec. \ref{sec:spinodal})                    &\, $0.137\, 905\, 571 ^\dagger$& -- & -- & $0.138\,198\,7(10)$ \\
    $T=0$ functional (Sec. \ref{sec:storage_energy_T0})                         & $0.137\, 905\,567$ & $0.138\,186\, 484$ & $0.138\,196\, 327$ & $0.138\,198\,1(14)$ \\
    \bottomrule
  \end{tabular*}
  \label{tab:alphac-T0_comparison}
\end{table*}

At $T=0$, the finite-$K$ capacities increase monotonically towards the extrapolated limit. Our full-RSB
estimate is larger than the maximum of the AGS spinodal, $\max_{0<T<1}\alpha^{\rm AGS}_c (T)\approx 0.138\,188\,5$. At 1RSB our estimate differs from that of Steffan and K\"uhn~\cite{steffan1994replica} by only $5\cdot 10^{-9}$. At 2RSB, instead, the difference is $\approx 8.6\cdot 10^{-6}$ (relative discrepancy $\approx 6\cdot 10^{-5}$), more than our load resolution and the estimated effect of the spatial discretization. The authors of \cite{steffan1994replica} regard their 2RSB results as less precise than the 1RSB ones (Tab. \ref{tab:alphac-T0}); nevertheless, the origin of this discrepancy remains open and requires further investigation. Our two full-RSB estimates at $T=0$ agree within their uncertainties. Both use the same criterion to locate the spinodal, but they reach zero temperature by different routes. The finite-temperature calculation requires two successive extrapolations, first in $K$ and then in $T$. The direct calculation starts from the proposed $T=0$ functional, whose derivation from the $\beta\to\infty$ limit still lacks a rigorous proof. The agreement therefore provides a consistency check on both procedures.

\subsection{Entropy per spin at zero temperature: preliminary results}\label{sec:zeroT_entropy}

\begin{figure}[h!]
    \centering
    \includegraphics[width=\linewidth]{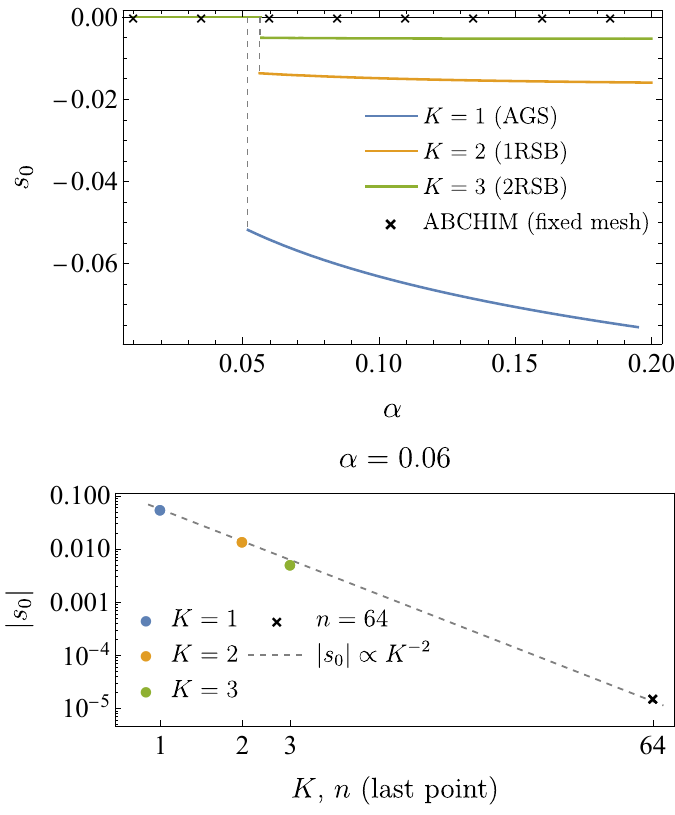}
    \caption{{\bfseries Entropy per spin at $T=0$.} The upper panel shows $s_0$ versus $\alpha$ for
    $K=1,2,3$ (markers) and for the fixed-mesh calculation (crosses, 64 cells). The dashed curves
    trace the spin-glass branch at fixed $\psi=0$. The lower panel shows $|s_0|$ versus the number of atoms $K$ at $\alpha=0.06$, just above the ferromagnetic threshold, for $K=1,2,3$ and $n=64$ (the number of cells in the fixed mesh, not the number of atoms in the resulting distribution). The dashed line $\propto K^{-2}$, normalized at $K=2$, is a visual guide and not a fit; the abscissa of the fixed-mesh point is conventional, and its value is exploratory, since the identity used to compute $s_0$ is not controlled on a fixed mesh (SM, Sec. S9).}
    \label{fig:s0_analysis}
\end{figure}

The entropy per spin $s_0$ provides a further physical check on the ABCHIM Parisi formula~\eqref{eq:parisi}.
Using the numerical scheme in App.~\ref{app:T0_entropy_StK}, we first compute the equilibrium entropy at
$K=1,2,3$ (RS, 1RSB and 2RSB, respectively). At low loads, the RS retrieval solution has a small negative
entropy (Fig.~\ref{fig:s0_analysis}). Its sign makes the RS solution unphysical at $T=0$, while its small
magnitude reflects the weakness of RSB effects on retrieval. Indeed, the susceptibility $C$ is exponentially
small in $1/\alpha$, and $s_0\simeq-\alpha C^2/4$.
\par\medskip
As the load increases through the ferromagnetic threshold, the equilibrium solution switches to the
spin-glass branch, where RSB corrections are heavier, and the entropy jumps to more negative values. This jump persists for $K=1,2,3$, although each additional RSB step reduces the magnitude of the spin-glass entropy (by a factor of about 4 at the first step, and about 3 at the second). These results suggest that a finite number of steps does not suffice to describe the spin-glass phase. Above the threshold, the spin-glass values come from an independent calculation at $\psi=0$ on a finer grid of loads (SM, Sec. \ref{app:T0_energy}).\footnote{An independent evaluation of $C$ from the density of the terminal effective field confirms the $K=2,3$ entropies within $0.3\%$; the $K=3$ values vary by a few percent with the spatial resolution, see SM, Sec. \ref{app:T0_entropy_StK}.} At selected loads we also compute the equilibrium entropy on a fixed mesh of 64 cells. At $\alpha=0.06$ (lower panel of Fig.~\ref{fig:s0_analysis}), the fixed-mesh value is $\vert s_0 \vert \simeq 1.6\cdot 10^{-5}$, more than two orders of magnitude below its $K=3$ value. This value is exploratory: the calculation supports a strong decrease of $\vert s_0 \vert$ beyond $K=3$, compatible with a vanishing full-RSB entropy, but not an accurate estimation of its value.\footnote{On a fixed mesh, the overlap breakpoints cannot move, and the identity behind Eq. \eqref{eq:s0} is not controlled: an independent evaluation of $C$ from the density of the terminal effective field differs from the value obtained from the saddle parameters by about $45\%$ at $\alpha=0.085$ (see SM, Sec. \ref{app:T0_entropy_StK}).}
\par
\begin{figure}[h!]
    \centering
    \includegraphics[width=\linewidth]{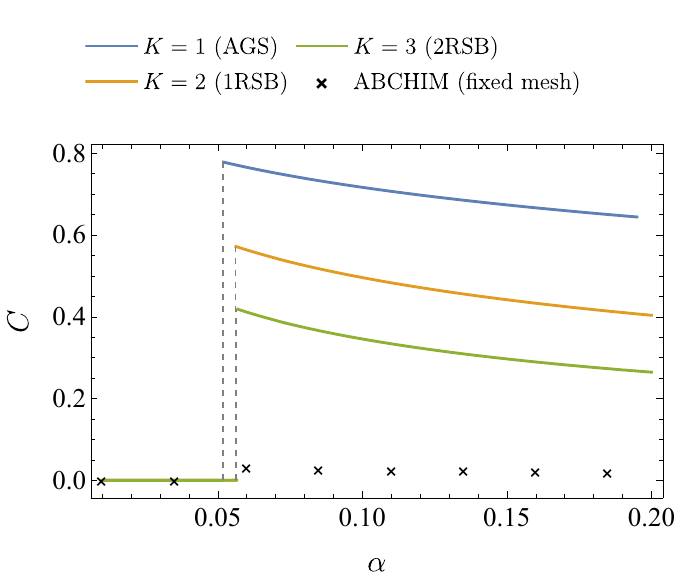}
    \caption{{\bfseries Susceptibility at $T=0$.} The solid curves show the rescaled susceptibility $C$ as a function of $\alpha$ for $K=1,2,3$. The crosses show the fixed-mesh estimate (64 cells). For this estimate, $C\lesssim 3.2\cdot10^{-2}$ throughout the range studied, with the largest value just above the ferromagnetic threshold. $C$ is obtained from the saddle parameters, $C=1-1/(v^2 \Delta)$; the fixed-mesh values are exploratory (SM, Sec. \ref{app:T0_entropy_StK}).}
    \label{fig:C_analysis}
\end{figure}

\medskip
Equivalently, the entropy can be read through the rescaled susceptibility $C=1-1/(v^2\Delta)$, which is computed from the same saddle quantity (it is therefore not an independent check). The entropy $s_0$ decreases strictly with
$C$, vanishes at $C=0$, and is negative for every positive $C$ in its domain. Figure~\ref{fig:C_analysis} shows $C$ as a function of $\alpha$ for the same values of $K$. At low loads, $C$ is close to zero, consistent with the small RSB corrections on the retrieval branch. At the transition to the spin-glass phase, $C$ jumps to a positive value that decreases as $K$ increases. On the $64$-cell fixed mesh (black crosses), $C$ approaches zero over the range studied. Its largest value, $\approx 3.2\cdot10^{-2}$, occurs just above the ferromagnetic threshold (again, these fixed-mesh values are exploratory, for the reason given above).

\section{Discussion and future directions}\label{sec:conclusions}

The Parisi formula recently established by ABCHIM~\cite{ali2026free} makes it possible, for the first time,
to quantify full-RSB effects in the Hopfield model without assuming a form for the Ising overlap
distribution. To solve the variational problem for the limiting free energy, we discretize the Parisi
measure and increase the number of atoms. We apply the same approach to the proposed zero-temperature
functional.
\par\medskip
At finite temperature, we quantify the free-energy gap relative to AGS theory and reconstruct the Ising overlap distribution where the RS spin-glass solution is unstable. In this region the optimized Parisi measure departs from its single-atom RS form. The reconstructed distribution of the absolute Ising overlap is consistent with a continuous component and a large atom at $q=q_{\rm EA}$, although its detailed shape is not yet converged in the discretization of the measure.

At zero temperature, extrapolating the results of the proposed functional in $K$ gives $\alpha_c(T=0)=0.138\,198\,1(14)$. Extrapolating the full-RSB spinodal from positive temperatures gives a compatible value. The capacity exceeds both the AGS estimate and the established finite-step RSB estimates. The ferromagnetic threshold also increases, from $\alpha_F^{\rm AGS}(T=0)\simeq0.0519$ to $\alpha_F(T=0)\simeq0.0566$ at 2RSB. The second RSB step shifts this threshold by about one tenth as much as the first.

The zero-temperature entropy per spin is negative at finite RSB order. The numerical results are compatible with its vanishing in the full-RSB limit together with the rescaled susceptibility $C\to0$. At the reference load, an exploratory calculation on a fixed mesh of 64 cells gives $\vert s_0 \vert$ more than two orders of magnitude below its 2RSB value. Taken together, these tests show that the numerical solution of the ABCHIM formula is consistent with the known physical properties of the Hopfield model examined here.
\par\medskip
Besides the refinement of the present analysis, two main questions remain open. Our 2RSB critical capacity differs from the value reported by Steffan and K\"uhn~\cite{steffan1994replica} by more than our load resolution and the estimated effect of the spatial discretization. The source of that discrepancy remains to be determined. The agreement between the two zero-temperature estimates also leaves open the mathematical question of justifying the $\beta\to\infty$ limit of the Parisi formula. We plan to compare the predictions of the formula with extensive numerical simulations of the Hopfield model and to extend our numerical scheme to other associative-memory models that admit a Parisi-type variational
principle.

\section*{Additional information}

The present manuscript constitutes a preliminary version of a forthcoming paper.
\par\medskip
{\bfseries Computing resources.} The authors performed part of the calculations on \emph{Lagrange}, the multi-GPU server of the Department of Mathematics ``Guido Castelnuovo'', Sapienza Universit\`a di Roma. The server has 4 NVIDIA H100 GPUs, 2 AMD EPYC 9224 processors (48 cores in total) and 768~GB of RAM. We thank the Department's Centro Calcolo and the Commissione Calcolo for granting access to the facility.

\par\medskip
{\bfseries Data availability.} The authors will make the numerical solver for the Parisi formula and the tools needed to reproduce our results publicly available in a GitHub repository after this preprint appears. All data generated in this study can be reproduced with the code.

\par\medskip

{\bfseries AI statement.} The authors designed the code, which was implemented and calibrated through successive interactions with Claude (Fable 5.1/Opus 5.5, Anthropic) and Codex (ChatGPT-6.1 Sol, OpenAI). The authors used OpenAI Codex for code optimization and debugging, then validated the implementation themselves through extensive numerical checks. The AGS replica-symmetric formula was implemented independently in Wolfram Mathematica 15.0. The authors interacted with Codex and Claude for drafting the algorithmic documentation and the calibration setups in the Supplementary Material from the final code. They also designed the extensive numerical analysis. The authors used Claude (Opus 5.5, Anthropic) for reviewing the draft and refining the fitting and error-analysis procedures. The authors thoroughly checked and revised the results, for which they take full responsibility.

\section*{Acknowledgments}

We are deeply grateful to Adriano Barra, Elena Agliari and Linda Albanese for helpful discussions. AF acknowledges support from Sapienza Università di Roma (RM124190CB1269EB) and GNFM-INdAM.

\bibliographystyle{IEEEtran}
\bibliography{biblio}   

\startsupplement

\begin{center}
{\Large\bfseries Supplementary Material for\\[2pt]
``Towards equilibrium physics of the Hopfield model: Preliminary results on numerical solution of the Parisi formula''}\\[10pt]
{\large Andrea Alessandrelli and Alberto Fachechi}
\end{center}
\vspace{6pt}

\section{Numerical evaluation of the ABCHIM formula}\label{app:numerics}

This section describes the algorithm that we use to evaluate the variational formula \eqref{eq:parisi} at
fixed load $\alpha$ and inverse temperature $\beta$. We first rewrite the formula as a sequence of nested
optimization problems. We then give an exact finite-dimensional representation of the functional for atomic
measures, prove the structural properties that the algorithm relies on, and finally describe each numerical
step. The parameters of the numerical setup are denoted by symbols; their values for each figure are listed in
Sec.~\ref{app:figure_setups}.

\subsection{Variational problem and order of optimization}\label{app:numerics:order}

For fixed $\alpha,\beta>0$ and zero physical field we write
\begin{equation}\label{eq:S_nested}
 A(\alpha,\beta)=\sup_{0\le\psi\le\beta}\mathcal P(\psi),
 \qquad
 \mathcal P(\psi)=G_{\alpha,T}(\psi)-\frac{\psi^2}{2\beta},
 \qquad
 G_{\alpha,T}(\psi)=\sup_{r>0}V(r,\psi),
\end{equation}
where
\begin{equation}\label{eq:S_inner}
 V(r,\psi)=\inf_{\zeta\in\mathbb P_{<1}}\mathcal J(r,\psi;\zeta),
 \qquad
 \mathcal J(r,\psi;\zeta)=\alpha R(r)+P_a(\zeta,\psi)+\alpha E(\zeta),
 \qquad
 a=\frac{\alpha\beta r^2}{2},
\end{equation}
and $R$, $P_a$ and $E$ are defined in \eqref{eq:parisi}--\eqref{eq:entropy-term}. Throughout we write
$\mu(s)=\zeta([0,s])$, so that $D(s)=\int_s^1\mu(t)\,dt$. The function $G_{\alpha,T}$ coincides with the
fixed-field functional of \eqref{eq:fixed_field_parisi}. We abbreviate it as $G$ when $\alpha$ and $T$ are
fixed.

The order of the extrema in \eqref{eq:S_nested}--\eqref{eq:S_inner} is the order of the computation. For a
given pair $(r,\psi)$ we minimize over the measure (Sec.~\ref{app:numerics:inner}). At fixed $\psi$ we maximize
the resulting value over the radius (Sec.~\ref{app:numerics:radial}). Finally we maximize $\mathcal P$ over the
auxiliary field (Sec.~\ref{app:numerics:field}). The restriction $\psi\in[0,\beta]$ is justified in
Lemma~\ref{lem:S_ABCHIM}(v). The pressure $A$ refers to the uniform probability measure on
$\{-1,+1\}^N$, so that the free energy per spin is
\begin{equation}\label{eq:S_free_energy}
 f=-\frac{A(\alpha,\beta)+\log2}{\beta}.
\end{equation}
This convention retains the diagonal terms $i=j$ of the Hebb coupling. The Hamiltonian without diagonal terms
has free energy $f+\alpha/2$. All comparisons with AGS theory below use the same convention on both sides.
The selected field gives the Mattis overlap $m^*=\psi^*/\beta$.

\subsection{Atomic measures: exact interval representation}\label{app:numerics:atomic}

Let
\begin{equation}\label{eq:S_atomic}
 \zeta_w=\sum_{i=0}^{n}w_i\delta_{s_i},
 \qquad
 0=s_0<s_1<\cdots<s_n=B<1,
 \qquad
 w_i\ge0,\quad\sum_{i=0}^nw_i=1,
\end{equation}
be a measure supported on a finite set of nodes. Masses may vanish, so the number of atoms actually present is
not fixed in advance. With
\begin{equation}
 \ell_j=s_{j+1}-s_j,
 \qquad
 c_j=\sum_{i=0}^{j}w_i,
 \qquad j=0,\dots,n-1,
\end{equation}
the cumulative distribution is $\mu=c_j$ on $[s_j,s_{j+1})$ and $\mu=1$ on $[B,1]$. The functional depends on
$w$ only through $c_0,\dots,c_{n-1}$; the last mass is fixed by $w_n=1-c_{n-1}$.

\par\medskip
\textit{\bfseries Spherical term.}
Let $D_j=D(s_j)$. Since $D$ is continuous and piecewise affine, with slope $-c_j$ on $[s_j,s_{j+1}]$,
\begin{equation}\label{eq:S_D_recursion}
 D_n=1-B,
 \qquad
 D_j=D_{j+1}+c_j\ell_j,
 \qquad j=n-1,\dots,0.
\end{equation}
On $[B,1]$ we have $D(s)=1-s$, so the integrand of \eqref{eq:entropy-term} vanishes there. On
$[s_j,s_{j+1}]$,
\begin{equation}
 \int_{s_j}^{s_{j+1}}\frac{ds}{D(s)}=\frac{1}{c_j}\log\frac{D_j}{D_{j+1}}
 =\frac{\ell_j}{D_{j+1}}\,L\!\left(\frac{c_j\ell_j}{D_{j+1}}\right),
 \qquad
 L(t)=\frac{\log(1+t)}{t},\quad L(0)=1,
\end{equation}
where the second form also covers $c_j=0$. Since $\int_0^B(1-s)^{-1}ds=-\log(1-B)$,
\begin{equation}\label{eq:S_entropy_exact}
 E(\zeta_w)=\frac12\left[\sum_{j=0}^{n-1}\frac{\ell_j}{D_{j+1}}\,
 L\!\left(\frac{c_j\ell_j}{D_{j+1}}\right)+\log(1-B)\right].
\end{equation}
This expression is exact and costs $O(n)$ operations. For $|t|<10^{-5}$ we evaluate $L$ by its Taylor
polynomial $1-t/2+t^2/3-t^3/4+t^4/5$, which avoids cancellation and keeps $E$ smooth when a cumulative mass
vanishes.

\par\medskip
\textit{\bfseries Parisi term: Cole--Hopf recursion.}
On an interval where $\mu\equiv c>0$, the function $W=e^{c\varphi}$ satisfies
\[
 \partial_sW=c\,W\partial_s\varphi=-acW\big(\partial_x^2\varphi+c(\partial_x\varphi)^2\big)=-a\,\partial_x^2W,
\]
that is, a backward heat equation with diffusion coefficient $a$. Hence the Parisi equation \eqref{eq:parisi-pde}
can be solved exactly interval by interval (see also \cite[(2.3)]{S:ali2026free}). Write $f_j=\varphi(s_j,\cdot)$. On $[B,1]$, where $\mu=1$,
$W(s,x)=\mathbb E\cosh(x+\sqrt{2a(1-s)}Z)=e^{a(1-s)}\cosh x$, so
\begin{equation}\label{eq:S_terminal}
 f_n(x)=\log\cosh x+a(1-B).
\end{equation}
For $j=n-1,\dots,0$, with $Z\sim\mathcal N(0,1)$ and $\sigma_j^2=2a\ell_j$,
\begin{equation}\label{eq:S_cole_hopf}
 f_j(x)=
 \begin{cases}
 \dfrac1{c_j}\log\mathbb E\exp\!\big[c_jf_{j+1}(x+\sigma_jZ)\big], & c_j>0,\\[8pt]
 \mathbb E f_{j+1}(x+\sigma_jZ), & c_j=0,
 \end{cases}
\end{equation}
and $P_a(\zeta_w,\psi)=f_0(\psi)$. The recursion \eqref{eq:S_cole_hopf} is exact: there is no time stepping,
and the number of nested Gaussian integrations equals the number of mesh intervals. Its numerical evaluation
requires only a spatial representation of $f_{j+1}$ and a Gaussian quadrature
(Sec.~\ref{app:numerics:discretization}).

For later use we record the derivatives of one step. Let $\pi_x$ be the tilted law of $Z$ with density
proportional to $e^{c_jf_{j+1}(x+\sigma_jz)-z^2/2}$, and write $\mathbb E_{\pi}$ and $\operatorname{Var}_\pi$
for its mean and variance. Differentiating \eqref{eq:S_cole_hopf} gives
\begin{equation}\label{eq:S_step_derivatives}
 f_j'(x)=\mathbb E_{\pi}\big[f_{j+1}'(x+\sigma_jZ)\big],
 \qquad
 f_j''(x)=\mathbb E_{\pi}\big[f_{j+1}''(x+\sigma_jZ)\big]+c_j\operatorname{Var}_{\pi}\big(f_{j+1}'(x+\sigma_jZ)\big),
\end{equation}
and these formulas hold for $c_j=0$ as well, with $\pi$ the standard Gaussian law.

\subsection{Structural properties}\label{app:numerics:structure}

The algorithm uses the following properties of the exact functional to restrict the search domains and to
check its output. Most of them are proved in \cite{S:ali2026free}; we restate them in our notation (the
external field $h$ of \cite{S:ali2026free} is our auxiliary field $\psi$).

\begin{Lem}[\cite{S:ali2026free}]\label{lem:S_ABCHIM}
Let $r>0$, $a=\alpha\beta r^2/2$, and $\zeta,\zeta'\in\mathbb P_{<1}$.
\begin{enumerate}
\item[(i)] The solution of \eqref{eq:parisi-pde} is even in $x$ and satisfies $|\partial_x\varphi|<1$ and
$0\le\partial_x^2\varphi\le1-(\partial_x\varphi)^2$. Consequently, $P_a(\zeta,\cdot)$ is even, convex and
$1$-Lipschitz, and $0\le P_a(\zeta,\psi)-P_a(\zeta,0)\le\log\cosh\psi$ for all $\psi$
\cite[Lemma~2.4 and (2.35)]{S:ali2026free}.
\item[(ii)] $|P_a(\zeta,\psi)-P_a(\zeta',\psi)|\le a\,W_1(\zeta,\zeta')$, where $W_1$ is the Wasserstein distance
\cite[(2.42)]{S:ali2026free}.
\item[(iii)] $E$ is continuous on $\mathbb P([0,b])$ for every $b<1$, strictly convex, and $E\ge0$ with equality
only at $\delta_0$ \cite[Lemma~2.3]{S:ali2026free}.
\item[(iv)] $\zeta\mapsto P_a(\zeta,\psi)+\alpha E(\zeta)$ is strictly convex on $\mathbb P_{<1}$; its infimum is
attained at a unique $\zeta^*$, supported in $[0,\beta r^2/(1+\beta r^2)]$ \cite[Proposition~1.2]{S:ali2026free}.
\item[(v)] $G(\psi)$ is the limiting pressure of the Hopfield model with Gaussian patterns in the uniform field
$\psi$ \cite[(1.15)]{S:ali2026free}. It is even and $1$-Lipschitz, and the supremum in \eqref{eq:S_nested} is
unchanged if $0\le\psi\le\beta$ is replaced by $\psi\in\mathbb R$ \cite[Proposition~1.2 and proof of
(1.16)]{S:ali2026free}.
\item[(vi)] If $\beta\le1$, then $\psi=0$ is the unique maximizer of $\mathcal P$ \cite[Corollary~1.5]{S:ali2026free}.
\end{enumerate}
\end{Lem}

Item (vi) follows from (i): $\mathcal P(\psi)-\mathcal P(0)\le\log\cosh\psi-\psi^2/(2\beta)$, and
$\log\cosh\psi<\psi^2/2\le\psi^2/(2\beta)$ for $\psi\neq0$ and $\beta\le1$. For $\beta\le1$ the algorithm therefore
evaluates only $\psi=0$. By (v), $G$ is also convex: for every finite $N$, the expected pressure of the Gaussian model is a convex function of the uniform field, and convexity is preserved by the pointwise limit (see
also \cite{S:camilli2026solution}). We use two further consequences.

\begin{Lem}\label{lem:S_structure}
For every $\psi$, $\log\cosh\psi\le G(\psi)\le G(0)+\log\cosh\psi$. Moreover, for fixed $(r,\psi)$ and fixed nodes,
$w\mapsto\mathcal J(r,\psi;\zeta_w)$ is strictly convex on the simplex.
\end{Lem}

\begin{IEEEproof}
The upper bound follows from Lemma~\ref{lem:S_ABCHIM}(i), which gives
$V(r,\psi)\le V(r,0)+\log\cosh\psi$ for every $r$. For the lower bound, take $r=1$, so that $R(1)=0$, and recall
$E\ge0$. For an atomic measure \eqref{eq:S_atomic}, Jensen's inequality and the convexity of $f_{j+1}$
(Lemma~\ref{lem:S_ABCHIM}(i)) give $f_j(x)\ge\mathbb E f_{j+1}(x+\sigma_jZ)\ge f_{j+1}(x)$ in
\eqref{eq:S_cole_hopf}, so $P_a(\zeta_w,\psi)=f_0(\psi)\ge f_n(\psi)\ge\log\cosh\psi$. Atomic measures are dense
in $\mathbb P([0,b])$ for $W_1$, so Lemma~\ref{lem:S_ABCHIM}(ii) extends the inequality to every $\zeta\in\mathbb
P_{<1}$. Hence $V(1,\psi)\ge\log\cosh\psi$ and $G(\psi)\ge\log\cosh\psi$. Finally, $w\mapsto\zeta_w$ is affine and
injective for distinct nodes, so strict convexity in $w$ follows from Lemma~\ref{lem:S_ABCHIM}(iv).
\end{IEEEproof}

\par\medskip
\textit{\bfseries Restricted measures and one-sided bounds.}
Let $\mathcal M\subset\mathbb P_{<1}$ and define $A_{\mathcal M}$ by replacing $\mathbb P_{<1}$ with
$\mathcal M$ in \eqref{eq:S_inner}. Restricting the infimum can only increase it, so
\begin{equation}\label{eq:S_restricted_bound}
 A_{\mathcal M}(\alpha,\beta)\ge A(\alpha,\beta),
 \qquad\text{equivalently}\qquad
 f_{\mathcal M}\le f .
\end{equation}
Two choices of $\mathcal M$ matter here:
\begin{itemize}
\item the single atoms $\{\delta_s:\ s\in[0,1)\}$, for which $A_{\mathcal M}$ is the global replica-symmetric
(AGS) pressure, so that $f^{\rm AGS}\le f$ (footnote~\ref{fn:bound});
\item the atomic measures \eqref{eq:S_atomic} on a fixed mesh with $n$ intervals, whose value we denote by
$f_n$.
\end{itemize}
Here $f_n$ denotes the exact value of the restricted problem, with exact inner minimization and exact outer
suprema; then $f_n\le f$. If the mesh with $n$ intervals is contained in the mesh with $n'$ intervals and $B$ is
the same, then $f_n\le f_{n'}\le f$. These inequalities have two consequences for the comparison with AGS:
\begin{itemize}
\item where RS is exact, as expected on the equilibrium retrieval branch, $f=f^{\rm AGS}$ and hence
$f_n\le f^{\rm AGS}$;
\item where $f_n>f^{\rm AGS}$, the RSB correction satisfies $f-f^{\rm AGS}\ge f_n-f^{\rm AGS}>0$.
\end{itemize}
The computed value $\widehat f_n$ differs from $f_n$ by an error $e_n=\widehat f_n-f_n$, so that
$f-f^{\rm AGS}\ge\widehat f_n-f^{\rm AGS}-e_n$. The error $e_n$ collects the inner optimization, the spatial and
quadrature discretization (Sec.~\ref{app:numerics:discretization}) and the outer maximizations; an incomplete
outer maximization underestimates $A$ and therefore makes $e_n>0$. No rigorous bound on $e_n$ is available.
A positive computed difference $\widehat f_n-f^{\rm AGS}$ is therefore a lower estimate of the RSB correction
only conditionally on $e_n$ being smaller; it is not a certified bound.

\par\medskip
\textit{\bfseries Radial cutoffs.}
The radial search is restricted to an interval $[r_-,r_+]$ obtained from trial measures.

\begin{Lem}\label{lem:S_radial_bounds}
Fix $\psi$, and let $\delta_+>0$. Define
\[
 c_r=\frac{\alpha(\beta+2)}{2}+\sqrt{\frac{2\alpha\beta}{\pi}},
 \qquad
 r_+=\max\left\{1,\ \frac{c_r+\sqrt{c_r^2+2\alpha\,(|\psi|-\log\cosh\psi+\delta_+)}}{\alpha}\right\}.
\]
Then $V(r,\psi)<G(\psi)-\delta_+$ for all $r>r_+$. Moreover, if $r_->0$ satisfies
$\log r_-+\frac12+\frac12(\beta-1)_+r_-^2<-\delta_-$ for some $\delta_->0$, then $V(r,\psi)<G(\psi)-\alpha\delta_-$
for all $r\le r_-$.
\end{Lem}

\begin{IEEEproof}
For $\zeta=\delta_0$ we have $\mu\equiv1$, $P_a=\log\cosh\psi+a$ by \eqref{eq:S_terminal} with $B=0$, and
$E(\delta_0)=0$. Thus
\[
 V(r,\psi)\le\mathcal J(r,\psi;\delta_0)=\log\cosh\psi+\alpha\Big[\log r+\tfrac12+\tfrac{\beta-1}{2}r^2\Big]
 \le\log\cosh\psi+\alpha\Big[\log r+\tfrac12+\tfrac{(\beta-1)_+}{2}r^2\Big].
\]
The last bracket is increasing in $r$. If it is below $-\delta_-$ at $r_-$, it is below $-\delta_-$ for all
$r\le r_-$, and Lemma~\ref{lem:S_structure} gives $G(\psi)\ge\log\cosh\psi$.

For $r\ge1$ take $\zeta=\delta_s$ with $s=1-1/r$. Then $\mu=0$ on $[0,s)$ and $\mu=1$ on $[s,1]$, so
$P_a(\delta_s,\psi)=a(1-s)+\mathbb E\log\cosh(\psi+\sqrt{2as}\,Z)$. With $\log\cosh y\le|y|$ and
$\mathbb E|\psi+\sigma Z|\le|\psi|+\sigma\sqrt{2/\pi}$,
\[
 P_a(\delta_s,\psi)\le\frac{\alpha\beta r}{2}+|\psi|+r\sqrt{\frac{2\alpha\beta}{\pi}},
\]
where we used $a(1-s)=\alpha\beta r/2$ and $2as\le\alpha\beta r^2$. Moreover
$E(\delta_s)=\frac12\big[\frac{s}{1-s}+\log(1-s)\big]=\frac12[(r-1)-\log r]$. Summing,
\[
 \mathcal J(r,\psi;\delta_{1-1/r})\le|\psi|-\frac{\alpha r^2}{2}+\frac{\alpha}{2}\log r
 +\frac{\alpha(\beta+1)}{2}r+r\sqrt{\frac{2\alpha\beta}{\pi}}
 \le|\psi|-\frac{\alpha r^2}{2}+c_rr,
\]
where the last step uses $\log r\le r$. The right-hand side is below $\log\cosh\psi-\delta_+$ for every $r$ larger
than the positive root defining $r_+$. Lemma~\ref{lem:S_structure} again gives $G(\psi)\ge\log\cosh\psi$.
\end{IEEEproof}

In the code, $r_-$ is obtained by starting from $1/4$ and halving until the condition holds with
$\delta_-=0.1$, and $r_+$ is computed with $\delta_+=\max\{0.1,\alpha\}$. Both cutoffs are evaluated in
floating-point arithmetic.

\subsection{Discretization}\label{app:numerics:discretization}

\textit{\bfseries Mesh for the measure.}
At fixed $\psi$, the nodes in \eqref{eq:S_atomic} are uniformly spaced in $\tau=-\log(1-s)$:
\begin{equation}\label{eq:S_mesh}
 s_j=1-e^{-j\tau_B/n},
 \qquad
 \tau_B=-\log(1-B),
 \qquad
 B=\frac{\beta r_+^2}{1+\beta r_+^2}.
\end{equation}
Since $\beta r^2/(1+\beta r^2)\le B$ for every $r\le r_+$, the mesh contains the support bound of the exact
minimizer at all radii searched. The same mesh is used for all radii at a given field. It depends on $\psi$
through $r_+(\psi)$. The logarithmic spacing refines the mesh near $s=B$, where the overlap structure
concentrates at low temperature. The nodes are fixed: the optimization varies only the masses. For two meshes
with the same $B$ and $n'=kn$, $k\in\mathbb N$, the first is contained in the second.

\par\medskip
\textit{\bfseries Spatial grid.}
For each $(r,\psi)$, the profiles $f_j$ are stored on a uniform grid of spacing $\Delta x$. The half-width
\begin{equation}
 L_x=|\psi|+2aB+z_{\rm tail}\sqrt{2aB}+M_{\rm tail}
\end{equation}
accounts for the largest drift of the effective field on $[0,B]$, namely $2a\mu u\le2a$ per unit $s$, for its
diffusive spread, and for a fixed margin. For a requested maximal spacing $\Delta x_{\max}$ we set
\[
 n_0=2\lceil L_x/\Delta x_{\max}\rceil+1,
 \qquad
 \Delta x=\frac{2L_x}{n_0-1},
\]
and place the nodes at $x_i=\psi+(i-n_L)\Delta x$, $i=0,\dots,n_L+n_R$, with
$n_{L,R}=\lceil(L_x\pm\psi)/\Delta x-10^{-9}\rceil$ (the shift $10^{-9}$ guards against rounding in the integer
part). The grid therefore covers $[-L_x,L_x]$, has spacing exactly
$\Delta x$, and contains $\psi$ as a node, so that $P_a=f_0(\psi)$ is read without interpolation.

\par\medskip
\textit{\bfseries Asymptotic splitting and interpolation.}
The recursion \eqref{eq:S_cole_hopf} evaluates $f_{j+1}$ at the off-grid points $x_i+\sigma_jz$. We write
\begin{equation}\label{eq:S_residual}
 f_j(x)=\log\cosh x+C_j+\rho_j(x),
 \qquad
 C_n=a(1-B),
 \qquad
 C_j=C_{j+1}+a\,c_j\ell_j .
\end{equation}
The constants $C_j$ capture the behaviour of $f_j$ at large $|x|$. If $f_{j+1}(y)=|y|-\log2+C_{j+1}+o(1)$ as
$|y|\to\infty$, then
$c_j^{-1}\log\mathbb E\exp[c_j(|x|+\sigma_jZ)]=|x|+c_j\sigma_j^2/2=|x|+a\,c_j\ell_j$ up to exponentially
small terms, so $f_j(x)=|x|-\log2+C_j+o(1)$. Hence $\rho_j(x)\to0$ as $|x|\to\infty$ for every $j$. The
analytic part $\log\cosh y+C_{j+1}$ is evaluated exactly. Only the residual $\rho_{j+1}$ is interpolated, by
four-point Lagrange interpolation. With $p=(y-x_0)/\Delta x$, $i=\min\{n_x-3,\max\{1,\lfloor p\rfloor\}\}$ and
$t=p-i$,
\begin{equation}\label{eq:S_cubic}
 \rho(y)\simeq
 -\tfrac{t(t-1)(t-2)}{6}\rho_{i-1}
 +\tfrac{(t+1)(t-1)(t-2)}{2}\rho_{i}
 -\tfrac{(t+1)t(t-2)}{2}\rho_{i+1}
 +\tfrac{(t+1)t(t-1)}{6}\rho_{i+2},
\end{equation}
where $n_x$ is the number of grid points. In the first and last cells the stencil is shifted inwards, which
amounts to a mild extrapolation within the grid. Outside the grid we set $\rho=0$, which is justified by the
asymptotics above. The coefficients in \eqref{eq:S_cubic} can be negative. The discrete operator therefore does
not automatically inherit the positivity, order preservation and convexity of the exact recursion; we return to this point in
Sec.~\ref{app:numerics:diagnostics}.

\par\medskip
\textit{\bfseries Gaussian quadrature.}
Each Gaussian expectation in \eqref{eq:S_cole_hopf} is replaced by a normalized, truncated trapezoidal rule,
\begin{equation}\label{eq:S_quadrature}
 \mathbb E\,g(Z)\simeq\sum_{k=-H_j}^{H_j}p_{jk}\,g(k\Delta z_j),
 \qquad
 p_{jk}=\frac{e^{-(k\Delta z_j)^2/2}}{\sum_{l=-H_j}^{H_j}e^{-(l\Delta z_j)^2/2}},
\end{equation}
with
\[
 \Delta z_j=\min\Big\{\Delta z_{\max},\frac{\delta_q}{\sigma_j}\Big\},
 \qquad
 H_j=\Big\lceil\frac{z_{\max}+\sigma_j}{\Delta z_j}\Big\rceil .
\]
The condition $\sigma_j\Delta z_j\le\delta_q$ bounds the spacing of the evaluation points in $x$. The extent
$z_{\max}+\sigma_j$ accounts for the Cole--Hopf tilt. By Lemma~\ref{lem:S_ABCHIM}(i), the log-density of the
tilted law $\pi_x$ is $-z^2/2+c_jf_{j+1}(x+\sigma_jz)$, whose derivative in $z$ is $-z+c_j\sigma_jf'_{j+1}$, so
the tilt displaces the Gaussian by at most $c_j\sigma_j\le\sigma_j$. As a conservative guard against underflow,
the code rejects settings with $\sigma_j+z_{\max}>\sqrt{-2\log t_{\min}}$, where $t_{\min}$ is the smallest normal
double-precision number, instead of reducing the requested extent.

\par\medskip
\textit{\bfseries Stable evaluation of a step.}
For $v_k=f_{j+1}(x+\sigma_jz_{jk})$, let $\bar v=\sum_kp_{jk}v_k$ and $Y_k=v_k-\bar v$. For $c_j>0$ we evaluate
\begin{equation}
 f_j(x)\simeq\bar v+\frac1{c_j}\log\sum_kp_{jk}e^{c_jY_k}
\end{equation}
with the log-sum-exp algorithm. When $\max_k|c_jY_k|<10^{-3}$ we use instead the cumulant expansion
\begin{equation}\label{eq:S_cumulants}
 f_j(x)\simeq\bar v+\frac{c_j}{2}\kappa_2+\frac{c_j^2}{6}\kappa_3+\frac{c_j^3}{24}\kappa_4,
\end{equation}
where $\kappa_2=\sum_kp_{jk}Y_k^2$, $\kappa_3=\sum_kp_{jk}Y_k^3$ and $\kappa_4=\sum_kp_{jk}Y_k^4-3\kappa_2^2$ are
the cumulants of the discrete law. The truncation error is of order $c_j^4$ times the fifth cumulant. The
expansion is continuous at $c_j=0$, where it reduces to the second line of \eqref{eq:S_cole_hopf}. It also gives
the correct derivative $\partial_{c_j}f_j=\kappa_2/2$ there, which the direct formula would evaluate with a
vanishing denominator.

\par\medskip
\textit{\bfseries Gradient.}
The discrete objective
\begin{equation}\label{eq:S_discrete_objective}
 J_{r,\psi}(w)=\alpha R(r)+f_0(\psi)+\alpha E(\zeta_w)
\end{equation}
is differentiated exactly, including the residual interpolation, the tail continuation and the cumulant branch.
For a regular step, $\partial f_j/\partial v_k$ equals the tilted weight
$p_{jk}e^{c_jv_k}/\sum_lp_{jl}e^{c_jv_l}$, and $\partial f_j/\partial c_j=(\mathbb E_\pi v-f_j)/c_j$. The
gradient with respect to the masses follows from $c_j=\sum_{i\le j}w_i$:
\begin{equation}
 g_i=\frac{\partial J_{r,\psi}}{\partial w_i}=\sum_{j=i}^{n-1}\frac{\partial J_{r,\psi}}{\partial c_j},
 \qquad g_n=0 .
\end{equation}
The derivatives are computed by reverse-mode differentiation of the implemented recursion, so the optimizer sees
the gradient of the function that it minimizes. Two implementations are available. The first stores the full
set of evaluation points of each level and uses standard automatic differentiation. The second processes the
spatial and Gaussian nodes in blocks of at most $256\times256$: it first accumulates the full-quadrature mean
$\bar v$, then the centered sums, and it recomputes blocks during a hand-written reverse pass (checkpointing).
The two implementations evaluate the same discrete objective; they differ in the order of floating-point
operations, which can also affect the choice of the cumulant branch \eqref{eq:S_cumulants} for nearly vanishing
$c_j$. Table~\ref{tab:S_setups} specifies which implementation was used. All computations use double precision.

\subsection{Minimization over the masses}\label{app:numerics:inner}

At fixed $(r,\psi)$ we minimize \eqref{eq:S_discrete_objective} over the simplex
$\Delta_n=\{w\in\mathbb R^{n+1}:\ w_i\ge0,\ \sum_iw_i=1\}$. We use sequential least-squares programming (SLSQP)
\cite{S:kraft1988software} with the bounds $0\le w_i\le1$, the equality constraint, the analytic gradient, at most
$I_{\rm in}$ iterations, and function tolerance $\min\{10^{-10},\varepsilon_{\rm in}^2\}$. The first solve at a
given field starts from $\delta_0$. Later solves at the same field start from the solution at the closest radius
already evaluated, measured in $\log r$. After SLSQP returns, negative components are set to zero and $w$ is
renormalized.

\par\medskip
\textit{\bfseries Optimality gap.}
Convergence is assessed by the simplex (Frank--Wolfe) gap
\begin{equation}\label{eq:S_gap}
 \operatorname{gap}(w)=\max\Big\{0,\ \sum_iw_ig_i-\min_ig_i\Big\}.
\end{equation}
If $J_{r,\psi}$ is convex and differentiable on $\Delta_n$, then for every $v\in\Delta_n$
\[
 J_{r,\psi}(v)\ge J_{r,\psi}(w)+g\cdot(v-w)\ge J_{r,\psi}(w)-\operatorname{gap}(w),
\]
so that
\begin{equation}\label{eq:S_gap_bound}
 J_{r,\psi}(w)-\operatorname{gap}(w)\le\min_{\Delta_n}J_{r,\psi}\le J_{r,\psi}(w).
\end{equation}
The exact restricted functional is convex (Sec.~\ref{app:numerics:structure}). The interpolated recursion is
not guaranteed to be convex, so \eqref{eq:S_gap_bound} is used as a convergence criterion for the computed
objective, not as a rigorous error bound.

\par\medskip
\textit{\bfseries Pairwise corrections.}
If $\operatorname{gap}(w)>\varepsilon_{\rm in}$ after SLSQP, we perform at most $\min\{20,\lfloor I_{\rm in}/4\rfloor\}$
pairwise transfers of mass. Each transfer moves mass from the active node with the largest gradient to the node
with the smallest gradient:
\begin{equation}
 i_+=\arg\min_ig_i,
 \qquad
 i_-=\arg\max_{i:\,w_i>10^{-14}}g_i,
 \qquad
 w(\eta)=w+\eta\,(e_{i_+}-e_{i_-}),
 \quad 0\le\eta\le w_{i_-}.
\end{equation}
The step $\eta$ minimizes $J_{r,\psi}(w(\eta))$ by a bounded scalar search with absolute tolerance $10^{-10}$; both
endpoints are compared explicitly. The inner minimization is declared converged if
$\operatorname{gap}(w)\le\varepsilon_{\rm in}$, independently of the termination flag of SLSQP.

\subsection{Maximization over the radius}\label{app:numerics:radial}

At fixed $\psi$ we maximize $V(r,\psi)$ over $r\in[r_-,r_+]$ (Lemma~\ref{lem:S_radial_bounds}), using the
coordinate $\vartheta=\log r$. Each evaluation of $V$ requires a full minimization over the masses.

\par\medskip
\textit{\bfseries Scan.}
We first evaluate $V$ at $K_r$ points equally spaced in $\vartheta$, adding $r=1$ when it lies in the interior.
Before each inner solve we compute an inexpensive upper bound from the trial measure $\delta_{s_{\rm tr}}$,
$s_{\rm tr}=\max\{0,1-1/\max\{r,1\}\}$:
\begin{equation}
 V(r,\psi)\le\alpha R(r)+a(1-s_{\rm tr})+\mathbb E\big|\psi+\sqrt{2as_{\rm tr}}\,Z\big|
 +\frac\alpha2\Big[\frac{s_{\rm tr}}{1-s_{\rm tr}}+\log(1-s_{\rm tr})\Big],
\end{equation}
with the exact value $\alpha R(r)+a+\log\cosh\psi$ when $s_{\rm tr}=0$. The Gaussian absolute moment is evaluated
in closed form. If this bound is below $\log\cosh\psi-10^{-8}$, the radius cannot be optimal by
Lemma~\ref{lem:S_structure}, and the inner solve is skipped.

\par\medskip
\textit{\bfseries Refinement and selection.}
Every local maximum of the scanned values, including maxima at the ends of the scan, is bracketed by its
neighbouring scan points (the two outermost points for a maximum at an end). Within each bracket we maximize $V$
by a bounded Brent search in $\vartheta$ with absolute tolerance $\varepsilon_r$ and at most $I_r$ evaluations.
The selected radius $r^*(\psi)$ is the best among all evaluated radii, not only among the outputs of the local
searches, so competing radial maxima are compared directly. The search is flagged as unresolved if $\log r^*$ lies within
$2\varepsilon_r$ of $\log r_-$ or $\log r_+$. It is also flagged if a radius whose value is within
$\max\{10^{-5},5\varepsilon_{\rm in}\}$ of the best has an unconverged inner solve. The scan and refinement locate
all maxima resolved by the scan; they cannot exclude a narrow maximum between scan points.

\subsection{Maximization over the auxiliary field}\label{app:numerics:field}

For $\beta\le1$ we set $\psi=0$ (Lemma~\ref{lem:S_ABCHIM}(vi)). For $\beta>1$ we maximize
$\mathcal P(\beta m)$ over $m\in[0,1]$. Each evaluation of $G(\beta m)$ is a full radial search.

\par\medskip
\textit{\bfseries Secant envelope.}
The function $G$ is convex (footnote to \eqref{eq:fixed_field_parisi}). For consecutive sampled values
$m_L<m_R$, let $S=[G(\beta m_R)-G(\beta m_L)]/(m_R-m_L)$. Convexity gives $G(\beta m)\le G(\beta m_L)+S(m-m_L)$
on $[m_L,m_R]$, hence
\begin{equation}\label{eq:S_envelope}
 \mathcal P(\beta m)\le U_{LR}(m)=G(\beta m_L)+S(m-m_L)-\frac{\beta m^2}{2},
 \qquad m\in[m_L,m_R].
\end{equation}
The concave function $U_{LR}$ attains its maximum on $[m_L,m_R]$ at $m_v=\min\{m_R,\max\{m_L,S/\beta\}\}$.

\par\medskip
\textit{\bfseries Adaptive search.}
We start from $K_m$ equally spaced values of $m$ in $[0,1]$. At each iteration we select the interval with the
largest envelope maximum $U_{LR}(m_v)$ (the leftmost one in case of ties). We evaluate $G$ at $m_v$ if
$m_L+0.1(m_R-m_L)<m_v<m_R-0.1(m_R-m_L)$, and at the midpoint otherwise. The search stops successfully when the
outer gap
\begin{equation}\label{eq:S_outer_gap}
 \Delta_{\rm out}=\max_{\text{intervals}}U_{LR}(m_v)-\max_{\text{sampled }m}\mathcal P(\beta m)
\end{equation}
is at most $\varepsilon_{\rm out}$. It stops without convergence when the number of field evaluations reaches
$I_m$, when the selected interval is narrower than $\delta m_{\min}$, or when a field evaluation fails.

\par\medskip
\textit{\bfseries Consistency checks.}
By Lemma~\ref{lem:S_ABCHIM}(v) and the convexity of $G$, the exact function is nondecreasing, $1$-Lipschitz and
convex on $[0,\beta]$. Writing $G_i=G(\psi_i)$ for the sampled fields $\psi_1<\psi_2<\cdots$, the code tests
these properties as defects in pressure units, with tolerance $\varepsilon_{\rm cons}$:
\begin{equation}
 G_i-G_j\le\varepsilon_{\rm cons},
 \qquad
 G_j-G_i-(\psi_j-\psi_i)\le\varepsilon_{\rm cons}
 \qquad (i<j),
\end{equation}
and, for every segment $[\psi_i,\psi_k]$ of the lower convex hull of the sampled points and every sampled
$\psi_j$ in between,
\begin{equation}
 G_j-\big[(1-\theta)G_i+\theta G_k\big]\le\varepsilon_{\rm cons},
 \qquad
 \theta=\frac{\psi_j-\psi_i}{\psi_k-\psi_i}.
\end{equation}
Violations are recorded and prevent convergence. The envelope \eqref{eq:S_envelope} assumes exact values of $G$
at the sampled fields. Moreover, the mesh \eqref{eq:S_mesh} depends on $\psi$, so different fields carry slightly
different discretization errors. The quantity $\Delta_{\rm out}$ is therefore a convergence criterion for the
computed function, not a bound on the error in $A$.

\subsection{Outputs and convergence status}\label{app:numerics:diagnostics}

The algorithm returns $A$, the free energy \eqref{eq:S_free_energy}, $\psi^*$, $r^*$, the optimal masses and
$m^*=\psi^*/\beta$. At a regular stationary point the envelope theorem gives
$\partial_\psi G=\partial_x\varphi(0,\psi^*)$, so that $m^*=u(0,\psi^*)$ with $u=\partial_x\varphi$ (see
Sec.~\ref{app:numerics:ising_overlap}). The algorithm does not impose this identity, and we report
$m^*=\psi^*/\beta$. The outer tolerance controls the value of $\mathcal P$, not directly the location of its
maximum: a bound on $|m^*-m^*_{\rm exact}|$ would require, in addition, a lower bound on the curvature of
$\mathcal P$ near the maximum, which we do not have.

A fixed-field problem (Sec.~\ref{app:numerics:radial}) is successful if the inner solve at the selected radius
satisfies $\operatorname{gap}\le\varepsilon_{\rm in}$, all radial refinements terminate regularly, $\log r^*$ is
not flagged at a boundary, and no competitive radius has an unconverged inner solve. Unconverged inner solves at
noncompetitive radii are tolerated. A point $(\alpha,T)$ is labelled \emph{grid-converged} if all of the
following hold:
\begin{itemize}
\item every attempted fixed-field problem is successful, including fields that are not competitive;
\item the outer gap satisfies $\Delta_{\rm out}\le\varepsilon_{\rm out}$ (for $\beta\le1$ the single field
$\psi=0$ is evaluated and $\Delta_{\rm out}=0$);
\item no consistency violation is recorded.
\end{itemize}
Otherwise the point is labelled \emph{not converged}, or \emph{error} if a fixed-field evaluation raised an
exception. A finite value from an unsuccessful field may still enter the envelope, but it prevents
grid-convergence.
This status certifies the discrete checks only. It does not certify convergence to the continuum functional,
nor global optimality over unsampled radii.

Three sources of error are not controlled by these checks:
\begin{itemize}
\item the fixed mesh \eqref{eq:S_mesh}, which restricts the measure and, for the exact restricted problem,
biases $f$ downwards (\eqref{eq:S_restricted_bound});
\item the spatial grid, the residual interpolation and the quadrature, which may bias $f$ in either direction;
\item the outer maximizations, which can only bias $f$ upwards.
\end{itemize}
Their size is assessed by comparison with the exact RS solution in the retrieval region and by varying $n$
(Sec.~\ref{app:calibration}).

The code also implements an adaptive refinement of the measure mesh near nodes with appreciable mass, and an
alternative Gauss--Hermite quadrature. The Gauss--Hermite quadrature was not used. The adaptive refinement was
used only for the overlap distributions of Fig.~\ref{fig:overlap_distribution_T0.5} at $T=0.5$ (Setup~A of
Table~\ref{tab:S_setups}): on the spin-glass branch and, at fixed field, on the retrieval branch, as described in
Sec.~\ref{app:adaptive}. All other results of Sec.~\ref{sec:moderate_T} use the fixed meshes
\eqref{eq:S_mesh}.

\section{Reconstruction of the Ising overlap distribution}\label{app:numerics:ising_overlap}

\textit{\bfseries Spherical and Ising overlaps.}
The variational solution gives a measure $\zeta^*$ on the overlap $s$ of the hidden spherical variables. The
overlap of two Ising replicas, $q_{12}=N^{-1}\sum_i\sigma_i^{(1)}\sigma_i^{(2)}$, has a different scale. Each
value of $s$ must therefore be mapped to the corresponding Ising overlap. We write $q$ for the possible
values of $q_{12}$ in the thermodynamic limit.

\par\medskip
\textit{\bfseries Ising overlap along the hierarchy.}
Fix the selected $(r^*,\psi^*)$, let $a=\alpha\beta r^{*2}/2$, $\mu(s)=\zeta^*([0,s])$, and let $\varphi$ solve
\eqref{eq:parisi-pde}. Define the local magnetization $u=\partial_x\varphi$ and the effective-field process
\begin{equation}\label{eq:S_sde}
 dX_s=2a\,\mu(s)\,u(s,X_s)\,ds+\sqrt{2a}\,dW_s,
 \qquad X_0=\psi^* .
\end{equation}
Differentiating \eqref{eq:parisi-pde} in $x$ gives $-\partial_su=a(\partial_x^2u+2\mu u\,\partial_xu)$. By It\^o's
formula the drift of $u(s,X_s)$ cancels, so that
\begin{equation}
 du(s,X_s)=\sqrt{2a}\,\partial_xu(s,X_s)\,dW_s .
\end{equation}
The Ising overlap at level $s$ is
\begin{equation}\label{eq:S_q_of_s}
 q(s)=\mathbb E\big[u(s,X_s)^2\big],
 \qquad
 q'(s)=2a\,\mathbb E\big[(\partial_xu(s,X_s))^2\big]\ge0 .
\end{equation}
The map $s\mapsto q(s)$ is nondecreasing and depends on the measure. In particular $q(0)=u(0,\psi^*)^2$, which
equals $(m^*)^2$ at a regular stationary point (Sec.~\ref{app:numerics:diagnostics}), and $q(0)=0$ at
$\psi^*=0$ by symmetry. The Ising overlap distribution of the selected solution is the push-forward
\begin{equation}\label{eq:S_pushforward}
 \nu_{\rm I}=q_\#\zeta^*,
 \qquad
 x_+(q)=\nu_{\rm I}([0,q]).
\end{equation}
For an atomic measure \eqref{eq:S_atomic}, $\nu_{\rm I}=\sum_iw_i\delta_{q(s_i)}$: each atom keeps its mass and is
moved to $q_i=q(s_i)$. Identifying $\nu_{\rm I}$ with the limiting law of $|q_{12}|$ in the perturbed Gibbs
measure of Sec.~\ref{sec:observables} relies on the standard Gibbs-state interpretation of the Parisi
solution; it is not part of the ABCHIM theorem.

\par\medskip
\textit{\bfseries Stationarity identity.}
At an exact minimizer, the first variation of $\mathcal J$ with respect to $\mu$ gives an alternative expression
for $q$. Indeed, $\delta P_a/\delta\mu(s)=a\,q(s)$ \cite{S:jagannath2016dynamic} and
$\delta E/\delta\mu(s)=-\frac12\int_0^sD(x)^{-2}dx$. Requiring that interior support points be stationary under a
displacement of the atom gives
\begin{equation}\label{eq:S_stationarity}
 q(s)=\frac{1}{\beta r^{*2}}\int_0^s\frac{dx}{D(x)^2},
 \qquad
 s\in\operatorname{supp}\zeta^*\cap(0,1).
\end{equation}
For a single atom $\zeta^*=\delta_s$ this reduces to the RS relation $q=s/[\beta r^{*2}(1-s)^2]$. The identity
\eqref{eq:S_stationarity} expresses stationarity with respect to the \emph{positions} of the atoms. On a fixed mesh
only the masses are optimized, and \eqref{eq:S_stationarity} need not hold at the nodes. For example, for the
single-atom solution at $\alpha=0.01$, $T=0.5$ in Setup~O (Table~\ref{tab:S_setups}), the right-hand side gives
$0.964$, whereas \eqref{eq:S_q_of_s} gives $0.904$ and the AGS value is $0.907$. We therefore do not use
\eqref{eq:S_stationarity} to reconstruct the distribution. All overlap distributions are computed from
\eqref{eq:S_q_of_s} by the scheme below. On the refined spin-glass measures of Sec.~\ref{app:adaptive}, where the
low-overlap part is resolved by many nodes, the identity does hold at the massive nodes to within $10^{-5}$.

\par\medskip
\textit{\bfseries Reference measure.}
In Setup~O, before reconstructing the distribution, the masses are minimized once more at the selected
$(r^*,\psi^*)$, starting from the equilibrium solution, with the inner algorithm of
Sec.~\ref{app:numerics:inner}. This reference minimization does not repeat the radial or field searches. The
resulting free energy coincides with the equilibrium value to roundoff for the points of
Fig.~\ref{fig:RS_check1} (largest difference $5\times10^{-14}$). In Setup~R the equilibrium measure is mapped
directly.

\par\medskip
\textit{\bfseries Discrete scheme.}
The reconstruction uses the spatial grid, quadrature and mesh of the solution, but transports magnetizations and
probabilities with a kernel that is positive by construction.

\emph{Backward pass.} We recompute the profiles $f_j$ of Sec.~\ref{app:numerics:discretization}, with the cubic
residual interpolation, and obtain for each grid node $x_i$ and quadrature node $z_{jk}$ the values
$F_{jik}\simeq f_{j+1}(x_i+\sigma_jz_{jk})$ and the tilted weights
\begin{equation}
 \pi_{jik}=\frac{p_{jk}\exp(c_jF_{jik})}{\sum_lp_{jl}\exp(c_jF_{jil})}.
\end{equation}
The recomputed $f_0(\psi^*)$ agrees with the value of the solver to roundoff. We clamp $y=x_i+\sigma_jz_{jk}$ to
$[x_0,x_{n_x-1}]$. We then write it as a convex combination of its two neighbouring grid nodes, with nonnegative
barycentric coefficients $\Lambda_{jik,l}$ summing to one, and define the stochastic matrix
\begin{equation}
 K_j(i,l)=\sum_k\pi_{jik}\Lambda_{jik,l},
 \qquad \sum_lK_j(i,l)=1,\quad K_j(i,l)\ge0 .
\end{equation}
The discrete magnetizations are $v_n(i)=\tanh x_i$, which is exact by \eqref{eq:S_terminal}, and
$v_j=K_jv_{j+1}$. This is the discrete counterpart of the martingale identity
$u(s_j,x)=\mathbb E_\pi[u(s_{j+1},x+\sigma_jZ)]$, see \eqref{eq:S_step_derivatives}. The vector $v_j$ is
\emph{not} the derivative of the cubic profile $f_j$: magnetizations are transported with linear interpolation,
whereas the objective uses cubic interpolation. For the Setup~O solution at $\alpha=0.01$, $T=0.5$, for instance,
$v_0(\psi^*)=0.95033$, whereas the derivative of the computed $f_0$ is $0.95197$ and $m^*=0.95161$.

\emph{Forward pass.} With $p_0=\delta_{x_i=\psi^*}$, which is exact because $\psi^*$ is a grid node, we set
\begin{equation}
 p_{j+1}=p_jK_j,
 \qquad
 q_j=\sum_ip_j(i)\,v_j(i)^2 .
\end{equation}
Mass is conserved, and $M_j=\sum_ip_j(i)v_j(i)$ is independent of $j$ (discrete martingale property). By
Jensen's inequality,
\[
 q_{j+1}=\sum_ip_j(i)\sum_lK_j(i,l)v_{j+1}(l)^2\ge\sum_ip_j(i)v_j(i)^2=q_j ,
\]
so the reconstructed map is nondecreasing, as in \eqref{eq:S_q_of_s}. Note that $q_0=v_0(\psi^*)^2$, which is
not constrained to equal $(m^*)^2$. The reconstructed distribution is $\nu_{\rm I}^{(n)}=\sum_iw_i\delta_{q_i}$, and
its cumulative distribution function is $x_+(q)=\sum_{i:\,q_i\le q}w_i$. Atoms are merged only when their mapped
locations coincide exactly in floating point; nodes with zero mass are discarded, and all positive masses, however
small, are retained. The code checks mass conservation and monotonicity to $10^{-9}$, and records the drift of
$M_j$, which is of order $10^{-15}$ for the solutions that we checked.

The clamping in the backward pass moves to the boundary the tilted mass that leaves the grid. This mass,
\[
 p_{{\rm esc},j}=\sum_{i,k}p_j(i)\,\pi_{jik}\,\mathbf 1\{x_i+\sigma_jz_{jk}\notin[x_0,x_{n_x-1}]\},
\]
is recorded; for the retrieval solutions at $T=0.5$ it is below $10^{-100}$. The linear interpolation of $v_j$
introduces an error of order $\Delta x^2$ at each level. At the spacing of the solver this is a significant
contribution to the error of $q_i$, which motivates the refinement below.

\par\medskip
\textit{\bfseries Resolution of the map.}
At fixed measure, radius and field, the map can be recomputed on finer spatial and Gaussian grids. We use two
procedures.
\begin{itemize}
\item \emph{Nominal estimate} (Setup~O). We repeat the map once with $\Delta x$ and $\delta_q$ halved and
$M_{\rm tail}$ increased by $2$, and set
$\varepsilon_{\rm map}=\max_j|q_j-q_j^{\rm fine}|+2\sum_jp_{{\rm esc},j}$. This is an estimate, not a bound.
\item \emph{Refined map} (Setup~R). We recompute the map at levels $k=0,1,\dots,5$, with requested spacings
$\Delta x_{\max,k}=0.035/2^k$, $\delta_{q,k}=0.125/2^k$ and $M_{\rm tail}=8$. We stop at the first level $k\ge1$
such that $\Delta Q_k+2\sum_jp^{(k)}_{{\rm esc},j}\le\varepsilon^{\rm stop}_{\rm map}$, where $\Delta Q_k$ is the
largest change of the mapped nodes between levels $k-1$ and $k$. If the criterion is not met at $k=5$, the map
is flagged as not converged. All maps used in the figures met the criterion
(Table~\ref{tab:S_setups}). This is an empirical stability test of the map for the given numerical measure; it
does not bound the remaining map error, nor the error of the measure itself.
\end{itemize}
At $\alpha=0.01$, $T=0.5$, the Setup~O solution gives a dominant jump $3.0\times10^{-3}$ away from the AGS
overlap, with $\varepsilon_{\rm map}\simeq2.2\times10^{-3}$. A separate solution in Setup~R, followed by the
refined map, reduces the discrepancy to $2.6\times10^{-4}$. Setup~R changes both the optimization (tolerances,
grids) and the map resolution, so this comparison does not separate the two sources of error; it shows that the
map resolution is an important contribution in Setup~O.

\par\medskip
\textit{\bfseries Replica-symmetric check.}
For $\zeta^*=\delta_s$, $u(s,x)=\tanh x$ and $X_s=\psi^*+\sqrt{2as}\,Z$, so \eqref{eq:S_q_of_s} reduces to
\begin{equation}\label{eq:S_RS_check}
 q=\mathbb E\tanh^2\!\big(\psi^*+\sqrt{\alpha\beta r^{*2}s}\,Z\big),
\end{equation}
which coincides with the AGS overlap equation at the RS saddle point. In the retrieval region the exact minimizer
is expected to be a single atom. On a fixed mesh the optimizer may approximate an atom lying between two nodes by
masses on both neighbouring nodes. The two resulting jumps in $x_+$ are then separated by the local spacing of
the mapped nodes, $q(s_{i+1})-q(s_i)$. For the Setup~R solutions with
$n=32$ this spacing is $0.7$, $1.1$ and $1.8\times10^{-4}$ at $\alpha=0.01,0.015,0.02$. After the adaptive
refinement of Sec.~\ref{app:adaptive}, whose results are shown in the upper panel of
Fig.~\ref{fig:overlap_distribution_T0.5}, the two atoms are $1.6$--$6.8\times10^{-5}$ apart
(Table~\ref{tab:S_retrieval_control}).

\par\medskip
\textit{\bfseries Sign convention.}
The construction gives the distribution in the selected retrieval sector, supported on $q\ge0$. In the spin-glass
phase ($\psi^*=0$) the full distribution on $[-1,1]$ is the symmetric extension
$\frac12\nu_{\rm I}+\frac12(-\mathrm{id})_\#\nu_{\rm I}$, as in Sec.~\ref{sec:observables}.

\par\medskip
\textit{\bfseries Near-optimal measures.}
For Setup~O we also probe the sensitivity of the reconstructed distribution to near-optimal changes of the
masses at fixed $(r^*,\psi^*)$ and fixed mesh. Let $U$ be the reference value, $\operatorname{gap}$ its simplex gap,
$\epsilon_{\rm mach}$ the machine precision, and
\[
 \varepsilon_{\rm s}=\operatorname{gap}+10^{-8}+512\,\epsilon_{\rm mach}\max\{1,|U|\},
 \qquad
 \eta=128\,\epsilon_{\rm mach}\max\{1,|U|\}.
\]
A perturbed measure $w$ is accepted if, after an explicit evaluation, $J_{r^*,\psi^*}(w)\le
U-\operatorname{gap}+\varepsilon_{\rm s}-2\eta$. Under convexity, $U-\operatorname{gap}$ is a lower estimate of the
minimum on the mesh, so accepted measures are $\varepsilon_{\rm s}$-optimal; the term $10^{-8}$ is a fixed,
nonrigorous allowance for discretization errors. Candidates are generated along rays from the reference:
\begin{itemize}
\item up to six soft modes, with both signs, of the Hessian restricted to the active face (estimated by central
differences of the gradient), which only select directions;
\item up to six directions $e_i-w^*$ entering inactive nodes with the smallest gradient;
\item six directions $v-w^*$ with $v$ drawn from a Dirichlet$(\frac12,\dots,\frac12)$ law (fixed seed).
\end{itemize}
Along each ray the largest acceptable step is located by $22$ bisections within the simplex, and duplicate
measures are removed. Each accepted measure is mapped with its own $q(s)$, since the map depends on the measure.
For the spin-glass solutions at $T=0.5$, $\alpha=0.05$--$0.2$, the largest Wasserstein distance $W_1$ between a
sampled and the reference distribution is below $10^{-3}$, although the sum of absolute changes of the spherical
masses reaches $2$--$3.5\times10^{-2}$. The reconstructed distributions thus show a small observed sensitivity
among the tested perturbations. This finite sample does not explore all near-optimal measures, and $W_1$ does not
control individual masses. The diagnostic is not displayed in the figures, and it is much smaller than the
dependence on the mesh reported in Sec.~\ref{app:calibration}.

\section{Calibration of the numerical setup}\label{app:calibration}

\textit{\bfseries Free energy on the retrieval branch.}
On the equilibrium retrieval branch ($m^*>0$), RS is expected to be exact, so $f=f^{\rm AGS}$ and the
restriction inequality \eqref{eq:S_restricted_bound} predicts $f_n\le f^{\rm AGS}$. Table~\ref{tab:S_retrieval} compares Setup~O with the AGS retrieval solution over all points of
Fig.~\ref{fig:RS_check1} at which both the numerical solution and AGS select the retrieval branch (31 points). The
numerical solution switches to $m^*=0$ at the same load as AGS, within the load spacing $10^{-3}$, at all three
temperatures. All differences $f-f^{\rm AGS}$ but one are negative, as predicted, with magnitude up to
$3.7\times10^{-5}$. The exception, $+1.0\times10^{-7}$ at $\alpha=0.011$, $T=0.5$, is a grid-converged point whose outer
gap is $6.7\times10^{-7}$, so the excess lies within the numerical tolerance. The magnitude of $f-f^{\rm AGS}$ varies
regularly with $\alpha$, between nearly zero and its maximum, as expected if the mesh restriction dominates: the
restriction costs nothing when the RS atom falls on a node. These differences also include the inner and outer
optimization errors, the spatial and quadrature discretization, and the error of the AGS benchmark. For the point
with the largest difference ($\alpha=0.025$, $T=0.5$, $f-f^{\rm AGS}=-3.6\times10^{-5}$), re-evaluating the stored
measure with the spatial step and the quadrature spacing reduced by up to a factor $4$ changes $f$ by
$2\times10^{-9}$, so the difference is not a quadrature effect. The stored measure has two atoms at neighbouring
nodes ($s=0.654$ and $0.721$, with masses $0.36$ and $0.64$), which is how a fixed mesh represents a single atom
lying between two nodes; this is consistent with the mesh restriction as the origin of the difference. A direct
test confirms it: refining the mesh locally around the two atoms, at fixed field, raises $f$ by $3.4\times10^{-5}$
and reduces $|f-f^{\rm AGS}|$ at this point to $2.1\times10^{-6}$ (Sec.~\ref{app:adaptive}, control on the
retrieval branch). The Mattis
overlap differs from AGS by at most $8.1\times10^{-4}$. The value of $\mathcal P$ is insensitive to $m$ at first order near its maximum, so $m^*$ is less accurate than $f$.

\begin{table}[h!]
\centering
\small
\caption{Setup~O versus AGS on the equilibrium retrieval branch, over all points of Fig.~\ref{fig:RS_check1} at
which both select the retrieval branch.}
\label{tab:S_retrieval}
\begin{tabular}{cccc}
\toprule
$T$ & points & $\max|m^*-m^{\rm AGS}|$ & $\min$ / $\max$ of $f-f^{\rm AGS}$\\
\midrule
0.5 & 19 & $8.0\times10^{-4}$ & $-3.6\times10^{-5}$ / $+1.0\times10^{-7}$\\
0.6 & 10 & $4.2\times10^{-4}$ & $-2.8\times10^{-5}$ / $-5.2\times10^{-8}$\\
0.7 & 2  & $4.9\times10^{-4}$ & $-1.3\times10^{-5}$ / $-8.0\times10^{-6}$\\
\bottomrule
\end{tabular}
\end{table}

\par
\begin{figure}[h!]
    \centering
    \includegraphics[width=0.9\linewidth]{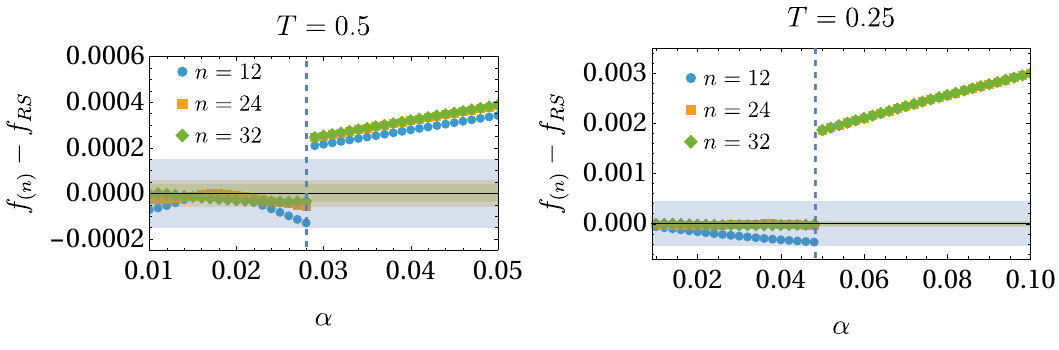}
    \caption{Signed difference $f_{(n)}-f_{RS}$ between the numerical and replica-symmetric free energies as
    a function of $\alpha$ at $T=0.5$ (left) and $T=0.25$ (right). Circles, squares and diamonds indicate
    the three mesh resolutions $n=12,24,32$ (Setups C$_{12}$, C$_{24}$, C$_{32}$), respectively. The vertical
    dashed lines mark the ferromagnetic transition. The shaded bands around zero have fixed half-widths
    ($1.5\times10^{-4}$, $6\times10^{-5}$, $4\times10^{-5}$ at $T=0.5$ and $4.5\times10^{-4}$, $6\times10^{-5}$, $4\times10^{-5}$ at
    $T=0.25$ for $n=12,24,32$), chosen to indicate the scale of the retrieval-side discrepancies; they are not computed
    error bars.}
    \label{fig:free_energy_gap_moderateT}
\end{figure}

\medskip
\textit{\bfseries Free energy: dependence on the mesh.}
Setups~C$_{12}$, C$_{24}$ and C$_{32}$ differ only in the number $n$ of mesh intervals; the spatial grid, the
quadrature controls and the tolerances are the same. They do not test the spatial or quadrature resolution.
On the spin-glass side, Fig.~\ref{fig:free_energy_gap_moderateT} shows a positive difference $f_n-f^{\rm AGS}$ at
all three resolutions. At $\psi^*=0$ the meshes with $n=12$ and $n=24$ have the same endpoint $B$ and are nested,
so the exact restricted values satisfy $f_{12}\le f_{24}$. The computed values agree with this ordering at all
loads where both resolutions select $\psi^*=0$: $f_{24}-f_{12}\in[3.5,4.3]\times10^{-5}$ for the 22 such loads at
$T=0.5$, and $f_{24}-f_{12}\in[0.7,2.0]\times10^{-5}$ for the 26 such loads at $T=0.25$. The Setup~R solutions at $T=0.5$ (Sec.~\ref{app:numerics:ising_overlap}) give the same ordering at
$\alpha=0.05,0.15,0.2$, with $f_{24}-f_{12}=4.3$, $6.6$, $7.5\times10^{-5}$ and $f_{32}-f_{24}=0.38$, $0.99$,
$1.26\times10^{-5}$. The ratio of successive increments, $11$, $6.7$ and $5.9$, is close to the value $6.9$ expected
for an error of order $n^{-2}$, as for a functional that is stationary in the measure. Under this assumption the
remaining correction at $n=32$ is about $0.5$--$1.6\times10^{-5}$; even assuming an error of order $n^{-1}$ it is
below $4\times10^{-5}$. In both cases it is more than an order of magnitude smaller than the gap
$f-f^{\rm AGS}$ at these loads. A direct test by local refinement of the mesh on the spin-glass branch
(Sec.~\ref{app:adaptive}) raises $f$ by $3.3$--$6.5\times10^{-6}$ with respect to $n=32$ at
$\alpha=0.05$--$0.2$, with a last increment of at most $1.0\times10^{-6}$; the estimates above are therefore
conservative. Together with
\eqref{eq:S_restricted_bound}, this supports interpreting the positive difference from AGS as an RSB
correction that grows, rather than vanishes, as the mesh is refined. The interpretation is conditional on the
errors $e_n$ of Sec.~\ref{app:numerics:structure}, which are not bounded rigorously. The spatial and quadrature
resolution was varied, at fixed measure, for the final adaptive measures at $\alpha=0.05$ and $0.1$, $T=0.5$, where
it changes $f$ by about $6\times10^{-8}$ (Sec.~\ref{app:adaptive}). The same test on five Setup~O solutions of the
spin-glass branch ($T=0.5$: $\alpha=0.2,0.8,1.43$; $T=0.25$: $\alpha=0.1,0.4$), with the spatial step and the
quadrature spacing reduced by up to a factor $8$ at fixed radius and masses, changes $f$ by $2.5\times10^{-9}$ to
$1.04\times10^{-7}$, at most $7.4\times10^{-5}$ of the local difference $f-f^{\rm AGS}$; successive changes decrease
by a factor of about $15$, and the last one is below $5\times10^{-10}$. On the finest grids the stored masses keep
simplex gaps between $7\times10^{-8}$ and $6.3\times10^{-7}$, within the inner tolerance of Setup~O. These are
fixed-measure sensitivities: they do not test the restriction of the measure to the mesh.

\par\medskip
\textit{\bfseries Ising overlap distribution.}
In the retrieval region, $x_+(q)$ should have a single jump of unit height at the AGS overlap. With Setup~R and
the refined map, the dominant jump at $T=0.5$ differs from the AGS overlap by $2.6\times10^{-4}$,
$2.3\times10^{-4}$ and $1.4\times10^{-4}$ at $\alpha=0.01,0.015,0.02$, and all reconstructed atoms lie within
$2.7\times10^{-4}$ of it. The splitting of the mass between neighbouring nodes is consistent with a fixed-mesh
approximation of a single atom. These fixed-mesh solutions are the starting point of the retrieval control of
Sec.~\ref{app:adaptive}; the upper panel of Fig.~\ref{fig:overlap_distribution_T0.5} shows the refined measures,
whose atoms lie within $2.4\times10^{-4}$ of $q^{\rm AGS}$ at $\alpha=0.01$--$0.025$
(Table~\ref{tab:S_retrieval_control}).

The same Setup~R calculation was repeated with $n=12$ and $n=24$ mesh intervals. Table~\ref{tab:S_overlap_mesh}
reports the Wasserstein distance between the reconstructed distributions. In the retrieval region the changes are
at most $1.1\times10^{-3}$. In the spin-glass region the distribution changes appreciably with $n$: between $n=24$
and $n=32$ the distance is $0.010$--$0.016$, more than ten times the sensitivity to near-optimal masses at fixed
mesh. The multi-jump structure persists at all resolutions, but on the fixed meshes the locations and masses of the
individual jumps are not converged. The adaptive refinement of Sec.~\ref{app:adaptive} resolves part of this
dependence.

\begin{table}[h!]
\centering
\small
\caption{Wasserstein distance $W_1$ between the overlap distributions reconstructed with $n$ and $n'$ mesh
intervals (Setup~R, $T=0.5$). At $\alpha=0.1$ the calculation with $n=24$ did not converge.}
\label{tab:S_overlap_mesh}
\begin{tabular}{cccc}
\toprule
$\alpha$ & $W_1(12,24)$ & $W_1(24,32)$ & $W_1(12,32)$\\
\midrule
0.010 & $4.7\times10^{-4}$ & $9.4\times10^{-5}$ & $3.8\times10^{-4}$\\
0.015 & $3.8\times10^{-4}$ & $7.2\times10^{-4}$ & $1.1\times10^{-3}$\\
0.020 & $3.8\times10^{-4}$ & $5.7\times10^{-4}$ & $9.5\times10^{-4}$\\
0.05 & $1.7\times10^{-2}$ & $9.8\times10^{-3}$ & $1.8\times10^{-2}$\\
0.1 & -- & -- & $2.0\times10^{-2}$\\
0.15 & $2.0\times10^{-2}$ & $1.5\times10^{-2}$ & $2.1\times10^{-2}$\\
0.2 & $2.1\times10^{-2}$ & $1.6\times10^{-2}$ & $2.2\times10^{-2}$\\
\bottomrule
\end{tabular}
\end{table}

On the fixed meshes, the two largest atoms $q_{(1)}<q_{(2)}$ sit at neighbouring nodes: their distance in $q$ is
$0.05$--$0.07$, $0.03$--$0.04$ and $0.02$--$0.03$ for $n=12,24,32$, i.e.\ the local node spacing. We therefore
describe the principal jump by its total mass $w_{(1)}+w_{(2)}$ and by its centroid
\begin{equation}\label{eq:S_jump_centroid}
 \bar q_{\rm EA}=\frac{w_{(1)}q_{(1)}+w_{(2)}q_{(2)}}{w_{(1)}+w_{(2)}},
\end{equation}
and the low-overlap part by the mass $M_<=\nu_{\rm I}([0,q_{(1)}))$ below the jump. Each of the two atoms taken
separately depends on where the nodes fall; for instance $q_{(2)}$ at $\alpha=0.05$ is $0.651$, $0.629$, $0.629$
for $n=12,24,32$, whereas at $n=32$ most of the jump mass ($0.67$ of $0.93$) sits at $q_{(1)}=0.609$. Table~\ref{tab:S_overlap_mass} lists
$M_<$ and $\bar q_{\rm EA}$. Both increase with $n$ at every load; the centroid changes by at most
$2\times10^{-3}$ between $n=24$ and $n=32$.

\begin{table}[h!]
\centering
\small
\caption{Mass below the principal jump and centroid \eqref{eq:S_jump_centroid} of the jump on the fixed meshes
(Setup~R, $T=0.5$). At $\alpha=0.1$ the calculation with $n=24$ did not converge. The results of the adaptive
refinement are in Table~\ref{tab:S_adaptive_law}.}
\label{tab:S_overlap_mass}
\begin{tabular}{ccccccc}
\toprule
 & \multicolumn{3}{c}{$M_<$} & \multicolumn{3}{c}{$\bar q_{\rm EA}$}\\
\cmidrule(lr){2-4}\cmidrule(l){5-7}
$\alpha$ & $n=12$ & $n=24$ & $n=32$ & $n=12$ & $n=24$ & $n=32$\\
\midrule
0.05 & 0.045 & 0.069 & 0.074 & 0.610 & 0.614 & 0.614\\
0.1  & 0.062 & --    & 0.098 & 0.646 & --    & 0.652\\
0.15 & 0.074 & 0.105 & 0.115 & 0.671 & 0.677 & 0.678\\
0.2  & 0.083 & 0.116 & 0.129 & 0.691 & 0.696 & 0.698\\
\bottomrule
\end{tabular}
\end{table}

\section{Adaptive refinement of the mesh}\label{app:adaptive}

The fixed meshes \eqref{eq:S_mesh} distribute the nodes uniformly in $\tau=-\log(1-s)$, irrespective of where
the optimal measure carries mass. To test the spin-glass results of Sec.~\ref{sec:moderate_T} at higher
resolution where it matters, we refine the mesh locally at $T=0.5$, $\alpha=0.05,0.1,0.15,0.2$ (Setup~A of
Table~\ref{tab:S_setups}). The same procedure, applied at fixed field to four retrieval points, serves as a
control and gives the upper panel of Fig.~\ref{fig:overlap_distribution_T0.5} (see the end of this section).

\par\medskip
\textit{\bfseries Fixed field.}
All four loads lie on the spin-glass branch: the field search of Setup~R selects $\psi^*=0$, and the
numerical solution switches from retrieval to spin glass between $\alpha=0.028$ and $0.029$
(Sec.~\ref{app:calibration}). The AGS transition lies at $\alpha_F^{\rm AGS}(0.5)=0.02808$ and the AGS retrieval
spinodal at $\alpha_M^{\rm AGS}(0.5)=0.05882$, so that $\alpha=0.05$ lies in the mixed region and the other three
loads beyond the spinodal. At $\alpha=0.05$ the AGS retrieval free energy exceeds the spin-glass free energy of
this section by $0.031$; at $\alpha=0.1$ no AGS retrieval solution exists. By
Lemma~\ref{lem:S_ABCHIM}(v), $G$ is even, so $\psi=0$ is a stationary point of $\mathcal P$. We therefore fix
$\psi=0$ and do not repeat the field search on the refined meshes. This removes a difficulty of the outer search:
after a refinement at the selected field, the refined value would be compared with values at other fields
computed on the coarser mesh, which are biased in the same direction as \eqref{eq:S_restricted_bound}. The
refinement raises the spin-glass free energy by less than $7\times10^{-6}$ (Table~\ref{tab:S_adaptive_f}), four
orders of magnitude less than this margin, so it cannot change the selected branch. The results below describe the
spin-glass branch; their identification with equilibrium rests on this selection.

\par\medskip
\textit{\bfseries Refinement rule.}
We start from the Setup~R mesh with $n=32$ (33 nodes) at $\psi=0$. In each round, every interval
$[\tau_j,\tau_{j+1}]$ adjacent to a node with mass larger than $10^{-6}$ is bisected in $\tau$; all previous nodes
are kept, and the previous masses are used as the starting point. The full radial search of
Sec.~\ref{app:numerics:radial} is then repeated on the new mesh, with the controls of Setup~R. We perform two
rounds, which give $33\to44\to65$ nodes at $\alpha=0.05,0.1$ and $33\to45\to67$ nodes at $\alpha=0.15,0.2$.
After the second round the mesh is frozen. Unresolved competitive radii are re-solved, starting from rescaled
variables with a larger iteration budget, and the radial search is repeated on the frozen mesh; the selected
measure is accepted only if it passes the tests of Sec.~\ref{app:numerics:diagnostics} with the original
tolerances. The overlap distributions of the initial and final measures are reconstructed with the refined map
of Sec.~\ref{app:numerics:ising_overlap}; the intermediate measures were not mapped.

Since the refined meshes contain the initial ones, \eqref{eq:S_restricted_bound} implies that the exact restricted
free energy cannot decrease from one round to the next. The computed values need not obey this ordering exactly,
because inserting nodes also changes the discrete Cole--Hopf steps on the subdivided intervals; the increments
below are therefore observed sensitivities, not bounds.

\par\medskip
\textit{\bfseries Free energy.}
Table~\ref{tab:S_adaptive_f} reports the free energy on the initial mesh and its increments in the two rounds.
At every load the free energy increases, as predicted by \eqref{eq:S_restricted_bound}. The first round
contributes $3$--$6\times10^{-6}$; the second contributes between $1.8\times10^{-7}$ and $1.0\times10^{-6}$. The
ratio of the two increments, between $5$ and $17$, decreases with $\alpha$ and exceeds the value $4$ expected
for an error of second order in the local spacing under bisection: the first round is dominated by filling
regions of the mesh where the measure lacked nodes (see below). Two rounds do not determine a convergence
order, and we do not extrapolate. If the subsequent increments decreased at least by a factor $4$ per round, the
remaining correction would be below one third of the last increment, i.e.\ below $3.4\times10^{-7}$ at all
four loads. The total change with respect to $n=32$, $3.3$--$6.5\times10^{-6}$, is consistent with the estimates of
Sec.~\ref{app:calibration} and confirms that the mesh contributes much less than the gap $f-f^{\rm AGS}$.

At $\alpha=0.15$ the frozen-mesh search initially left one competitive radius unresolved: at $r=4.224685$, on the
same radial peak as the selected radius $r^*=4.224817$, the inner solve stopped at gap $1.0225\times10^{-7}$, above
the tolerance $10^{-7}$. We re-solved the inner problem at this radius, starting from the masses of the selected
solution, with the original objective and tolerance. The solve converged (gap $4.3\times10^{-8}$), and the value at
this radius remains $9.5\times10^{-10}$ below the selected one. The selected radius, masses, free energy and
overlap distribution are therefore unchanged, and the point passes the tests of
Sec.~\ref{app:numerics:diagnostics}. Similarly, at $\alpha=0.05$ the selected inner solve of the intermediate
round (44 nodes) had initially stopped at gap $1.48\times10^{-7}$; re-solved from its stored masses at the same
radius, it converges (gap $5.5\times10^{-8}$) with a change of $A$ of $1.3\times10^{-11}$, so $\Delta f_1$ and
$\Delta f_2$ are unchanged.

\par\medskip
\textit{\bfseries Spatial and quadrature resolution.}
For the final measures at $\alpha=0.05$ and $0.1$, and for the initial and intermediate measures at
$\alpha=0.05$, we re-evaluated the functional at fixed radius and masses with the spatial step and the
quadrature spacing both divided by $2^k$, up to $k=4$ ($\alpha=0.05$, final measure) or $k=2$--$3$ (the others).
The free energy changes by $5.9\times10^{-8}$ at $\alpha=0.05$ and $5.3\times10^{-8}$ at $\alpha=0.1$ with
respect to the production grid; successive changes decrease by a factor of about $16$, and the last one is below
$10^{-10}$. Enlarging the tail margin of the spatial grid changes $f$ by at most $10^{-10}$. The quadrature error
is therefore far below both the mesh contribution and the gap $f-f^{\rm AGS}$. The increments between meshes are
nearly unaffected: on the finest common grid, $f_{44}-f_{33}=3.13\times10^{-6}$ (a change of $0.5\%$),
$f_{65}-f_{44}=1.50\times10^{-7}$ (a change of $18\%$, as this increment is comparable with the quadrature
correction), and $f_{65}-f_{33}=3.28\times10^{-6}$ (a change of $1.4\%$). These are fixed-measure sensitivities:
on the finer grids the stored masses are no longer exactly optimal (gaps up to $1.2\times10^{-7}$), and the
values were not re-optimized.

\begin{table}[h!]
\centering
\small
\caption{Free energy on the spin-glass branch ($\psi=0$, $T=0.5$) under adaptive refinement (Setup~A).
$f_{33}$ is the value on the initial mesh ($n=32$, equal to Setup~R); $\Delta f_1$ and $\Delta f_2$ are the
changes in the first and second round. The status refers to the final frozen mesh.}
\label{tab:S_adaptive_f}
\begin{tabular}{cccccc}
\toprule
$\alpha$ & nodes & $f_{33}$ & $\Delta f_1$ & $\Delta f_2$ & status\\
\midrule
0.05 & $33\to44\to65$ & $-0.573\,257\,66$ & $3.14\times10^{-6}$ & $1.82\times10^{-7}$ & converged$^{a}$\\
0.1  & $33\to44\to65$ & $-0.659\,070\,33$ & $4.25\times10^{-6}$ & $4.75\times10^{-7}$ & converged\\
0.15 & $33\to45\to67$ & $-0.732\,222\,68$ & $4.89\times10^{-6}$ & $7.93\times10^{-7}$ & converged$^{b}$\\
0.2  & $33\to45\to67$ & $-0.798\,590\,85$ & $5.51\times10^{-6}$ & $1.01\times10^{-6}$ & converged\\
\bottomrule
\multicolumn{6}{l}{\footnotesize $^{a}$ After re-solving the inner problem of the intermediate round; see text.}\\
\multicolumn{6}{l}{\footnotesize $^{b}$ After re-solving one competitive radius; see text.}\\
\multicolumn{6}{l}{\footnotesize At $\alpha=0.2$ the two rounds come from an earlier run with the same controls; the intermediate measure}\\
\multicolumn{6}{l}{\footnotesize was not stored.}
\end{tabular}
\end{table}

\par\medskip
\textit{\bfseries Overlap distribution.}
Table~\ref{tab:S_adaptive_law} compares the distributions on the initial and final meshes. We define the
principal jump as the two largest atoms when they sit at adjacent nodes, and as the largest atom otherwise; this
is the case only at $\alpha=0.15$ on the final mesh, where the second largest atom belongs to the low-overlap part.
The refinement has five effects.
\begin{itemize}
\item \emph{The principal jump is a single atom.} The distance between the two atoms of the jump shrinks with the
local spacing, from $0.021$, $0.025$, $0.028$, $0.030$ to $0.0054$, $0.0066$, $0$ and $0.0082$ at
$\alpha=0.05,0.1,0.15,0.2$, while the centroid \eqref{eq:S_jump_centroid} moves by at most $4\times10^{-3}$. At
$\alpha=0.05$ the centroid of the jump in the variable $s$ is $0.8799$, $0.8814$ and $0.8817$ in the three
rounds, while the masses of the two nodes are redistributed ($0.67/0.25$, $0.31/0.59$, $0.59/0.31$). This is the
behaviour expected from a single atom lying between two nodes. The first-order test below points the same way. No mass appears above the jump (less than
$10^{-14}$).
\item \emph{The low-overlap part behaves as a density.} In the region refined at every round, the mass per node
halves when the number of nodes doubles: at $\alpha=0.05$, for $s\le0.6$, it is about $9\times10^{-3}$,
$4.5\times10^{-3}$ and $2\times10^{-3}$ in the three refinement levels. At all four loads, for $q<0.35$ the final mesh has four times as many massive nodes as the initial one, and
the mean mass per node is four times smaller ($9$--$14\times10^{-3}$ against $2.3$--$3.4\times10^{-3}$). The masses of adjacent nodes alternate between larger
and smaller values. This is consistent with the stationarity of the functional: moving mass between neighbouring
nodes changes the free energy only at second order in the displacement, so individual masses are poorly
determined, whereas the distribution function at scales larger than the spacing is not. Indeed, the smoothed
distribution function $X(q)$, obtained by linear interpolation of the points $(q_i,F(q_i)-w_i/2)$ through the
atoms with mass above $10^{-6}$ ($F$ being the right-continuous distribution function), differs between the
initial and final meshes by at most $2.6$, $5.5$, $5.2$ and $3.8\times10^{-4}$ on $0.1\le q\le0.4$ at
$\alpha=0.05,0.1,0.15,0.2$, while the individual masses change by a factor of four. The mass at the node $s=0$
halves at each round (at $\alpha=0.05$: $5.1$, $2.7$ and $1.3\times10^{-3}$), consistent with the absence of an
atom at $q=0$.
\item \emph{The positions of the low-overlap nodes are nearly stationary.} The mass optimization does not impose
the stationarity identity \eqref{eq:S_stationarity}, which expresses stationarity with respect to the positions of
the atoms (on the fixed mesh of Setup~O it fails by $0.06$ for a single atom). On the final measures it holds at
all massive nodes of the low-overlap part to within $2.3$, $2.4$, $7.7$ and $2.3\times10^{-6}$ at
$\alpha=0.05,0.1,0.15,0.2$. This is the behaviour expected when these nodes discretize the support of a
continuous component.
\item \emph{The mass below the jump increases.} $M_<$ increases by $0.025$--$0.068$, more at larger loads. At
$\alpha=0.05$ and $0.1$, where the intermediate measures are available, $M_<$ is $0.074$, $0.093$, $0.099$ and
$0.098$, $0.122$, $0.132$ in the three rounds: the increments decrease by a factor of about $3$. At
$\alpha=0.15,0.2$ only two levels are available. The values of $M_<$ remain lower estimates.
\item \emph{A region without mass below the jump shrinks.} On every final mesh except $\alpha=0.2$, the nodes
between the last massive node of the low-overlap part and the jump carry no mass. The width of this region in
$q$ decreases from $0.12$, $0.14$, $0.11$, $0.12$ on the initial mesh to $0.044$, $0.053$, $0.024$ and $0$ on the
final one. The refinement rule bisects only intervals adjacent to massive nodes, so such a region can shrink only
from its edges. A first-order test of this region is described below.
\end{itemize}
The Wasserstein distance between the initial and final distributions is $0.009$--$0.013$, comparable to the
change between $n=24$ and $n=32$ on the fixed meshes (Table~\ref{tab:S_overlap_mesh}).

\par\medskip
\textit{\bfseries First-order test at fixed measure.}
To probe the region below the jump without re-optimizing, we take the final measure and insert $40$ test nodes
with zero mass, uniformly spaced in $\tau$, in a window that extends from the last massive node below the jump to
one mesh interval above the jump. The radius and all other nodes and masses are kept fixed. For the exact
functional the zero-mass nodes leave $J$ unchanged; numerically they change it by at most $1.4\times10^{-9}$. On
the augmented mesh we compute the reduced derivatives
\begin{equation}\label{eq:S_reduced_derivative}
 d_j=\partial_jJ_{r^*,0}-\min_{i:\,w_i>10^{-6}}\partial_iJ_{r^*,0}
\end{equation}
at the test nodes. A negative $d_j$ means that moving mass to node $j$ lowers $J$ at first order, so that the
measure is not optimal on the augmented mesh. We find:
\begin{itemize}
\item \emph{In the massless region below the jump}, $d_j>0$ at all test nodes. The smallest values,
$9.3\times10^{-8}$, $4.6\times10^{-8}$ and $6.2\times10^{-8}$ at $\alpha=0.05,0.1,0.15$, occur at the lower edge of
the region, and $d_j$ grows to $5$--$10\times10^{-7}$ inside it. For comparison, at $\alpha=0.2$, where there is no
such region, the test nodes in the low-overlap part just below the jump give $4\times10^{-9}\le d_j\le3\times10^{-8}$,
as expected on the support of the measure.
\item \emph{Between the two nodes of the principal jump} ($\alpha=0.05,0.1$), $d_j$ reaches $-2.0\times10^{-7}$ and
$-4.0\times10^{-7}$: mass would move from the two nodes to an intermediate point, as expected when a single atom
lies between them.
\item \emph{Above the jump}, $d_j\ge-6.8\times10^{-8}$, within the tolerance.
\end{itemize}
Two further tests limit what can be concluded about the massless region. First, inserting test nodes over the
whole low-overlap support (one between each pair of consecutive nodes) gives $|d_j|$ up to $3.5$--$6.7\times10^{-7}$
between massive nodes, and shifts the computed functional by about $10^{-7}$: at this resolution the reduced
derivatives are resolved only to about $10^{-7}$, so the positive values in the massless region are not
significantly larger than on the support. Second, the same test applied to the initial (33-node) measures gives
$d_j>0$ throughout the then wider massless region at $\alpha=0.05,0.15,0.2$; nevertheless, five or six new nodes in
that region acquired mass under refinement. (At $\alpha=0.1$ it gives $d_j$ down to $-7\times10^{-7}$ at
$q\simeq0.51$--$0.53$, near nodes that later acquired mass.) A positive test at fixed measure therefore does not
predict whether the region persists, and we draw no conclusion from it about the support below the jump. The
negative values between the two nodes of the jump, which are larger than these resolution limits, remain
indicative of a single atom.

\begin{table}[h!]
\centering
\small
\caption{Overlap distribution on the spin-glass branch ($T=0.5$) on the initial mesh ($n=32$, 33 nodes) and on
the final adaptive mesh (65 or 67 nodes): centroid $\bar q_{\rm EA}$ and total mass of the principal jump, mass
$M_<$ below it, width $\ell_0$ in $q$ of the massless region below the jump, and Wasserstein distance between the
two distributions.}
\label{tab:S_adaptive_law}
\begin{tabular}{cccccccccc}
\toprule
 & \multicolumn{2}{c}{$\bar q_{\rm EA}$} & \multicolumn{2}{c}{jump mass} & \multicolumn{2}{c}{$M_<$} &
 \multicolumn{2}{c}{$\ell_0$} & $W_1$\\
\cmidrule(lr){2-3}\cmidrule(lr){4-5}\cmidrule(lr){6-7}\cmidrule(lr){8-9}
$\alpha$ & initial & final & initial & final & initial & final & initial & final & \\
\midrule
0.05 & 0.614 & 0.616 & 0.926 & 0.901 & 0.074 & 0.099 & 0.124 & 0.044 & 0.009\\
0.1  & 0.652 & 0.654 & 0.902 & 0.868 & 0.098 & 0.132 & 0.142 & 0.053 & 0.011\\
0.15 & 0.678 & 0.681 & 0.885 & 0.834 & 0.115 & 0.166 & 0.110 & 0.024 & 0.013\\
0.2  & 0.698 & 0.702 & 0.871 & 0.803 & 0.129 & 0.197 & 0.116 & 0    & 0.013\\
\bottomrule
\end{tabular}
\end{table}

\par\medskip
\textit{\bfseries Control on the retrieval branch.}
To test whether the refinement itself generates a low-overlap component, we applied the same procedure (two
rounds of support refinement, then the radial recovery and the observable map on the frozen final mesh) to
four equilibrium retrieval points at $T=0.5$, starting from the Setup~R solutions at $\alpha=0.01,0.015,0.02$
and from the Setup~O solution at $\alpha=0.025$, the point with the largest difference in
Table~\ref{tab:S_retrieval}. Each point keeps the optimization controls of its starting setup; all maps use the
refined map of Sec.~\ref{app:numerics:ising_overlap}. The final measures are those shown in the upper panel of
Fig.~\ref{fig:overlap_distribution_T0.5}. The field is held at its stored
value $\psi^*$ and is not re-optimized after refinement. Only the two nodes of the jump carry mass, so the mesh
grows from 33 to 36 to 39 nodes. All four final solutions are grid converged, with simplex gap below $10^{-7}$
and converged observable maps. Table~\ref{tab:S_retrieval_control} summarizes the results.
\begin{itemize}
\item \emph{Free energy.} The difference $f-f^{\rm AGS}$ stays negative and its magnitude decreases at every
round: by $70\%$ at $\alpha=0.01$ and by $94$--$95\%$ at the other three loads, to $0.8$--$2.1\times10^{-6}$. At
$\alpha=0.025$ the refinement raises $f$ by $3.4\times10^{-5}$, whereas refining the spatial and quadrature grids
on the stored measure changes it by $2\times10^{-9}$ (Sec.~\ref{app:calibration}). The difference reported in
Table~\ref{tab:S_retrieval} therefore comes mainly from the restriction of the measure to the mesh. We do not
attribute the remainder uniquely: it includes the error from freezing the field, since the Mattis overlap
computed from the refined solution differs from $\psi^*/\beta$ by up to $3.8\times10^{-4}$.
\item \emph{The jump.} The jump remains carried by two atoms. Their separation in $q$ shrinks by a factor of
about four, as the local node spacing does, to $1.6$--$6.8\times10^{-5}$. Their centroid lies within
$2\times10^{-4}$ of $q^{\rm AGS}$ at the end, although its distance from $q^{\rm AGS}$ does not decrease at every
round.
\item \emph{No low-overlap component.} The mass outside the two atoms is below $10^{-15}$ at all four loads, that
is, zero within floating-point precision; the stored laws were not truncated. On the spin-glass branch the same
procedure gives $M_<=0.10$--$0.20$ (Table~\ref{tab:S_adaptive_law}).
\end{itemize}
The refinement procedure therefore does not create a low-overlap component where the RS solution is exact. The
comparison is made at different loads ($\alpha\le0.025$ against $\alpha\ge0.05$), so it does not exclude
discretization effects that depend on the load.

\begin{table}[h!]
\centering
\small
\caption{Control on the retrieval branch at $T=0.5$: difference from AGS before and after two rounds of adaptive
refinement at fixed field, separation $\Delta q$ in $q$ of the two atoms of the jump, distance of their centroid
from $q^{\rm AGS}$, and mass outside the two atoms after refinement.}
\label{tab:S_retrieval_control}
\begin{tabular}{cccccccc}
\toprule
 & & \multicolumn{2}{c}{$f-f^{\rm AGS}$} & \multicolumn{2}{c}{$\Delta q$} & & \\
\cmidrule(lr){3-4}\cmidrule(lr){5-6}
$\alpha$ & setup & initial & final & initial & final & $|\bar q-q^{\rm AGS}|$ & mass outside\\
\midrule
0.01  & R & $-2.5\times10^{-6}$ & $-7.6\times10^{-7}$ & $6.5\times10^{-5}$ & $1.6\times10^{-5}$ & $9.5\times10^{-5}$ & $1.4\times10^{-16}$\\
0.015 & R & $-1.6\times10^{-5}$ & $-7.7\times10^{-7}$ & $1.1\times10^{-4}$ & $2.8\times10^{-5}$ & $2.8\times10^{-5}$ & $2.8\times10^{-16}$\\
0.02  & R & $-3.1\times10^{-5}$ & $-1.6\times10^{-6}$ & $1.8\times10^{-4}$ & $4.5\times10^{-5}$ & $5.5\times10^{-5}$ & $6.3\times10^{-16}$\\
0.025 & O & $-3.6\times10^{-5}$ & $-2.1\times10^{-6}$ & $2.7\times10^{-4}$ & $6.8\times10^{-5}$ & $1.9\times10^{-4}$ & $5.8\times10^{-16}$\\
\bottomrule
\end{tabular}
\end{table}

\par\medskip
\textit{\bfseries What remains open.}
The adaptive data support three statements: the mesh contribution to the free energy on the spin-glass branch
is a few $10^{-6}$ at $n=32$ and, under the assumption stated above, a few $10^{-7}$ after refinement, while the
spatial and quadrature contribution is at most about $10^{-7}$; the principal jump is a single atom whose position is stable within a
few $10^{-3}$; and the low-overlap part behaves as a continuous component, with a mesh-independent distribution
function and nearly stationary node positions. The same procedure produces no low-overlap mass on the
retrieval branch. They do not determine $M_<$ to better than a few hundredths at
$\alpha=0.15,0.2$, nor whether the massless region below the jump closes in the limit: it shrinks under
refinement, and the first-order test at fixed measure does not decide it.

\section{The retrieval spinodal at positive temperature}\label{app:spinodal}

\subsection{Definition}

At fixed $\alpha$ and $0<T<1$ we use the fixed-field functional of \eqref{eq:fixed_field_parisi} and the
quantities of Sec.~\ref{sec:observables},
\begin{equation}\label{eq:S_D}
 \mathcal R_{\alpha,T}(m)=\partial_\psi G_{\alpha,T}(\beta m),
 \qquad
 \mathcal D_{\alpha,T}(m)=\mathcal R_{\alpha,T}(m)-m,
 \qquad
 \partial_m\mathcal P(\beta m)=\beta\,\mathcal D_{\alpha,T}(m).
\end{equation}
A crossing of $\mathcal D_{\alpha,T}$ from positive to negative values as $m$ increases is a local maximum of
$\mathcal P$, i.e.\ a (possibly metastable) retrieval state. We follow the high-$m$ lobe of $\mathcal D_{\alpha,T}$
and define its height
\begin{equation}\label{eq:S_lambda}
 \lambda(\alpha,T)=\max_{m\ \text{in the followed lobe}}\mathcal D_{\alpha,T}(m).
\end{equation}
The lobe height is positive below the spinodal and negative above it. The critical load $\alpha_c(T)$ is the root
of $\lambda(\alpha,T)=0$; at a smooth fold, $\mathcal D=\partial_m\mathcal D=0$ at the fold magnetization. This
criterion locates the disappearance of the followed retrieval branch. It is distinct from the equilibrium
ferromagnetic transition $\alpha_F(T)$, which compares branch free energies. When the Parisi measure is restricted
to a family of $K$ atoms, the same construction defines the spinodal $\alpha_c^{(K)}(T)$ of that family.

\par\medskip
\textit{\bfseries Admissible magnetizations.}
By \cite[(2.36)]{S:ali2026free}, $0\le\partial_x\varphi(0,x)\le\tanh x$ for $x\ge0$. At a regular point the envelope
theorem gives $\mathcal R_{\alpha,T}(m)=\partial_x\varphi(0,\beta m)\le\tanh(\beta m)$. Every positive stationary point
therefore satisfies $m\le\tanh(\beta m)$. For $T<1$ this gives $m\le m_{\rm CW}$, where $m_{\rm CW}$ is the positive
root of $m=\tanh(\beta m)$; for $T\ge1$ there is no positive stationary point. The search is restricted to
$m\in[m_{\min},m_{\rm CW}]$.

\subsection{Moderate temperatures ($T\ge0.05$)}\label{app:spinodal:generic}

The numerical settings quoted in this subsection are those of the current code; the configuration of each
imported row is not stored, but the observed bracket widths and statuses are.

\par\medskip
\textit{\bfseries One-atom predictor.}
For a single atom $\zeta=\delta_s$, with $a=\alpha\beta r^2/2$ and $X=\psi+\sqrt{2as}\,Z$,
\begin{equation}
 \mathcal J_1(r,s;\psi)=\alpha R(r)+a(1-s)+\mathbb E\log\cosh X+\frac\alpha2\Big[\frac{s}{1-s}+\log(1-s)\Big],
 \qquad
 \mathcal R_1=\mathbb E\tanh X .
\end{equation}
With $q=\mathbb E\tanh^2X$, its derivatives are
\begin{equation}
 \partial_s\mathcal J_1=-a\,q+\frac{\alpha s}{2(1-s)^2},
 \qquad
 \partial_{\log r}\mathcal J_1=\alpha(1-r^2)+2a(1-sq).
\end{equation}
The first follows from $\partial_{\sigma^2}\mathbb E\log\cosh(\psi+\sigma Z)=\frac12\mathbb E\,{\rm sech}^2X$; the second from
$r\partial_ra=2a$. Gaussian moments are computed with a trapezoidal rule of spacing $0.25/\max(1,\sigma)$,
$\sigma=\sqrt{2as}$, on $|z|\lesssim8.5$. At fixed $r$ we minimize over $\tau=-\log(1-s)$ (initial grid of 49 nodes up
to the support bound of Lemma~\ref{lem:S_ABCHIM}(iv)), locating the root of $\partial_s\mathcal J_1$ by Brent's method.
The radial maximum is the root of the optimized radial derivative, found from a scan of 41 values of $\log r$ within
the bounds of Lemma~\ref{lem:S_radial_bounds}; along a sequence of fields it is followed by a damped Newton
iteration on the two stationarity equations.

\par\medskip
\textit{\bfseries Optimality over general measures.}
The one-atom value is an upper bound on the unrestricted minimum at fixed $(r,\psi)$. To test whether it is the
minimum, the candidate atom is embedded in a mesh uniform in $\tau$ (with $n+1$ nodes) augmented by $\tau_*$ and
$\tau_*(1\pm0.02)$, $\tau_*(1\pm0.06)$, and the simplex gap \eqref{eq:S_gap} of the full discretized functional of
Sec.~\ref{app:numerics} is evaluated at the unit mass on $\tau_*$. This tests whether transferring mass from the
atom to any other node of the augmented mesh, i.e.\ a perturbation outside the RS ansatz, lowers the functional at
first order. The candidate passes if the gap is at most the inner tolerance, at a coarse (tolerance
$2\times10^{-6}$) and, for decisive fields, at a fine resolution (twice the number of intervals, half the spatial
and quadrature spacing, tolerance $5\times10^{-7}$); the current notebook uses $n=32$ and $64$ intervals. The test
is part of the field solve and does not depend on whether the multi-atom fallback below is enabled. For decisive fields we also prune
competing radial maxima: since $P_a$ is nondecreasing in $a$ (Lemma~\ref{lem:S_ABCHIM}(i) gives
$\partial_x^2\varphi\ge0$), for $r\in[r_L,r_R]$
\begin{equation}
 V(r,\psi)\le\alpha\max_{\rho\in[r_L,r_R]}R(\rho)+P_{a(r_R)}(\delta_s,\psi)+\alpha E(\delta_s),
\end{equation}
and intervals whose bound lies below the candidate are discarded. A multi-atom fallback (movable atoms, up to 24)
is available when the one-atom test fails. It was enabled for the data used in the figures, but it was never
selected: at all 186 temperatures, both endpoints of the final load bracket are one-atom solutions that pass the
coarse and the fine test, with zero recorded gap. (Some of the 13 sentinel fields per temperature are recorded as
unverified; none of them is a bracket endpoint.)

\par\medskip
\textit{\bfseries Lobe and load bracket.}
At each load, $\mathcal D_{\alpha,T}$ is sampled on 25 values of $m\in[m_{\min},m_{\rm CW}]$; the rightmost interior
maximum is refined by bounded scalar optimization, and $\mathcal D$ is checked at $m_{\rm peak}\pm0.01$. A sign is
assigned to $\lambda$ only if the checks pass and $|\lambda|>\varepsilon_{\rm sign}=10^{-7}$; a negative sign also
requires an interior, bracketed lobe maximum. Starting from $\alpha=0.01$, the load is decreased until a verified
positive lobe is found and increased until a verified negative one is found. The bracket $[\alpha_-,\alpha_+]$ is then
narrowed by regula falsi with the Illinois modification \cite{S:dowell1971modified}: trial loads are kept at least
$0.1\,\delta\alpha$ from the endpoints, and the interpolation weight of an endpoint retained twice in a row is halved.
The reported estimate is the secant zero of the actual endpoint heights,
\begin{equation}\label{eq:S_secant}
 \widehat\alpha_c=\frac{\alpha_-\lambda(\alpha_+)-\alpha_+\lambda(\alpha_-)}{\lambda(\alpha_+)-\lambda(\alpha_-)} .
\end{equation}
The bracket is accepted when its width is at most $\delta\alpha$, both endpoint signs are verified after a final
recomputation, and none of 13 sentinel fields at the upper load has a verified $\mathcal D>\varepsilon_{\rm sign}$.
Otherwise the result is labelled \emph{uncertain}.

\par\medskip
\textit{\bfseries Accuracy.}
For $T\ge0.05$ the followed retrieval state lies above the crossing of the AT line with the RS spinodal
($T\simeq0.0251$), where RS is exact. The estimates \eqref{eq:S_secant} agree with an independently computed AGS
spinodal to within $3.2\times10^{-12}$ at all 186 temperatures. This agreement reflects the accuracy of the
one-atom moments, which solve the same equations as AGS; the load brackets themselves have widths between
$3.6\times10^{-8}$ and $3.8\times10^{-7}$. That RS is optimal near the spinodal is supported instead by the
optimality test above, which every bracket endpoint passes. The test is local (first order) and made on a finite
mesh; it is numerical evidence for RS optimality near the followed retrieval state, not a proof that no distant
multi-atom solution exists.

\subsection{Low temperatures ($0.008\le T\le0.045$): finite atomic families}\label{app:spinodal:lowT}

\textit{\bfseries $K$-atom functional.}
For $T\le0.045$ we restrict the measure to $K$ movable atoms,
\begin{equation}
 \zeta_K=\sum_{i=1}^Kw_i\delta_{s_i},
 \qquad 0<s_1<\cdots<s_K<1,
 \qquad s_i=1-e^{-\tau_i},
\end{equation}
with ordered $\tau_i$ parametrized by exponentials of their increments and weights by a softmax. With
$C_i=\sum_{j\le i}w_j$, the cumulative distribution is $0$ on $[0,s_1)$, $C_i$ on $[s_i,s_{i+1})$ and $1$ on $[s_K,1]$.
The spherical term is evaluated exactly,
\begin{equation}
 2E(\zeta_K)=\frac{s_1}{D(s_1)}+\sum_{i=1}^{K-1}\frac{s_{i+1}-s_i}{D(s_{i+1})}\,
 L\!\left(\frac{C_i(s_{i+1}-s_i)}{D(s_{i+1})}\right)+\log(1-s_K),
\end{equation}
and the Parisi term by the recursion of Sec.~\ref{app:numerics:atomic}: the exact profile $\log\cosh x+a(1-s_K)$ on
$[s_K,1]$, Cole--Hopf steps between atoms, and a heat step of variance $2as_1$ at $x=\psi$, which also gives the response
$\mathcal R$. The support bound of Lemma~\ref{lem:S_ABCHIM}(iv) is imposed as
$\tau_K<(1-10^{-10})\log(1+\beta r^2)$ through a monotone compression of the increments.

\par\medskip
\textit{\bfseries Gaussian-cell kernel.}
Each profile is stored on a uniform grid of spacing $1/\rho_x$ and half-width $12\sqrt{2a(1-s_i)}+14$, and represented
as continuous and piecewise linear, continued outside the grid with slopes $\mp1$. For a Cole--Hopf step of variance
$\sigma^2$ and coefficient $c$, a cell $[L,R]$ on which $f(y)=a_0+b(y-x)$ contributes exactly
\begin{equation}\label{eq:S_cell}
 \int_{(L-x)/\sigma}^{(R-x)/\sigma}\frac{e^{-z^2/2}}{\sqrt{2\pi}}e^{c(a_0+b\sigma z)}\,dz
 =e^{ca_0+c^2b^2\sigma^2/2}\Big[\Phi\Big(\tfrac{R-x}{\sigma}-cb\sigma\Big)-\Phi\Big(\tfrac{L-x}{\sigma}-cb\sigma\Big)\Big],
\end{equation}
where $\Phi$ is the standard normal distribution function. With $f_\mp$ the end values at $x_\mp$ and
$a_\mp=f_\mp\mp(x-x_\mp)$, the two tails contribute $e^{ca_-+c^2\sigma^2/2}\Phi((x_--x)/\sigma+c\sigma)$ and
$e^{ca_++c^2\sigma^2/2}\Phi((x-x_+)/\sigma+c\sigma)$. The new value is $c^{-1}\log$ of the sum, computed with log-sum-exp
and stable differences of $\log\Phi$. Cells farther than $9\sigma+|c|\sigma^2+2\Delta x$ are omitted. For $c\le10^{-5}$
the step is replaced by $\mu_1+\frac c2(\mu_2-\mu_1^2)$, with $\mu_{1,2}$ the exact first two moments of the piecewise
linear representation. The kernel is therefore exact for the piecewise-linear representation, within the cell window
and the small-$c$ expansion; there is no Gaussian quadrature in this pipeline.

\par\medskip
\textit{\bfseries Inner minimization and safeguards.}
At fixed $(r,\psi)$ the positions and weights are optimized by L-BFGS-B \cite{S:byrd1995limited} (gradient tolerance
$10^{-11}$, at most 500 iterations), with bounds $[-25,4]$ on the logarithmic position increments and $[-30,30]$ on the
weight logits. If the largest gradient component exceeds $10^{-5}$, the minimization is repeated, and recentred and
rescaled SLSQP recoveries are attempted; an unresolved minimum stops the calculation. Since the problem in positions
and weights is not convex, each minimum is compared with admissible trial measures: the solution of the previous
family $K-1$ (embedded, and with an atom split at relative spreads $0.02$ and $0.08$) and, when available, the
solution at the previous temperature. The accepted minimum may not exceed the best trial value by more than
$5\times10^{-9}$. A full multistart is performed at the first visit of a radius, at repeated radii and at every fifth
evaluation.

\par\medskip
\textit{\bfseries Radial saddle and spatial extrapolation.}
At fixed $(\alpha,m)$ the radius solves $\partial_{\log r}V(r,\beta m)=0$, by Brent's method (tolerance $10^{-9}$ in
$\log r$) after a bracket expansion from the continued radius (initial step $0.005$, growth $1.6$); each evaluation
re-minimizes the measure. The complete saddle is computed at $\rho_x=10$ and $\rho_x=20$, and the value, the response
and the radius are extrapolated as $(4Q_{2\rho_x}-Q_{\rho_x})/3$, assuming a leading error of order $\rho_x^{-2}$. The
stored measure is that of the fine calculation.

\par\medskip
\textit{\bfseries Lobe, load search and continuation.}
For every $K$ the lobe maximum is located in a window of half-width $0.012$ around the continued fold
magnetization (tolerance $2\times10^{-5}$, up to six recentrings), and the load is bracketed and narrowed as in
Sec.~\ref{app:spinodal:generic}, with target width $10^{-7}$; a complete search is performed for each $K$. The
family $K$ starts from the fold of $K-1$. Between temperatures $T_{\rm old}\to T_{\rm new}$, with
$\varrho=T_{\rm old}/T_{\rm new}\le1.5$, the warm start maps $\tau_i\mapsto\tau_i+\log\varrho$ and $r\mapsto\sqrt\varrho\,r$,
which preserves $\beta(1-s_i)$ and $r/\sqrt\beta$, the combinations that remain finite as $T\to0$
(Sec.~\ref{app:T=0}). All $9\times6$ low-temperature capacities used in the figures ($K=1,\dots,6$ at nine
temperatures) are bracketed, with widths between $1.0\times10^{-8}$ and $9.7\times10^{-8}$.

At $T=0.02$ the solutions for $K=2,\dots,6$ have only two active atoms, and $\alpha_c^{(K)}$ is not monotone in $K$
($\alpha_c^{(6)}-\alpha_c^{(5)}=1.5\times10^{-6}$). The data do not identify the cause. The point is retained, with the
correspondingly larger uncertainty of the extrapolation below.

\subsection{Extrapolation in the number of atoms}\label{app:spinodal:fits}

Let $y_K=\alpha_c^{(K)}$, $K=1,\dots,K_{\max}$ with $K_{\max}=6$. We consider three models:
\begin{equation}
 y_K=b\ \ (K\ge2),
 \qquad
 y_K=b+c\,\varrho^{K-K_{\max}},
 \qquad
 y_K=b+c\,(K/K_{\max})^{-p},
\end{equation}
with $0.002\le|\varrho|\le0.998$ (both signs) and $0.002\le p\le40$. The shape parameter is profiled on grids of
2001 points on each sign interval of $\varrho$ and 4001 points in $p$, then refined locally; at fixed shape, $b$ and $c$
follow from linear least squares on centered and scaled data. Fits whose optimal shape lies at the boundary are
rejected. For model $j$, with $N_j$ data points and $n_j$ parameters ($n_j=1$ for the constant, $3$ otherwise), let
$r_j=\sqrt{{\rm RSS}_j/\max(N_j-n_j,1)}$ and $\sigma_j=r_j\,[(J_j^\top J_j)^{+}]_{bb}^{1/2}$, with $J_j$ the Jacobian of the
model with respect to its parameters (columns rescaled for conditioning) and $^+$ the pseudoinverse. Models with
$r_j\le3\min_kr_k$ are retained, with weights $\omega_j\propto r_j^{-2}$. Then
\begin{equation}
 \widehat\alpha_c^{(\infty)}=\sum_j\omega_jb_j,
 \qquad
 \sigma_{\rm fit}^2=\Big(\sum_j\omega_j\sigma_j\Big)^2+\sum_j\omega_j\big(b_j-\widehat\alpha_c^{(\infty)}\big)^2,
\end{equation}
and the reported uncertainty is
\begin{equation}\label{eq:S_sigma_tot}
 \sigma_{\rm tot}^2=\sigma_{\rm fit}^2+\sigma_{\rm trunc}^2+\sigma_{\rm var}^2,
 \qquad
 \sigma_{\rm trunc}=|y_{6}-y_{5}|,
 \qquad
 \sigma_{\rm var}=\max_{K\ge3}|y_{K+1}-y_K| .
\end{equation}
The term $\sigma_{\rm trunc}$ estimates the truncation in $K$, and $\sigma_{\rm var}$ is an empirical proxy for the
residual variation of the finite-$K$ data. Neither is a measured discretization error, and $\sigma_{\rm tot}$ is not a
confidence interval. For $0.015\le T\le0.045$, except at $T=0.02$, $\sigma_{\rm tot}$ is a few $10^{-9}$, at $T=0.008$ and $0.01$ it is
$2.4\times10^{-7}$ and $7.5\times10^{-8}$, and at $T=0.02$ it is $2.2\times10^{-6}$. Sorted by temperature, the nine
extrapolated values and the 186 values at $T\ge0.05$ contain no pair of neighbours in which the capacity increases
with $T$; this is the basis of the statement that no reentrance is resolved for $T\ge0.008$.

\subsection{Extrapolation to zero temperature}\label{app:spinodal:T0}

The extrapolated capacities at the four lowest temperatures, $T=0.008,0.01,0.015,0.02$, below the AT crossing, are
fitted with weights $\sigma_{\rm tot}^{-2}$ by
\begin{equation}
 \widehat\alpha_c^{(\infty)}(T)=c+b\,T^{a},
 \qquad
 \widehat\alpha_c^{(\infty)}(T)=c+a\,e^{-b/T}.
\end{equation}
Parameter errors are computed from the weighted covariance $(J^\top WJ)^{-1}$, without rescaling by the residual
variance. The power law gives $c=0.138\,198\,68(102)$, with $a=2.3\pm2.4$ and $b=-0.027\pm0.25$; the exponential gives
$c=0.138\,198\,39(52)$, but its optimizer stopped with a step-size warning. With four data points and three parameters the
exponent is not determined, and the quoted error of $c$ is a formal error that does not include the dependence on the
model.

\section{A proposed zero-temperature limit of the ABCHIM formula}\label{app:T=0}

In this section and the following ones we write the rescaled radius as $\upsilon=r/\sqrt\beta$ (denoted $v$ in
Sec.~\ref{sec:observables}), to avoid confusion with the local magnetization of Sec.~\ref{app:numerics:ising_overlap}.

\par\medskip
\textit{\bfseries Scaling.}
We set $r=\sqrt\beta\,\upsilon$ and $\psi=\beta m$, so that $a=\alpha\beta r^2/2=\beta^2\kappa$ with $\kappa=\alpha\upsilon^2/2$.
For $\Delta>0$ and a bounded, nonnegative, nondecreasing profile $\gamma$ on $[0,1]$, consider the trial measures
\begin{equation}
 q_\beta=1-\frac\Delta\beta,
 \qquad
 \mu_\beta(s)=\begin{cases}\gamma(s)/\beta,&0\le s<q_\beta,\\ 1,&q_\beta\le s\le1,\end{cases}
\end{equation}
which are admissible for $\beta$ large.

\par\medskip
\textit{\bfseries Limiting Parisi equation.}
Let $\varphi_\beta$ solve \eqref{eq:parisi-pde} with $\mu_\beta$ and set $\phi_\beta(s,x)=\beta^{-1}\varphi_\beta(s,\beta x)$.
Since $\partial_x\phi_\beta=\partial_y\varphi_\beta$ and $\partial_x^2\phi_\beta=\beta\partial_y^2\varphi_\beta$ at $y=\beta x$, for $s<q_\beta$
\begin{equation}
 -\partial_s\phi_\beta=\kappa\big[\partial_x^2\phi_\beta+\gamma(s)(\partial_x\phi_\beta)^2\big].
\end{equation}
On the terminal layer $\mu_\beta=1$, and \eqref{eq:S_terminal} gives
$\phi_\beta(q_\beta,x)=\beta^{-1}\log\cosh(\beta x)+\kappa\Delta\to|x|+\kappa\Delta$. Hence, along these trial families,
\begin{equation}
 \frac1\beta P_{\beta^2\kappa}(\zeta_\beta,\beta m)\longrightarrow\phi_0(0,m)+\kappa\Delta,
 \qquad
 -\partial_s\phi_0=\kappa\big[\partial_x^2\phi_0+\gamma(\partial_x\phi_0)^2\big],\quad\phi_0(1,x)=|x|.
\end{equation}
The terminal layer contributes the finite term $\kappa\Delta$ although its width vanishes.

\par\medskip
\textit{\bfseries Spherical, radial and field terms.}
For $s<q_\beta$, $D_\beta(s)=\beta^{-1}[\Delta+\int_s^{q_\beta}\gamma]$, and $D_\beta(s)=1-s$ above $q_\beta$. Hence
\begin{equation}
 \frac{E(\zeta_\beta)}{\beta}=\frac12\int_0^{q_\beta}\frac{ds}{\Delta+\int_s^{q_\beta}\gamma}+\frac{\log(1-q_\beta)}{2\beta}
 \longrightarrow\frac12\int_0^1\frac{ds}{d(s)},
 \qquad d(s)=\Delta+\int_s^1\gamma(t)\,dt .
\end{equation}
Moreover $\alpha R(\sqrt\beta\upsilon)/\beta\to-\alpha\upsilon^2/2$ and $\psi^2/(2\beta^2)=m^2/2$.

\par\medskip
\textit{\bfseries Zero-temperature functional.}
Collecting the terms,
\begin{equation}\label{eq:S_J0}
 \mathcal J_0(\upsilon,m;\Delta,\gamma)=-\frac{\alpha\upsilon^2}{2}+\kappa\Delta+\phi_0(0,m)+\frac\alpha2\int_0^1\frac{ds}{d(s)},
\end{equation}
\begin{equation}
 G_0(\alpha,m)=\sup_{\upsilon>0}\inf_{\Delta>0,\gamma}\mathcal J_0,
 \qquad
 \mathcal A_0(\alpha)=\sup_{0\le m\le1}\Big[G_0(\alpha,m)-\frac{m^2}{2}\Big],
 \qquad
 e_0=-\mathcal A_0 .
\end{equation}
The spin-counting term $\log2/\beta$ vanishes in this limit, while the diagonal of the Hebb coupling is retained, as
in \eqref{eq:S_free_energy}. The scaling argument gives the limit along each trial family. Identifying
$\lim_{\beta\to\infty}A/\beta$ with $\mathcal A_0$ would also require interchanging the limit with the extrema and
controlling singular profiles near $s=1$; both steps remain open. The spinodal at $T=0$ is defined from $G_0$ exactly
as in \eqref{eq:S_D}--\eqref{eq:S_lambda}, with $\mathcal R_{\alpha,0}(m)=\partial_mG_0(\alpha,m)$.

\par\medskip
\textit{\bfseries Finite atomic families.}
A family of $K$ atoms at positive temperature corresponds at $T=0$ to $K-1$ positive plateaux of $\gamma$. Indeed, if
the masses of the lower $K-1$ atoms scale as $a_i/\beta$, the cumulative distribution below the top atom is
$\mu_\beta=\gamma/\beta$ with $\gamma=0$ before the first atom and $\gamma=\sum_{i\le j}a_i$ after the $j$-th one, while the
top atom, at $1-\Delta/\beta$ with mass close to one, produces the terminal layer. Thus $K=1$ (RS) corresponds to
$\gamma\equiv0$, and $K=2,3$ (1RSB, 2RSB) to one and two plateaux.

\par\medskip
\textit{\bfseries Replica-symmetric reference.}
For $\gamma=0$, $\phi_0(0,m)=\mathbb E|m+\sqrt{\alpha}\,\upsilon Z|$ and $\int_0^1ds/d=1/\Delta$, so the minimum over $\Delta$ is at
$\Delta=1/\upsilon$ and
\begin{equation}
 \mathcal J_{\rm RS}(\upsilon,m)=-\frac{\alpha\upsilon^2}{2}+\alpha\upsilon+\mathbb E|m+\sqrt\alpha\,\upsilon Z| .
\end{equation}
Stationarity gives $m={\rm erf}\big(m/(\sqrt{2\alpha}\,\upsilon)\big)$ and
$\upsilon=1+\sqrt{2/(\pi\alpha)}\,e^{-m^2/(2\alpha\upsilon^2)}$. On the spin-glass branch $m=0$, $\upsilon=1+\sqrt{2/(\pi\alpha)}$ and
$e_0=-\alpha\upsilon^2/2$. These closed forms are used as the $K=1$ reference in all zero-temperature calculations.

\section{Critical capacity at zero temperature}\label{app:T0_capacity}

\textit{\bfseries Parametrization.}
For $K\ge2$, with $L=K-1$ plateaux,
\begin{equation}
 \Delta=e^{\theta_0},
 \qquad
 \tau_j=\sum_{i\le j}e^{\theta_{\tau,i}},
 \qquad
 \gamma_j=\sum_{i\le j}e^{\theta_{\gamma,i}},
 \qquad
 s_j=1-e^{-\tau_j},\quad j=1,\dots,L,
\end{equation}
with $\gamma=0$ on $[0,s_1)$ and $\gamma=\gamma_j$ on $[s_j,s_{j+1})$, the last plateau extending to $s=1$. The integral in
\eqref{eq:S_J0} is evaluated exactly interval by interval, as in \eqref{eq:S_entropy_exact}. The coordinates are
bounded by $\theta_0\in[-12,6]$, $\theta_{\tau,i}\in[-25,4]$, $\theta_{\gamma,i}\in[-25,14]$. For $K=1$ the closed form above is
used.

\par\medskip
\textit{\bfseries Spatial kernel.}
The profile $\phi_0$ is computed with the Gaussian-cell kernel \eqref{eq:S_cell}. At level $j$,
$\Sigma_j=\sqrt{2\kappa(1-s_j)}$, the spacing is $\Sigma_j/\rho_x$ and the half-width is
$[12+\min\{12/(\gamma_j\Sigma_j),40\}]\Sigma_j$, rounded outward to the grid. The terminal step on $[s_L,1]$ is analytic: with
$\sigma^2=2\kappa(1-s_L)$ and $c=\gamma_L$,
\begin{equation}
 \frac1c\log\mathbb E\,e^{c|x+\sigma Z|}
 =\frac1c\log\Big[e^{cx+c^2\sigma^2/2}\Phi\big(\tfrac x\sigma+c\sigma\big)+e^{-cx+c^2\sigma^2/2}\Phi\big(-\tfrac x\sigma+c\sigma\big)\Big].
\end{equation}
When $c(\max|x|+\sigma)<10^{-3}$ it is replaced by the cumulant expansion
$\mu+\frac c2(m_2-\mu^2)+\frac{c^2}{6}(m_3-3\mu m_2+2\mu^3)$, with the exact moments
$\mu=x\,{\rm erf}(x/\sqrt2\sigma)+\sigma\sqrt{2/\pi}\,e^{-x^2/2\sigma^2}$, $m_2=x^2+\sigma^2$ and
$m_3=(x^3+3x\sigma^2){\rm erf}(x/\sqrt2\sigma)+\sigma(x^2+2\sigma^2)\sqrt{2/\pi}\,e^{-x^2/2\sigma^2}$. The initial interval
$[0,s_1)$, where $\gamma=0$, is a heat step at $x=m$, integrated exactly over the affine cells; its derivative in $m$ gives
the response $\mathcal R_{\alpha,0}=\partial_m\phi_0(0,m)$ directly.

\par\medskip
\textit{\bfseries Inner minimization.}
At fixed $(\upsilon,m)$ the coordinates are optimized by L-BFGS-B and SLSQP, with recentring, rescaling and limited coordinate recoveries. A candidate is accepted if the projected gradient, obtained by setting to zero those components for which the descent direction points outside the box at an active bound, has maximum norm at most $10^{-6}$ and its value lies within $5\times10^{-10}$ of the best value found locally. As at low $T$, the minimum is compared with the previous family and its split variants, with tolerance $5\times10^{-9}$, and full multistarts are performed periodically. Evaluations violating
\begin{equation}
 \mathcal J_0\ge|m|-\frac{\alpha\upsilon^2}{2}
\end{equation}
by more than $10^{-10}$ are rejected. The bound holds because $\gamma\ge0$ implies $\phi_0(0,m)\ge|m|$ (each Cole--Hopf step
is at least the heat average of its argument by Jensen's inequality, and the heat flow does not decrease the convex
function $|x|$), while $\kappa\Delta$ and the spherical integral are positive.

\par\medskip
\textit{\bfseries Radial saddle, lobe and load.}
The radial saddle solves $\partial_{\log\upsilon} \left[ \inf_{\Delta>0,\gamma} \mathcal J_0(\upsilon,m;\Delta,\gamma) \right]=0$ on $\upsilon\in[0.25,8]$ by Brent's method (tolerance $10^{-9}$ in
$\log\upsilon$), each evaluation re-minimizing over $(\Delta,\gamma)$. The complete saddle is computed at $\rho_x=10$ and $20$ and
the value, response and radius are extrapolated as $(4Q_{20}-Q_{10})/3$. The lobe of $\mathcal D_{\alpha,0}$ is maximized in a
window of half-width $0.012$ (tolerance $2\times10^{-5}$, up to six recentrings), and the load is bracketed and narrowed by
the Illinois method to width $10^{-7}$ on $\alpha\in[0.05,0.25]$, each family $K$ starting from the fold of $K-1$.

\par\medskip
\textit{\bfseries Results and extrapolation.}
The six capacities ($K=1,\dots,6$) are bracketed with widths $1.0$--$2.2\times10^{-8}$. Among the models of
Sec.~\ref{app:spinodal:fits}, only the power law is retained ($p=4.65$), giving
\begin{equation}
 \widehat\alpha_c^{(\infty)}(0)=0.138\,198\,12,
 \qquad
 \sigma_{\rm fit}=1.5\times10^{-8},\quad
 \sigma_{\rm trunc}=6.9\times10^{-8},\quad
 \sigma_{\rm var}=1.36\times10^{-6},\quad
 \sigma_{\rm tot}=1.36\times10^{-6},
\end{equation}
i.e.\ $\alpha_c(0)=0.138\,198\,1(14)$. Restricting the fit to $K\le5$ changes the central value by
$7\times10^{-9}$. The dominant term $\sigma_{\rm var}=|y_4-y_3|$ reflects the convergence in $K$.

The spatial resolution enters through the extrapolation in $\rho_x$. At the endpoints of the final brackets, the
response changes by about $8\times10^{-6}$ between $\rho_x=10$ and $20$, and the extrapolation changes it by a further
$2.8\times10^{-6}$. With the slopes $\partial\lambda/\partial\alpha$ between $-4$ and $-8$ observed at the brackets of $K=5,6$,
the latter corresponds to a shift of the capacity of a few $10^{-7}$. This rough estimate indicates that the spatial
error after extrapolation is not negligible at the level of $10^{-7}$; it is not a bound. Capacities computed
separately at the two resolutions are not available.

\section{Ground-state energy and ferromagnetic threshold at zero temperature}\label{app:T0_energy}

\textit{\bfseries Numerical profile.}
The energy calculations use a second solver, based on Gauss--Hermite quadrature. Two parametrizations of $\gamma$ are
used:
\begin{itemize}
\item \emph{mobile $K$-families} ($K=2,3$): $\Delta$, the knots $s_1<\dots<s_{K-1}$ and the integrated increments
$b_i=(1-s_i)\,\Delta\gamma_i\ge0$, with $\gamma_j=\sum_{i\le j}b_i/(1-s_i)$, so that $\int_0^1\gamma=\sum_ib_i$;
\item \emph{free profiles on a fixed mesh} $s_j=1-(1-j/n)^2$, $j=0,\dots,n$, with one increment $b_j$ per cell.
\end{itemize}
In both cases $\sum_ib_i\le B_\gamma=5$ and $\Delta\in[0.02,5]$, and the knots are separated by at least $10^{-4}$.

At fixed $(\upsilon,m)$ the profile is stored on a grid containing $m$ as a node, with half-width
$|m|+2\kappa B_\gamma+8\sqrt{2\kappa}+4$ and spacing at most $\Delta x_{\max}$. We subtract the heat baseline
$h(s,x)=\mathbb E|x+\sqrt{2\kappa(1-s)}Z|$, known in closed form, and its nonlinear tail offset, and interpolate the
residual by cubic Lagrange polynomials, setting it to zero outside the grid. After each quadrature step the exact
baseline is restored by adding $h(s_j,x)-\sum_kp_kh(s_{j+1},x+\sigma_jz_k)$, so that $\gamma=0$ is reproduced exactly. The
Gauss--Hermite order is $\max\{n_{\rm GH},\lceil32\kappa\rceil\}$ for the mobile families and
$\max\{n_{\rm GH},\lceil32\kappa\ell_j\rceil\}$ on interval $j$ of the fixed mesh. The terminal $|x|$ step is analytic. The
response is the derivative of the baseline plus a centered five-point derivative of the residual.

\par\medskip
\textit{\bfseries Optimization and status.}
The inner minimization over $(\Delta,b)$ (and the knots, for mobile families) uses SLSQP, followed for fixed meshes by at
most 30 line corrections towards the linear-oracle vertex. Convergence is measured by the first-order gap
$g\cdot x-\min_{y\in\mathcal C}g\cdot y$ over the feasible set $\mathcal C$, which must be at most $\varepsilon_{\rm in}$. For
mobile families several deterministic starts are compared; their joint optimization over knots and heights is not
convex. The radius is selected by a scan in $\log\upsilon$ followed by bounded refinement of every local maximum, and the
equilibrium energy by a scan of $m\in[0,1]$ followed by refinement of every local maximum of $G_0-m^2/2$. A load is
labelled grid-converged only if every evaluated field, including noncompetitive ones, has passed its tests, and a field
passes only if every competitive radius has an inner gap at most $\varepsilon_{\rm in}$ and no active bound.

\par\medskip
\textit{\bfseries Data of Fig.~\ref{fig:e0_analysis}.}
The $K=1$ curve is the closed-form reference. For $K=2,3$ the curve joins two branches computed with the same
discretization of the mobile families ($\Delta x_{\max}=0.015$, $n_{\rm GH}=128$, $\varepsilon_{\rm in}=2\times10^{-6}$, four
deterministic starts, radial tolerance $0.003$ in $\log\upsilon$). Below the crossing, the retrieval branch is followed as a
local root of $\mathcal D_{\alpha,0}$ (initial centre $m=0.99$, half-width $0.04$ expanded up to $0.20$, $m\ge0.5$, root
tolerance $10^{-6}$, residual tolerance $2\times10^{-6}$, with a local-maximum test), on the loads of the crossing search
described below. Above the crossing, the spin-glass branch is computed independently at $m=0$ on $176$ loads in
$[0.01,0.2]$ for each $K$, without continuation between loads; $174$ are grid-converged for each $K$, and the four failures
($K=2$: $\alpha=0.0407$, $0.0514$; $K=3$: $\alpha=0.0542$, $0.0829$) are excluded. The plotted curves contain $23$ ($K=2$) and
$21$ ($K=3$) retrieval points and $115$ ($K=2$) and $112$ ($K=3$) spin-glass points, all grid-converged.

The fixed-mesh points use $n=64$ cells, $s_j=1-(1-j/64)^2$ ($\Delta x_{\max}=0.03$, $n_{\rm GH}=64$,
$\varepsilon_{\rm in}=10^{-6}$, $9$ initial values of $\log\upsilon$ with tolerance $10^{-3}$, an equilibrium scan of $11$ values of
$m\in[0,1]$ with tolerance $10^{-3}$, bound and competitive tolerances $10^{-5}$), at the eight loads
$\alpha=0.01,0.035,\dots,0.185$. All eight are grid-converged. Five were completed with an increased inner iteration
budget at the same discretization and tolerances; three ($\alpha=0.06$, $0.135$, $0.16$) come from an earlier calculation
with the same discretization and tolerances. At $\alpha=0.06$ the spin-glass energy is $-0.543751$ ($K=1$), $-0.536138$
($K=2$), $-0.535406$ ($K=3$) and $-0.535173$ (64 cells). Each mobile family contains the previous one, so the energy cannot
decrease with $K$; the increases are $7.6\times10^{-3}$ and $7.3\times10^{-4}$. The fixed mesh does not contain the $K=3$
family, so the further increase of $2.3\times10^{-4}$ is not constrained by this argument.

\par\medskip
\textit{\bfseries Ferromagnetic threshold.}
For each $K$ we follow the retrieval branch ($m>0$) and the spin-glass branch ($m=0$) at the same resolution and form
$\Delta_Ke_0(\alpha)=e_0^{m>0}-e_0^{m=0}$. For $K=1$ both are closed forms. For $K=2,3$ both branches are computed with the
controls given above ($\Delta x_{\max}=0.015$, $n_{\rm GH}=128$): the retrieval branch as a local root of
$\mathcal D_{\alpha,0}$ and the spin-glass branch at $m=0$ at the same loads. The loads are $0.01,0.015,\dots,0.045$ and $20$
equally spaced values in $[0.05,0.06]$; after the first sign change of $\Delta_Ke_0$ the bracket is bisected towards a
width of $10^{-5}$. Only pairs in which both branches are grid-converged are used, and $\alpha_F$ is the linear root of
$\Delta_Ke_0$ in the final bracket. For $K=2$ the final bracket has width $8.2\times10^{-6}$. For $K=3$ it has width
$1.3\times10^{-4}$: at $\alpha=0.05664$ the spin-glass branch did not converge, and the bisection was not completed. An earlier
calculation (coarser controls $\Delta x_{\max}=0.05$, $n_{\rm GH}=32$ for $K=2$, the same controls for $K=3$, cubic interpolation
through four loads) gives values within $2\times10^{-7}$ of these. This measures the sensitivity to the resolution and to
the interpolation, not the total error.

\section{Zero-temperature entropy per spin}\label{app:T0_entropy_StK}

\textit{\bfseries Entropy formula.}
The Steffan--K\"uhn formula \cite[Eq.~(45)]{S:steffan1994replica} gives
\begin{equation}
 s_0=-\frac\alpha2\Big[\frac{C}{1-C}+\log(1-C)\Big],
 \qquad
 C=\lim_{\beta\to\infty}\beta(1-q_{\rm EA}),
\end{equation}
at every level of RSB; the level enters only through $C$. Since $\frac{C}{1-C}+\log(1-C)\ge0$ for $0\le C<1$, with equality
only at $C=0$, $s_0\le0$, and near zero $s_0=-\alpha C^2/4+O(C^3)$.

\par\medskip
\textit{\bfseries Evaluation from the saddle.}
At a regular saddle of \eqref{eq:S_J0},
\begin{equation}\label{eq:S_W}
 W:=\upsilon^2\Delta=\frac{1}{1-C},
 \qquad
 s_0=\frac\alpha2\big(\log W-W+1\big).
\end{equation}
To derive the first identity, let $b=\alpha\upsilon^2$ and $I_2=\int_0^1d(s)^{-2}ds$. Stationarity in $\Delta$ gives
$\partial_\Delta\mathcal J_0=\frac b2-\frac\alpha2I_2=0$. A joint variation of $b$ and of the breakpoints, keeping the breakpoints fixed
in the rescaled coordinate $bs$, gives at stationarity $-\frac12+p_1(0)+\frac{\alpha}{2b\Delta}=0$, where $p_1$ is the
density of the terminal effective field; with $C=2p_1(0)$ this is $W(1-C)=1$. In the continuum the joint variation is a
combination of variations of $\upsilon$, $\Delta$ and $\gamma$, so it is available at any saddle of the unrestricted problem. For
mobile $K$-families the breakpoints are optimized and the identity holds at a regular saddle of the family. On a fixed
mesh the breakpoints cannot move, and \eqref{eq:S_W} holds only up to a discretization error that should vanish as the mesh
is refined; we do not have an estimate of this error.

We therefore compute $C=1-1/W$ and $s_0$ from \eqref{eq:S_W}, using only $(\upsilon,\Delta)$ of the selected saddle; the entropy
does not enter the optimization. For $|W-1|<10^{-3}$, $\log W-W+1$ is evaluated by its power series up to order 11. No
clipping is applied; values with $|C|\le10^{-6}$ are reported as compatible with zero. Because $C$ and $s_0$ are functions of
the same quantity $W$, the plots of $C$ and of $s_0$ carry the same information. We denote this value by $C_W$.

\par\medskip
\textit{\bfseries Independent check of the identity.}
To test \eqref{eq:S_W} we also compute $C_p=2p_1(0)$ directly, by propagating the density of the effective field forward
through the same discrete operators, including the analytic terminal step. For $K=1$ this reproduces the closed form,
and for $K=2$ it agrees with an independent integral of the one-jump density within $2\times10^{-8}$. On the spin-glass
branch of Figs.~\ref{fig:s0_analysis} and~\ref{fig:C_analysis} ($174$ loads for each $K$), $C_W-C_p$ has median
$2.0\times10^{-4}$ and maximum $3.7\times10^{-4}$. This residual is accounted for by incomplete radial stationarity. The radial
stopping criterion controls the position of the maximum, not the derivative, and $\partial_\upsilon\mathcal J_0$ at the stored
saddles is of order $5\times10^{-5}$, whereas $\partial_\upsilon\mathcal J_0+\alpha\upsilon(C_W-C_p)$ has median $2\times10^{-8}$ ($K=2$)
and $3\times10^{-8}$ ($K=3$). Using $C_p$ instead of $C_W$ in the Steffan--K\"uhn formula changes $s_0$ by at most
$3.2\times10^{-5}$ ($K=2$) and $1.6\times10^{-5}$ ($K=3$), that is, by $0.1$--$0.3\%$.

The spatial resolution has a larger effect for $K=3$. Saddles optimized at $\Delta x_{\max}=0.03$, $n_{\rm GH}=64$ and at
$\Delta x_{\max}=0.015$, $n_{\rm GH}=128$ differ in $s_0$ by $4.4$--$4.9\%$ at $\alpha=0.085$, $0.15$ and $0.185$, while their
energies differ by $3.3$--$3.7\times10^{-6}$. For $K=2$ the change is at most $4\times10^{-7}$ over $34$ loads. The $K=3$
entropy is therefore known to a few per cent.

On the fixed mesh the identity is not controlled. At $\alpha=0.085$ (64 cells), $C_W=0.028$ while $C_p=0.040$; the latter is
stable under refinement of the evaluation grid at fixed saddle (from $0.046$ to $0.0402$ and $0.0400$ as $\Delta x_{\max}$ is
halved twice). The corresponding entropies are $-1.7\times10^{-5}$ ($C_W$) and $-3.6\times10^{-5}$ ($C_p$). The fixed-mesh values
of $C$ and $s_0$ are therefore exploratory: they show that $|s_0|$ is much smaller than at $K=3$, but their value is not
established.

\par\medskip
\textit{\bfseries Data of Figs.~\ref{fig:s0_analysis} and~\ref{fig:C_analysis}.}
For $K=1$ all quantities come from the closed-form RS saddles of Fig.~\ref{fig:e0_analysis}. For $K=2,3$ the retrieval
branch is computed on $21$ equally spaced loads from $\alpha=0.01$ to the lower end of the crossing bracket of
Sec.~\ref{app:T0_energy}, with the same local-root procedure and controls as for the energy ($\Delta x_{\max}=0.015$,
$n_{\rm GH}=128$); all $21$ points are grid-converged. The spin-glass branch is the independent $m=0$ calculation of
Sec.~\ref{app:T0_energy}. The energy and entropy curves therefore use the same discretization, but different load grids on
the retrieval side. The fixed-mesh values are the eight 64-cell saddles of Sec.~\ref{app:T0_energy}, the same used for the
energy. At $\alpha=0.06$, $|s_0|=5.43\times10^{-2}$ ($K=1$), $1.38\times10^{-2}$ ($K=2$), $5.07\times10^{-3}$ ($K=3$) and
$1.6\times10^{-5}$ (64 cells), with $C_W=0.765$, $0.563$, $0.411$ and $0.032$. The dashed line $\propto K^{-2}$ in the lower panel
of Fig.~\ref{fig:s0_analysis} is normalized at $K=2$ and is a visual guide, not a fit; the abscissa of the fixed-mesh point
is conventional.

\section{Numerical setup of the figures}\label{app:figure_setups}

Table~\ref{tab:S_setups} lists the numerical setups of the finite-temperature solver, and Table~\ref{tab:S_figures}
assigns them to the figures of Sec.~\ref{sec:moderate_T}. Table~\ref{tab:S_figures_T0} summarizes the methods and
settings for the figures and tables of Secs.~\ref{sec:spinodal}--\ref{sec:zeroT_entropy}. Tolerances on pressures are in the units of $A$; the corresponding tolerances on
$f$ are smaller by a factor $\beta$. Spatial and quadrature spacings are requested upper bounds; the actual
spacing $\Delta x$ is slightly smaller (Sec.~\ref{app:numerics:discretization}).

\begin{table}[h!]
\centering
\footnotesize
\setlength{\tabcolsep}{4pt}
\caption{Numerical setups. Setup~O is the standard setup; C$_n$ differs from it only in the number $n$ of mesh intervals; Setup~R is a refined setup for the overlap distributions. Setup~A adds the adaptive refinement of Sec.~\ref{app:adaptive} at fixed field, using the spatial, quadrature and optimization settings of Setup~R except for the retrieval point at $\alpha=0.025$, which retains those of Setup~O. All observable maps in Setup~A use the refined map. A dash means ``as in Setup~O''.}
\label{tab:S_setups}
\begin{tabular}{llcccc}
\toprule
 & Parameter & Setup O & Setup C$_n$ & Setup R & Setup A \\
\midrule
Measure & mesh intervals $n$ & 32 & 12, 24, 32 & 32 & 32 (initial) \\
 & adaptive mesh refinement & none & -- & -- & 2 rounds, threshold $10^{-6}$ \\
Space & $\Delta x_{\max}$ & $0.07$ & -- & $0.035$ & $0.035$ \\
 & $z_{\rm tail}$, $M_{\rm tail}$ & $8$, $6$ & -- & -- & -- \\
 & interpolation of $\rho_j$ & cubic & -- & -- & -- \\
Quadrature & rule & trapezoidal & -- & -- & -- \\
 & $\delta_q$, $\Delta z_{\max}$, $z_{\max}$ & $0.25$, $0.4$, $9$ & -- & $0.125$, $0.4$, $9$ & as R \\
Inner & $\varepsilon_{\rm in}$, $I_{\rm in}$ & $2\times10^{-6}$, $200$ & -- & $10^{-7}$, $600$ & as R \\
Radial & $K_r$, $\varepsilon_r$, $I_r$ & $5$, $5\times10^{-3}$, $40$ & -- & $9$, $5\times10^{-4}$, $40$ & as R \\
Field & $K_m$, $I_m$ & $3$, $81$ & -- & $5$, $161$ & $\psi$ fixed ($0$ or $\psi^*$) \\
 & $\varepsilon_{\rm out}$, $\delta m_{\min}$, $\varepsilon_{\rm cons}$ & $10^{-6}$, $10^{-4}$, $10^{-4}$ & -- &
 $10^{-7}$, $10^{-4}$, $10^{-4}$ & -- \\
 & $\psi=0$ for $\beta\le1$ & yes & -- & -- & -- \\
Implementation & gradient & full storage & -- & blocks, checkpointing & as R \\
Map & procedure & nominal estimate & -- & refined map & refined map \\
 & final $\Delta x_{\max}$ & $0.07$ & -- & $1.09\times10^{-3}$ or $2.19\times10^{-3}$ & $1.09\times10^{-3}$ or $2.19\times10^{-3}$ \\
 & final $\delta_q$, $M_{\rm tail}$ & $0.25$, $6$ & -- & $3.9\times10^{-3}$ or $7.8\times10^{-3}$, $8$ & as R \\
 & $\varepsilon_{\rm map}^{\rm stop}$ & -- & -- & $5\times10^{-6}$ & $5\times10^{-6}$ \\
\bottomrule
\end{tabular}
\end{table}

\begin{table}[h!]
\centering
\small
\caption{Model parameters, setups and accuracy indicators for the figures of Sec.~\ref{sec:moderate_T} and for
the calibration figure. All points shown are grid-converged unless stated otherwise. Values quoted at specific
loads are not uniform bounds over the plotted ranges.}
\label{tab:S_figures}
\begin{tabular}{p{2.6cm}p{3.4cm}p{1.4cm}p{7.6cm}}
\toprule
Figure & Model parameters & Setup & Output and accuracy indicators \\
\midrule
Fig.~\ref{fig:RS_check1} &
$T=0.5,0.6,0.7$; $\alpha\in[0.01,0.05]$ &
O &
$m^*=\psi^*/\beta$ and $f$ (reference measure). Inner gap $\le1.1\times10^{-6}$, outer gap $\le10^{-6}$.
Retrieval branch: over all 31 retrieval points, $|m^*-m^{\rm AGS}|\le8.1\times10^{-4}$ and $-3.7\times10^{-5}\le f-f^{\rm AGS}\le1.1\times10^{-7}$ (Table~\ref{tab:S_retrieval}).\\
\addlinespace
Fig.~\ref{fig:gap_spinglass} &
$T=0.5$: $\alpha\in[0.01,1.43]$ (143 loads); $T=0.25$: $\alpha\in[0.01,0.4]$ (40 loads) &
O &
Equilibrium $f$; all points grid-converged. The positive spin-glass difference $f-f^{\rm AGS}$ is consistent with
an RSB correction and increases with $n$ (Sec.~\ref{app:calibration}); its interpretation as a lower estimate is
conditional on the numerical errors $e_n$ (Sec.~\ref{app:numerics:structure}).\\
\addlinespace
Fig.~\ref{fig:overlap_distribution_T0.5} &
$T=0.5$; upper panel $\alpha=0.01,0.015,0.02,0.025$; lower panel $\alpha=0.05,0.1,0.15,0.2$ &
A &
$x_+(q)$ from \eqref{eq:S_pushforward} with the refined map; no sensitivity band. Upper panel: retrieval branch at
the stored field $\psi^*$ after two rounds of adaptive refinement (39 nodes), starting from Setup~R
($\alpha\le0.02$) or Setup~O ($\alpha=0.025$); final map level $\Delta x_{\max}=1.09\times10^{-3}$; all atoms
within $2.4\times10^{-4}$ of $q^{\rm AGS}$, mass outside the jump below $10^{-15}$
(Table~\ref{tab:S_retrieval_control}).
Lower panel: spin-glass branch ($\psi=0$) after two rounds of adaptive refinement (65 or 67 nodes); final map
level $\Delta x_{\max}=1.09\times10^{-3}$ at $\alpha=0.05$, $2.19\times10^{-3}$ otherwise; all maps met the
stopping criterion. $W_1$ change $0.009$--$0.013$
from $n=32$; $M_<$ not converged (Table~\ref{tab:S_adaptive_law}).\\
\addlinespace
Fig.~\ref{fig:resume_overlap_distribution_T0.5} &
$T=0.5$; $\alpha\in[0.01,1.42]$ (178 loads) &
O &
Low-resolution overview: fixed mesh $n=32$, no adaptive refinement. $x_+(q)$ of the reference measure with the
nominal map; $\varepsilon_{\rm map}$: median $4.0\times10^{-4}$,
maximum $3.0\times10^{-3}$. Each $x_+$ sampled on $401$ equally spaced values of $q$; the surface interpolates
linearly between loads; $12$ exact step profiles ($\alpha\ge0.05$) are overlaid.\\
\addlinespace
Fig.~\ref{fig:free_energy_gap_moderateT} &
$T=0.5$: 41 loads; $T=0.25$: 46 loads; each for $n=12,24,32$ &
C$_{12}$, C$_{24}$, C$_{32}$ &
Equilibrium $f$. One point (C$_{12}$, $T=0.25$, $\alpha=0.068$) is not grid-converged.\\
\bottomrule
\end{tabular}
\end{table}

\begin{table}[h!]
\centering
\small
\caption{Model parameters, methods and accuracy indicators for the figures and tables of Secs.~\ref{sec:spinodal},
\ref{sec:storage_energy_T0} and~\ref{sec:zeroT_entropy}. ``Converged'' refers to the discrete status tests of the
corresponding solver. Values quoted at specific loads or temperatures are not uniform bounds.}
\label{tab:S_figures_T0}
\begin{tabular}{p{2.6cm}p{3.6cm}p{2.6cm}p{6.2cm}}
\toprule
Figure / table & Model parameters & Method & Numerical setup and accuracy indicators \\
\midrule
Fig.~\ref{fig:critical_alpha}, generic $T$ &
$T\in[0.05,0.99]$, 186 temperatures &
Sec.~\ref{app:spinodal:generic} &
One-atom predictor with general-measure checks; $\delta\alpha=10^{-7}$ targeted, observed widths
$3.6\times10^{-8}$--$3.8\times10^{-7}$; 5 temperatures \emph{uncertain} (width above target) are included. Central values
within $3.2\times10^{-12}$ of AGS.\\
\addlinespace
Fig.~\ref{fig:critical_alpha}, low $T$ &
$T=0.008$, $0.01$, $0.015$ and $0.02$--$0.045$ in steps of $0.005$; $K=1,\dots,6$ &
Secs.~\ref{app:spinodal:lowT}, \ref{app:spinodal:fits} &
Gaussian-cell kernel, $\rho_x=10$ and $20$ with extrapolation; all 54 capacities bracketed (widths
$1.0$--$9.7\times10^{-8}$); $\sigma_{\rm tot}$ of the $K$ extrapolation between $2.3\times10^{-9}$ and $2.2\times10^{-6}$
($T=0.02$).\\
\addlinespace
Fig.~\ref{fig:critical_alpha}, references &
AGS spinodal and AT line &
RS equations &
Reference curves; maximum of the AGS spinodal $0.138\,188\,5$ at $T\simeq0.0229$; AT crossing at $T\simeq0.0251$.\\
\addlinespace
$T\to0$ extrapolation (Sec.~\ref{sec:spinodal}) &
$T=0.008$--$0.02$ (4 points) &
Sec.~\ref{app:spinodal:T0} &
Weighted power-law fit: $0.138\,198\,7(10)$, formal error; exponent not determined. Check at $K=1$: polynomial fits
on $T\le0.045$ give $0.137\,905\,571$ (exact $0.137\,905\,566$).\\
\addlinespace
Fig.~\ref{fig:e0_analysis} &
$\alpha\in[0.01,0.2]$ &
Sec.~\ref{app:T0_energy} &
$K=1$: closed form. $K=2,3$: mobile families, $\Delta x_{\max}=0.015$, $n_{\rm GH}=128$, $\varepsilon_{\rm in}=2\times10^{-6}$;
retrieval branch (local root) up to the crossing, 23 ($K=2$) and 21 ($K=3$) loads; independent spin-glass branch beyond
it, 115 and 112 loads; all plotted points converged. Fixed mesh: 64 cells, $\Delta x_{\max}=0.03$, $n_{\rm GH}=64$,
$\varepsilon_{\rm in}=10^{-6}$; 8 loads, all converged.\\
\addlinespace
Fig.~\ref{fig:alpha_F_0_K2}, Table~\ref{tab:alphaF-T0} &
$K=1,2,3$; loads around $\alpha_F$ &
Sec.~\ref{app:T0_energy} &
$K=2,3$: both branches at $\Delta x_{\max}=0.015$, $n_{\rm GH}=128$; linear root in the final bracket (width $8.2\times10^{-6}$
for $K=2$, $1.3\times10^{-4}$ for $K=3$); all bracketing points converged; earlier coarser calculation within $2\times10^{-7}$.\\
\addlinespace
Fig.~\ref{fig_alpha_c_0_vs_K}, Table~\ref{tab:alphac-T0_comparison} &
$T=0$; $K=1,\dots,6$ &
Sec.~\ref{app:T0_capacity} &
Gaussian-cell kernel, $\rho_x=10$ and $20$ with extrapolation; widths $1.0$--$2.2\times10^{-8}$; $K$ extrapolation
$0.138\,198\,1(14)$ (power law, $p\approx4.65$).\\
\addlinespace
Figs.~\ref{fig:s0_analysis}, \ref{fig:C_analysis} &
$\alpha\in[0.01,0.2]$ &
Sec.~\ref{app:T0_entropy_StK} &
$K=1,2,3$ as in Fig.~\ref{fig:e0_analysis}, retrieval branch on 21 uniform loads per $K$; $C=C_W=1-1/W$. Check with
$C_p=2p_1(0)$: $|C_W-C_p|\le3.7\times10^{-4}$ for $K=2,3$; $K=3$ entropy sensitive to the resolution at the $4$--$5\%$ level.
Fixed mesh: the 8 converged 64-cell saddles of Fig.~\ref{fig:e0_analysis}; values exploratory ($C_p=0.040$ against
$C_W=0.028$ at $\alpha=0.085$).\\
\bottomrule
\end{tabular}
\end{table}

\par\medskip
\textit{\bfseries AGS benchmark.}
The AGS solutions \cite{S:amit1985storing,S:amit1987statistical} are computed with a trapezoidal Gaussian rule with $1201$ nodes on $|z|\le12$, after a sinh
change of variables. The retrieval solution is obtained by a damped two-dimensional Newton method (tolerance
$10^{-11}$); among its roots we retain the high-magnetization one ($m>10^{-6}$, $q>0$, $\beta(1-q)<1$, positive
Jacobian determinant). The spin-glass solution is obtained by bisection on a bracket, down to relative width
$2^{-42}$. When both exist, the one with lower free energy is used. All AGS free energies are in the
diagonal-including convention of \eqref{eq:S_free_energy}.

\par\medskip
\textit{\bfseries Data and code.}
The code, the configuration of each run and the data underlying each figure will be made publicly available in a
GitHub repository after this preprint appears, together with a manifest that associates each figure with the
producing notebook, the data files and the source revision.

\clearpage
\begingroup
\renewcommand{\refname}{References for the Supplementary Material}

\endgroup

\end{document}